\documentclass[12pt,letterpaper]{article}
\usepackage[
    left=1in,
    right=1in,
    top=0.8in,
    bottom=0.85in
]{geometry}
\usepackage{amsmath}
\usepackage{graphicx,psfrag,epsf}
\usepackage{enumerate}
\usepackage{natbib}
\setcitestyle{authoryear,round}
\usepackage{multicol}
\usepackage{graphics}
\usepackage{amssymb}
\usepackage{algpseudocode,subcaption,graphicx,xcolor,stfloats}
\usepackage{amsmath,amssymb}
\usepackage[ruled,vlined,linesnumbered]{algorithm2e}
\usepackage{booktabs}
\usepackage{adjustbox}
\usepackage{array}
\usepackage{graphicx}
\usepackage{bbm}
\usepackage{url}  
\usepackage{hyperref}
\usepackage{mathrsfs}
\usepackage{xcolor}
\usepackage{amsmath,latexsym,amssymb,amsthm}
\usepackage{multirow}
\usepackage{arydshln}
\usepackage{placeins}
\usepackage{setspace}
\setdisplayskipstretch{1.0}
\newtheorem{theorem}{Theorem}
\newtheorem{lemma}{Lemma}

\hypersetup{colorlinks=true,citecolor=blue,linktocpage=true}

\newtheorem{proposition}{Proposition}
\newtheorem{corollary}{Corollary}

\theoremstyle{definition}

\theoremstyle{remark}
\newtheorem{remark}{Remark}

\hypersetup{
  pdftitle={P-RAPTT: A Correction to RAPTT via Permutation Calibration},
  pdfauthor={Radhendushka Srivastava},
  pdfkeywords={High-dimensional two-sample testing,
  Hotelling statistic, random projection,
  permutation calibration, Monte Carlo test}
}

\providecommand{\PRresult}[4]{%
  \begin{tabular}[c]{@{}c@{}}#1\,(#2)\\[-1pt]\relax[#3,\,#4]\end{tabular}%
}

\providecommand{\PRfloatspacing}{%
  \renewcommand{\baselinestretch}{1}\selectfont
  \setlength{\abovecaptionskip}{6pt}%
  \setlength{\belowcaptionskip}{7pt}%
}
\providecommand{\PRtableformat}{%
  \fontsize{10}{11.5}\selectfont
  \setlength{\tabcolsep}{4pt}%
  \renewcommand{\arraystretch}{0.94}%
}
\providecommand{\PRdimensionheader}{%
 & & \multicolumn{2}{c}{\textit{Panel A: $p=200$}}
   & \multicolumn{2}{c}{\textit{Panel B: $p=1000$}}\\
 & & \multicolumn{2}{c}{$n_1=n_2=50$, $k=43$}
   & \multicolumn{2}{c}{$n_1=n_2=70$, $k=62$}\\
 \cmidrule(lr){3-4}\cmidrule(lr){5-6}
}

\providecommand{\PRpanel}[2]{}
\renewcommand{\PRpanel}[2]{%
  \begin{minipage}[t]{0.495\linewidth}\centering
  \IfFileExists{figures/#1}{%
    \includegraphics[draft=false,width=\linewidth,height=7.6cm,keepaspectratio]{figures/#1}%
  }{%
    \IfFileExists{#1}{%
      \includegraphics[draft=false,width=\linewidth,height=7.6cm,keepaspectratio]{#1}%
    }{%
      \PackageError{PRAPTT}{Missing figure \detokenize{#1}}%
        {Upload the PDF with this exact filename into figures/ or the project root.}%
    }%
  }%
  \par\smallskip{\small #2}
  \end{minipage}%
}
\providecommand{\PRpowerformat}{%
  \PRtableformat
  \renewcommand{\arraystretch}{0.90}%
  \setlength{\arrayrulewidth}{0.15pt}%
  \setlength{\dashlinedash}{3pt}%
  \setlength{\dashlinegap}{4pt}%
}
\providecommand{\PRpowerheader}{%
 & & & \multicolumn{2}{c}{\textit{Panel A: $p=200$}}
       & \multicolumn{2}{c}{\textit{Panel B: $p=1000$}}\\
 & & & \multicolumn{2}{c}{$n_1=n_2=50$, $k=43$}
       & \multicolumn{2}{c}{$n_1=n_2=70$, $k=62$}\\
 \cmidrule(lr){4-5}\cmidrule(lr){6-7}
 Projection & Alternative & Support (\%) & RAPTT & P-RAPTT & RAPTT & P-RAPTT\\
}
\providecommand{\PRpowerpoint}[2]{#1\,(#2)}
\providecommand{\PRpowerhigh}[2]{\textit{#1}\,(#2)}
\providecommand{\PRpowerinterval}[2]{[#1,\,#2]}
\providecommand{\PRpowernote}{%
  Italics mark the larger power in each pair (ties unmarked).
  Italics do not indicate significance or size-adjusted superiority.
  RAPTT uncertainty is conditional on its cutoff.%
}
\begin{document}
\singlespacing

{
  \title{P-RAPTT: A Correction to RAPTT via Permutation Calibration}
  \author{Radhendushka Srivastava\hspace{.2cm}\\
    Department of Mathematics, IIT Bombay, India}
  \maketitle
}

\begin{abstract}
We revisit the RAndom Projection $T^2$-Test (RAPTT) proposed by \citet{srivastava2016raptt}. By means of a counterexample with projected dimension $k=1$, we show that, for fixed sample sizes and dimensions, the null distribution of the RAPTT statistic can depend on the common population covariance matrix for every finite number $m\geq2$ of projections and in the limit as $m\to\infty$. We propose a permutation calibration of the RAPTT statistic, referred to as P-RAPTT. Under the Gaussian two-sample model, P-RAPTT has finite-sample level control. Further, for projected dimension $k\geq2$, the permutation rank has an exact discrete uniform distribution under the null hypothesis, yielding exact size at attainable significance levels. For a fixed number of projections, we establish consistency under the projected-signal condition used in RAPTT, provided that rejection is attainable at the prescribed significance level. We also develop a QR-based algorithm for computing P-RAPTT. A simulation study illustrates the finite-sample calibration of P-RAPTT and the effect of the correction on the empirical size and power of RAPTT.
\end{abstract}

\noindent%

\medskip
\section{Introduction}
Random projection methods have been used for high-dimensional two-sample testing when the sample covariance matrix is singular. \cite{lopes2011more} proposed a projected Hotelling statistic, while \cite{thulin2014high} considered random coordinate subspaces and permutation calibration. \cite{srivastava2016raptt} proposed RAPTT, which combines the $p$-values of projected Hotelling tests by averaging over independent random projections. Subsequent studies include Bayesian combinations of projected tests \citep{zoh2018powerful}, random-selection methods \citep{qiu2021two}, and projections for testing with high-dimensional responses \citep{runze2022linear}. \cite{wu2025improved} investigated alternative projection and aggregation strategies.

The present article revisits the calibration of RAPTT. In RAPTT, the cutoff for the average of the projected $p$-values is estimated by simulation under a chosen common population covariance matrix. The justification for this calibration is based on Theorem~2 of \cite{srivastava2016raptt}, which asserts that, for fixed sample sizes and dimensions, the limiting null distribution of the RAPTT statistic is invariant with respect to the common population covariance matrix as the number of projections increases. We show, by means of a counterexample, that this assertion does not hold in general. In fact, the counterexample also establishes that the null distribution can depend on the common population covariance matrix for every finite number $m\geq2$ of projections. Although each projected $p$-value has a uniform null distribution, the dependence between the projected $p$-values, computed from the same observations, can depend on the population covariance matrix. We therefore retain the RAPTT statistic and propose a permutation calibration, referred to as P-RAPTT.

Under the original Gaussian two-sample model, the proposed permutation calibration provides finite-sample level control for every permitted finite number of projections and reference allocations. For projected dimension $k\geq2$, we establish that, after identifying complementary allocations when the sample sizes are equal, the aggregate scores corresponding to distinct allocations are almost surely different. This yields an exactly uniform permutation rank, conditional on the projection collection, and exact size at attainable significance levels. We further establish consistency under the projected-signal condition used in RAPTT, for a fixed number of projections, without requiring a prescribed growth rate for the number of reference allocations, provided that rejection is attainable at the prescribed significance level. The consistency result imposes no separate restriction on the covariance matrix beyond positive definiteness and the projected-signal condition. To facilitate computation, we develop a QR-based representation that avoids repeated factorization of the allocation-specific projected covariance matrices.

We examine the empirical consequences of the correction using the simulation settings of the original RAPTT paper. Within each repetition, RAPTT and P-RAPTT use the same observations and realized projection matrices, so that their observed aggregate is identical. This matched design isolates the effect of changing the calibration. The simulation results illustrate the finite-sample calibration of P-RAPTT and show that the change in calibration can either increase or decrease the rejection probability under both the null and alternative hypotheses. In particular, the power comparisons highlight the importance of accounting for the corresponding null rejection probabilities when comparing the two procedures.

The paper is organized as follows. Section~\ref{sec2} recalls RAPTT and provides the counterexample. Section~\ref{sec:PRAPTT} introduces P-RAPTT, and Section~\ref{sec:theoretical_results} establishes its theoretical properties. Section~\ref{sec:fast} develops an efficient computation, while Section~\ref{sec:choiceB} discusses the choice of the number of reference allocations. Section~\ref{sec:simulation} presents the simulation study, and Section~\ref{sec:conclusion} concludes. The proofs are given in the Appendix, with additional numerical analyses in the supplementary material.

\section{RAPTT: Summary and Counterexample}\label{sec2}
We first recall the RAPTT statistic and its calibration under the Gaussian two-sample model. We then show, by means of a counterexample, that its null distribution can depend on the common population covariance matrix, both for a finite number of projections and in the limit as the number of projections increases.

Let $\boldsymbol{X}\in\mathbb R^{n_1\times p}$ and $\boldsymbol{Y}\in\mathbb R^{n_2\times p}$ be independent Gaussian data matrices with iid rows distributed as $\mathcal{N}_p(\mu_1,\Sigma)$ and $\mathcal{N}_p(\mu_2,\Sigma)$, respectively, where $\Sigma$ is positive definite and $n_1,n_2\geq2$. Let $N=n_1+n_2$ and $n=N-2$.

A random matrix $\boldsymbol{R}\in\mathbb{R}^{p\times k}$ is RAPTT admissible if it satisfies the following:
\begin{enumerate}[(i)]
     \item $1\leq k<\min(n,p)$; $\boldsymbol{R}$ is independent of $(\boldsymbol{X},\boldsymbol{Y})$; and $\boldsymbol{R}^\top \boldsymbol{R}=\boldsymbol{I}_k$ almost surely.
    \item For any non-zero $\delta\in\mathbb{R}^p$,  $\|\delta^\top\boldsymbol{R}\|_2^2$ has a continuous distribution with $E(\|\delta^\top\boldsymbol{R}\|_2^2)<\infty$.
\end{enumerate}
Let $\mathcal{R}=(\boldsymbol{R}_1,\ldots,\boldsymbol{R}_m)$ be a collection of iid RAPTT-admissible projection matrices of size $p\times k$, independent of $(\boldsymbol{X},\boldsymbol{Y})$. To test the hypothesis 
\begin{equation}\label{eq:hypothesis}
H_0:\mu_1=\mu_2 \quad \text{vs.} \quad H_1:\mu_1\ne\mu_2, 
\end{equation}
the RAPTT aggregate statistic is given by:
\begin{equation}\label{raptt_stats}
\bar{\theta}^*_m
=\frac{1}{m}\sum_{i=1}^m \theta_i^*\ ; \qquad 
\theta_i^*:=\left[1-F_{k,n-k+1}\left(\frac{n-k+1}{nk}T_{\boldsymbol{R}_i}^2\right)\right],
\end{equation}
where $F_{k,n-k+1}(\cdot)$ is the central $F$-distribution function with degrees of freedom $(k,n-k+1)$ and 
\begin{equation}\label{eq:Projected_hotelling_T2}
T_{\boldsymbol{R}_i}^2=\kappa
(\overline X-\overline Y)^\top \boldsymbol{R}_{i}
\left(\boldsymbol{R}_{i}^\top S \boldsymbol{R}_{i}\right)^{-1}\boldsymbol{R}_{i}^\top (\overline X-\overline Y);\quad  \kappa:=\frac{n_1n_2}{n_1+n_2}.
\end{equation}
Here, $\overline{X}=n_1^{-1}\boldsymbol{X}^\top\mathbf{1}_{n_1}$ and  $\overline{Y}=n_2^{-1}\boldsymbol{Y}^\top\mathbf{1}_{n_2}$ denote the sample mean vectors, and $S$ denotes the pooled sample covariance matrix, given  by 
\[
S=\frac{1}{n}\left(
\boldsymbol{X}^\top \boldsymbol{H}_{n_1}\boldsymbol{X}+\boldsymbol{Y}^\top \boldsymbol{H}_{n_2}\boldsymbol{Y}
\right),
\qquad\text{where }
\boldsymbol{H}_{n_j}=\boldsymbol{I}_{n_j}
-\frac{1}{n_j}\mathbf{1}_{n_j}\mathbf{1}_{n_j}^\top\ \ \  j\in\{1,2\}.
\]
Throughout, $\boldsymbol{1}_q$ denotes the $q$-dimensional vector of ones and $\boldsymbol{I}_q$ denotes the identity matrix of order $q$. Under the Gaussian model, $\boldsymbol{R}_i^\top S\boldsymbol{R}_i$ is positive definite almost surely (see Lemma~1 of \cite{srivastava2016raptt}). Hence, the projected Hotelling statistic in \eqref{eq:Projected_hotelling_T2} is well defined almost surely. Under $H_0$, conditional on $\boldsymbol{R}_i$,
\[
\frac{n-k+1}{nk}T_{\boldsymbol{R}_i}^{2}
\sim F_{k,n-k+1},
\]
and hence $\theta_i^*\mid\boldsymbol{R}_i \sim\operatorname{Uniform}(0,1)$. Although the projection matrices are independent, the projected $p$-values are computed from the same observations and are therefore not necessarily independent. More specifically, conditional on $(\boldsymbol{X},\boldsymbol{Y})$, the projected $p$-values are iid, whereas their unconditional dependence can be influenced by the common population covariance matrix. Under $H_0$, the RAPTT statistic is invariant under a common translation of the observations. Thus, its null distribution does not depend on the common population mean.

For a fixed covariance matrix $\Sigma$, let $u_\alpha(\Sigma)$ denote the lower $\alpha$-quantile of the null distribution of $\bar\theta_m^*$, with dependence on the sample sizes, dimensions, number of projections and projection distribution suppressed. RAPTT estimates this cutoff by simulation under a chosen common covariance matrix and rejects $H_0$ when the observed aggregate is smaller than the estimated cutoff. This calibration relies on the covariance-invariance assertion in Theorem~2 of \cite{srivastava2016raptt}. The following proposition shows that the null distribution of the RAPTT aggregate need not be covariance invariant, either for finite $m\geq2$ or in the limit as $m\to\infty$.

\begin{proposition}[Failure of covariance invariance]\label{counter_ex}
\it Let $p=2$, $k=1$, and let $n_1,n_2>1$ be fixed. Suppose that the rows of the data matrices $\boldsymbol{X}$ and $\boldsymbol{Y}$ are independently drawn from $\mathcal{N}_2(\boldsymbol{0},\Sigma_\lambda)$, where $\Sigma_\lambda :=\operatorname{diag}(\lambda,1)$ and $\lambda>0$. Let $\{\Phi_i\}_{i\ge1}$ be a sequence of iid $\operatorname{Uniform}(0,2\pi)$ random variables,  independent of $\boldsymbol{X}$ and $\boldsymbol{Y}$. Further, set projection matrices $\boldsymbol{R}_i:=[\cos\Phi_i \ \sin\Phi_i]^\top $ for $i\ge 1$. Then,
\begin{enumerate}[(a)]
    \item $\{\boldsymbol{R}_i\}_{i\ge 1}$ is an iid sequence of RAPTT admissible projection matrices.
    \item For each fixed $\lambda>0$, let $\bar\theta_{m,\lambda}^*$ denote the RAPTT aggregate under $\Sigma_\lambda$. Then, as $m\to\infty$,
\[
\bar\theta_{m,\lambda}^*
\xrightarrow{L^2} M_\lambda,
\qquad
M_\lambda
=E(\theta_{1,\lambda}^*\mid \boldsymbol{X},\boldsymbol{Y}).
\]
The distribution of $M_\lambda$ is not invariant with respect to $\lambda$. In particular, there exists a finite $\lambda_0>1$ such that $M_{\lambda_0}$ and $M_1$ have different distributions. Further, $\operatorname{Var}(\bar\theta_{m,\lambda_0}^{*})>\operatorname{Var}(\bar\theta_{m,1}^{*})$ for any $m\geq2$.
\end{enumerate} 
\end{proposition}

\begin{remark}[Scope of the correction]
Under $H_0$, each projected $p$-value is uniformly distributed on $(0,1)$. For the projection distribution in Proposition~\ref{counter_ex}, the conditional iid property of the projected $p$-values gives
\[
\operatorname{Var}(\bar{\theta}_{m,\lambda}^*)
=
\frac{1}{12m}
+
\frac{m-1}{m} \operatorname{Var}(M_\lambda).
\]
Thus, increasing the number of projections reduces the variability attributable to the random generation of projection matrices, while the variability of the conditional mean $M_\lambda$ persists.

Proposition~\ref{counter_ex} shows that $\operatorname{Var}(M_\lambda)$ can depend on $\Sigma_\lambda$. Thus, a cutoff obtained by simulation under a chosen common covariance matrix need not provide valid calibration under another covariance matrix. Although the counterexample uses $k=1$, it suffices to disprove the general covariance-invariance assertion in Theorem~2 of \citet{srivastava2016raptt}. The proposition does not, however, characterize covariance dependence for $k\geq 2$ or determine the direction of the size distortion at a specified significance level. We therefore retain the RAPTT aggregate and consider a permutation calibration.
\end{remark}

\begin{remark}[On the proof of Theorem~2 of RAPTT]
The proof of Theorem~2 in the supplementary material of \cite{srivastava2016raptt} claims that $E_{\boldsymbol{X},\boldsymbol{Y}}\left[\left\{E_{\boldsymbol{R}_1}(\theta_1^*\mid\boldsymbol{X},\boldsymbol{Y})\right\}^{r}\right]$ is invariant with respect to $\Sigma$ under $H_0$, for every positive integer $r$; see equation~(22) therein. By considering $r$ independent projections, the conditional iid property of the projected $p$-values given $\boldsymbol{X}$ and $\boldsymbol{Y}$ gives
$$E_{\boldsymbol{X},\boldsymbol{Y}}
\left[\left\{E_{\boldsymbol{R}_1}
(\theta_1^*\mid\boldsymbol{X},\boldsymbol{Y})\right\}^{r}\right]
=E\left(\prod_{i=1}^{r}\theta_i^*\right).$$
Equation~(24) therein establishes the invariance of the marginal moment $E\{(\theta_1^*)^r\}$ with respect to $\Sigma$. However, equation~(25) involves the joint moment $E\left(\prod_{i=1}^r\theta_i^*\right)$.

In particular, for $r=2$, under the assumptions of Proposition~\ref{counter_ex}, we have
\[
E\{(\theta_{1,\lambda}^*)^2\}
=\frac13,
\qquad
E(\theta_{1,\lambda}^*\theta_{2,\lambda}^*)
=\frac14+\operatorname{Var}(M_\lambda).
\]
The marginal second moment is invariant with respect to $\lambda$, whereas the joint moment can depend on $\lambda$. Thus, the claimed invariance in equation~(22) of the supplementary material of \citet{srivastava2016raptt} fails for $r=2$.
\end{remark}

\begin{remark}[Extension to higher dimensions]\label{rem:highdim}
The counterexample in Proposition~\ref{counter_ex} is not restricted to $p=2$. For any fixed $p\geq2$, consider $k=1$ and $\Sigma_\lambda=\operatorname{diag}(\lambda,1,\ldots,1)$, where $\lambda>0$. Let $n_1,n_2>1$ be fixed, and suppose that the rows of the data matrices $\boldsymbol{X}$ and $\boldsymbol{Y}$ are independently drawn from $\mathcal{N}_p(\boldsymbol{0},\Sigma_\lambda)$. Let $\{\boldsymbol{R}_i\}_{i\geq1}$ be a sequence of iid projection vectors uniformly distributed on the unit sphere in $\mathbb{R}^p$, independent of $(\boldsymbol{X},\boldsymbol{Y})$. Then both conclusions of Proposition~\ref{counter_ex} continue to hold. In particular, covariance invariance can fail even when $p>n$. A proof is given in Appendix~\ref{subsec:A1}.
\end{remark}

\section{P-RAPTT Procedure}\label{sec:PRAPTT}
We now consider a permutation calibration of the RAPTT statistic by reallocating the pooled observations to the two groups, while retaining the same collection of random projection matrices $\mathcal{R}$ for all allocations.

Let $\boldsymbol{W}=[\boldsymbol{X}^\top,\boldsymbol{Y}^\top]^\top \in\mathbb{R}^{N\times p}$. An allocation $g$ is a subset of $\{1,\ldots,N\}$ with cardinality $n_1$. Let $g^c$ denote its complement in $\{1,\ldots,N\}$, and define $\boldsymbol{X}_g:=\boldsymbol{W}[g,\cdot]$ and $\boldsymbol{Y}_g:=\boldsymbol{W}[g^c,\cdot]$, where $\boldsymbol{W}[g,\cdot]$ denotes the submatrix of $\boldsymbol{W}$ formed by the rows indexed by $g$. The corresponding RAPTT aggregate and projected Hotelling statistics are given by
\begin{equation}\label{eq:g_allocate_raptt_stats}
\bar{\theta}^*_{m,g}
=\frac1m\sum_{i=1}^m \theta_{i,g}^*; \quad\text{ with }\ \theta_{i,g}^*= 
1-F_{k,n-k+1}\left(\frac{n-k+1}{nk}T_{\boldsymbol{R}_i,g}^2\right),
\end{equation}
where
\begin{equation}\label{eq:g_allocated_Projected_hotelling_T2}
T_{\boldsymbol{R}_i,g}^2=\kappa
(\overline{X}_g-\overline{Y}_g)^\top \boldsymbol{R}_{i}
\left(\boldsymbol{R}_{i}^\top S_g \boldsymbol{R}_{i}\right)^{-1}\boldsymbol{R}_{i}^\top (\overline{X}_g-\overline{Y}_g), 
\end{equation}
and 
\begin{align}
\overline{X}_g&=\frac1{n_1}\boldsymbol{X}_g^\top\boldsymbol{1}_{n_1},\  \overline{Y}_g=\frac1{n_2}\boldsymbol{Y}_g^\top\boldsymbol{1}_{n_2}\label{eq:barX_g_def}\\
S_g&:=\frac1{n}(\boldsymbol{X}_g^\top\boldsymbol{H}_{n_1}\boldsymbol{X}_g+\boldsymbol{Y}_g^\top\boldsymbol{H}_{n_2}\boldsymbol{Y}_g); \quad    \boldsymbol{H}_{n_j}=\boldsymbol{I}_{n_j}-\frac1{n_j}\boldsymbol{1}_{n_j}\boldsymbol{1}_{n_j}^\top \ \text{ for } j=1,2. \label{eq:S_g_def}
\end{align}
The statistics in \eqref{eq:g_allocate_raptt_stats} and \eqref{eq:g_allocated_Projected_hotelling_T2} are defined wherever the required matrix inverses exist.

Note that, for $g_0:=\{1,\ldots,n_1\}$, $\bar\theta_{m,g_0}^*=\bar\theta_m^*$. When $n_1=n_2$, exchanging the two groups changes the sign of the sample mean difference but leaves the pooled sample covariance matrix unchanged. Hence, the projected Hotelling statistics and the corresponding aggregates are identical for complementary allocations, i.e., $\bar\theta_{m,g}^*=\bar\theta_{m,g^c}^*$. In the balanced case, we therefore retain the allocation from each complementary pair that contains observation~1. Thus, the effective allocation space is defined as
\begin{align}\label{eq:allocation_space}
    \mathcal{G}:=\begin{cases}
    \{g\subseteq\{1,2,\ldots,N\}: |g|=n_1\} & \mbox{if }n_1\ne n_2\\
    \{g\subseteq\{1,2,\ldots,N\}: 1\in g, |g|=n_1\}& \mbox{if } n_1=n_2
    \end{cases}.
\end{align}
Its cardinality $G=|\mathcal{ G}|$ is
\begin{align}\label{eq:G_def}
    G:=|\mathcal{G}|=\begin{cases}
    {N\choose{n_1}} & \mbox{if }n_1\ne n_2\\
    {\frac12} {N\choose{n_1}} & \mbox{if } n_1=n_2
    \end{cases}.
\end{align}
In the balanced case, each effective allocation represents exactly two complementary allocations having identical aggregate scores. Thus, complete enumeration over $\mathcal{G}$ yields the same permutation $p$-value as complete enumeration over all $\binom{N}{n_1}$ allocations.

Under the Gaussian model, conditional on $\mathcal{R}$, the joint distribution of $\boldsymbol{W}$ is absolutely continuous under both $H_0$ and $H_1$. Therefore, by Lemma~\ref{lem:lemma~2}(a) in Appendix~\ref{Appendix:A2} and the finiteness of $\mathcal{G}$, the projected pooled covariance matrices $\boldsymbol{R}_i^\top S_g\boldsymbol{R}_i$ are simultaneously positive definite almost surely for all $i=1,\ldots,m$ and $g\in\mathcal{G}$. This argument also applies to allocations that place observations from both populations in the same group. Therefore, all the statistics in \eqref{eq:g_allocate_raptt_stats} and \eqref{eq:g_allocated_Projected_hotelling_T2} corresponding to the effective allocations are well defined almost surely.

For $1\leq B<G$, let $g_1,\ldots,g_B$ be drawn sequentially and uniformly without replacement from $\mathcal{G}\setminus\{g_0\}$, independently of $(\boldsymbol{W},\mathcal{R})$. This sampling scheme is known as simple random sampling without replacement (SRSWOR). The aggregate scores corresponding to $g_0,g_1,\ldots,g_B$ are computed using the same projection collection $\mathcal{R}$. Since smaller aggregate scores provide evidence against $H_0$, the Monte Carlo permutation $p$-value is given by
\begin{equation}\label{eq:PRAPTT_Stats}
    \vartheta_B=\frac{1+\sum_{b=1}^B I\left(\bar{\theta}_{m,g_b}^*\le \bar{\theta}_{m,g_0}^*\right)}{B+1}.
\end{equation}
The quantity $(B+1)\vartheta_B$ is the rank of the observed RAPTT aggregate among the $B+1$ aggregate scores arranged in increasing order, with ties assigned their largest rank. For a chosen significance level $\alpha\in(0,1)$, P-RAPTT rejects $H_0$ when $\vartheta_B\leq\alpha$.

\section{Theoretical Results}\label{sec:theoretical_results}
We first establish in Theorem~\ref{thm:ND} that, for $k\geq2$, the RAPTT aggregate scores corresponding to distinct effective allocations are almost surely different. This result, together with the exchangeability of the pooled observations under $H_0$, yields the exact null distribution of the permutation rank for the sampling scheme described in Section~\ref{sec:PRAPTT}. Theorem~\ref{thm:exactness of test} establishes finite-sample level control even in the presence of ties. Finally, Theorem~\ref{thm3} establishes consistency of P-RAPTT under the projected-signal condition used in RAPTT.

\begin{theorem}[Non-degeneracy of allocation scores]\label{thm:ND}
Let $n_1,n_2\ge 2$, $2\le k<\min(n,p)$, and $1\le m<\infty$. Let the rows of the pooled random matrix $\boldsymbol{W}\in\mathbb R^{N\times p}$ be mutually independent Gaussian vectors with a common positive-definite covariance matrix $\Sigma$, allowing different row means. Let $\mathcal{ R}=(\boldsymbol{R}_1, \boldsymbol{R}_2,\ldots,\boldsymbol{R}_m)$ be a collection of random matrices of size $p\times k$, independent of $\boldsymbol{W}$, such that $\operatorname{rank}(\boldsymbol{R}_i)=k$ almost surely for $i=1,\ldots,m$. Then
\begin{equation}\label{eq:nd_result}
P\left(
\bar{\theta}_{m,g}^*\neq\bar{\theta}_{m,h}^*
\text{ for all }g,h\in\mathcal{G},\ g\neq h
\mid\mathcal{R}
\right)=1
\quad\text{almost surely}.
\end{equation}
\end{theorem}

\begin{remark}[Non-degeneracy]
Under the dimension assumptions of Theorem~\ref{thm:ND}, its proof only requires that the joint distribution of $\boldsymbol{W}$ be absolutely continuous with respect to Lebesgue measure on $\mathbb{R}^{N\times p}$ and that  $\boldsymbol{W}$ be independent of $\mathcal{R}$. Further, neither semiorthogonality nor independence among the projection matrices is required; it suffices that each projection matrix has full column rank almost surely. Thus, the absence of ties is not an additional assumption under the Gaussian model.
\end{remark}

\begin{theorem}[Finite-sample calibration of P-RAPTT]\label{thm:exactness of test}
Let $n_1,n_2\ge2$, $1\le k< \min(n,p)$, $1\le m<\infty$ and $1\le B<G$. Under $H_0$, let rows of the pooled data matrix $\boldsymbol{W}$ be iid $\mathcal{N}_p(\boldsymbol{\mu},\Sigma)$ with $\Sigma>0$. Let $\mathcal{R}=(\boldsymbol{R}_1,\boldsymbol{R}_2,\ldots,\boldsymbol{R}_m)$ be the collection of iid RAPTT admissible projection matrices, independent of $\boldsymbol{W}$. Let $g_1,\ldots,g_B$ be sampled from $\mathcal{G}\setminus\{g_0\}$ according to the SRSWOR scheme described in Section~\ref{sec:PRAPTT}, independently of $(\boldsymbol{W},\mathcal{R})$. Then, for any $\alpha\in(0,1)$, the following hold.
\begin{enumerate}[(i)]
\item The Monte Carlo P-RAPTT satisfies
\[
P_{H_0}\left(
\vartheta_B\le\alpha\mid\mathcal R
\right)
\le
\frac{\lfloor\alpha(B+1)\rfloor}{B+1}
\le\alpha
\qquad\text{almost surely}.
\]
\item If $k\ge2$, then
\[
P_{H_0}\left(
(B+1)\vartheta_B=r\mid\mathcal R
\right)
=\frac{1}{B+1},
\qquad r=1,\ldots,B+1 \ \text{almost surely}.
\]
Further,
\[
P_{H_0}\left(
\vartheta_B\le\alpha\mid\mathcal R
\right)
=
\frac{\lfloor\alpha(B+1)\rfloor}{B+1}
\qquad\text{almost surely}.
\]
In particular, the rejection probability equals $\alpha$ whenever $\alpha(B+1)$ is an integer.
\end{enumerate}
\end{theorem}

\begin{remark}[Finite-sample calibration]\label{remark5}
Under $H_0$, the pooled observations are exchangeable conditional on $\mathcal{R}$. This exchangeability yields the finite-sample level bound in Theorem~\ref{thm:exactness of test}(i), even in the presence of ties. For $k\geq2$, Theorem~\ref{thm:ND} rules out ties between distinct effective allocations almost surely, giving the exact rank distribution in Theorem~\ref{thm:exactness of test}(ii). Both conclusions hold for every positive-definite common population covariance matrix $\Sigma$, irrespective of whether the null distribution of the RAPTT aggregate depends on $\Sigma$.

More generally, the conclusions of Theorem~\ref{thm:exactness of test} continue to hold, in their respective dimension ranges, whenever the pooled observations are exchangeable with a jointly absolutely continuous distribution and the full-column-rank projection collection is independent of the observations, with the same allocation sampling scheme. In this setting, the $F$-tail probabilities in \eqref{eq:g_allocate_raptt_stats} serve as allocation scores. Equality of the population means alone, however, does not ensure exchangeability.
\end{remark}

\begin{theorem}[Consistency under the RAPTT alternatives]\label{thm3}
Under the Gaussian two-sample model of Section~\ref{sec2}, let $H_1^*$ denote a sequence of alternative hypotheses. Suppose that \linebreak $n_1,n_2,p,k\to\infty$, with $n=n_1+n_2-2$, such that
\[
1\le k<\min(n,p),
\qquad
\frac{k}{n}\longrightarrow c\in(0,1).
\]
Let $m\ge1$ be fixed. For each sample size, generate iid RAPTT-admissible projection matrices $\mathcal{ R}=(\boldsymbol{R}_1,\ldots,\boldsymbol{R}_m)$ independently of $\boldsymbol{W}$. Assume that
\begin{align}\label{eq:thm3_alternate_cond}
\frac{\sqrt n\,\kappa\Delta_{\boldsymbol{R}_1}}{k}
\xrightarrow{P_{\boldsymbol{R}_1}}\infty \quad \text{where }\Delta_{\boldsymbol{R}_1}
:=
(\mu_1-\mu_2)^\top
\boldsymbol{R}_1(\boldsymbol{R}_1^\top\Sigma \boldsymbol{R}_1)^{-1}\boldsymbol{R}_1^\top
(\mu_1-\mu_2).
\end{align}
Here, the convergence in probability is with respect to the distribution of $\boldsymbol{R}_1$. Fix $\alpha\in(0,1)$. Let $B_n$ be a deterministic sequence of positive integers satisfying
\[
1\leq B_n<G,\qquad
\lfloor\alpha(B_n+1)\rfloor\geq1.
\]
Let $g_1,\ldots,g_{B_n}$ be sampled from $\mathcal{G}\setminus\{g_0\}$ according to the SRSWOR scheme described in Section~\ref{sec:PRAPTT}, independently of $(\boldsymbol{W},\mathcal{R})$. Then
\begin{align}\label{eq:thm3_result}
P_{H_1^*}(\vartheta_{B_n}\le\alpha)\longrightarrow1.
\end{align}
\end{theorem}

\begin{remark}[Relation to RAPTT]
The quantity $\Delta_{\boldsymbol{R}_1}$ in \eqref{eq:thm3_alternate_cond} is the squared Mahalanobis distance between the projected population means. Further, $\kappa\Delta_{\boldsymbol{R}_1}$ is the noncentrality parameter of the scaled projected Hotelling statistic corresponding to the observed allocation. Since $k/n\to c\in(0,1)$, condition \eqref{eq:thm3_alternate_cond} is equivalent to $\frac{\kappa\Delta_{\boldsymbol{R}_1}}{\sqrt{k}} \xrightarrow{P_{\boldsymbol{R}_1}}\infty$. Thus, the projected noncentrality parameter is required to grow faster than $\sqrt{k}$ in probability.

Condition~(6) in Theorem~1(b) of \citet{srivastava2016raptt} requires $P_{\boldsymbol{R}_1}(\sqrt n\,\kappa\Delta_{\boldsymbol{R}_1}/k\ \geq\delta_n)\to1$ for some deterministic sequence $\delta_n\to\infty$. This is equivalent to \eqref{eq:thm3_alternate_cond}, since the sequence $\delta_n$ can be chosen to diverge sufficiently slowly. Theorem~3 of \citet{srivastava2016raptt} uses this projected-signal condition to establish the consistency of RAPTT for fixed $m$. P-RAPTT retains the same condition. No limiting ratio between $n_1$ and $n_2$ or additional restriction on $\Sigma$ is imposed. Further, no prescribed rate of growth of $B_n$ is required, provided that $1\leq B_n<G$ and rejection is attainable at the chosen significance level.
\end{remark}

\begin{corollary}[Limiting permutation \(p\)-value]\label{corr1}
Let the assumptions of Theorem~\ref{thm3} hold. Then
\[
\vartheta_{B_n}-\frac{1}{B_n+1}
\xrightarrow{L^1}0
\qquad\text{and hence}\qquad
\vartheta_{B_n}-\frac{1}{B_n+1}
\xrightarrow{P_{H_1^*}}0.
\]
In particular, for fixed $B$, $\vartheta_B\xrightarrow{P_{H_1^*}}1/(B+1)$. If $B_n\to\infty$, then $\vartheta_{B_n}\xrightarrow{P_{H_1^*}}0$.
\end{corollary}

\begin{remark}[Finite reference count]
For fixed $B$, the smallest attainable Monte Carlo permutation $p$-value is $1/(B+1)$. Since $\vartheta_B$ takes values in $\{1/(B+1),2/(B+1),\ldots,1\}$, Corollary~\ref{corr1} implies that, under the alternatives of Theorem~\ref{thm3},
\[
P_{H_1^*}\left(\vartheta_B=\frac{1}{B+1}\right)
\longrightarrow 1.
\]
Thus, P-RAPTT is consistent even with a fixed number of reference allocations whenever~$1/(B+1)\leq\alpha$.
\end{remark}

\section{Fast computation of P-RAPTT}\label{sec:fast}
A direct computation of P-RAPTT requires the computation and factorization of the projected pooled covariance matrix corresponding to each allocation and each projection matrix. We now show that, for a given projection matrix, the projected Hotelling statistics corresponding to all allocations can be computed using a single QR factorization.

For $g\in\mathcal{G}$, let $a_g\in\mathbb{R}^N$ be the allocation contrast vector defined as follows: \begin{align}\label{eq:sec_fast_def_contrast_allocation}
(a_g)_j=
\begin{cases}            
1/n_1 & \text{ if } j\in g\\
            -1/n_2&\text{ if } j\notin g
\end{cases}, \quad\text{for }  j\in\{1,2,\ldots,N\}. 
    \end{align}
Since $|g|=n_1$, $a_g^\top a_g=\frac1\kappa$ where $\kappa=\frac{n_1n_2}{n_1+n_2}$; and $\mathbf1_N^\top a_g=0$. Let $\boldsymbol{H}_{N}:=\boldsymbol{I}_{N}-\frac1{N}\boldsymbol{1}_{N}\boldsymbol{1}_{N}^\top$. Equations   \eqref{eq:g_allocated_Projected_hotelling_T2}--\eqref{eq:S_g_def} and \eqref{eq:sec_fast_def_contrast_allocation} give
\begin{align}
& \overline{X}_g-\overline{Y}_g=\boldsymbol{W}^\top a_g;  \quad
S_g=\frac1n\boldsymbol{W}^\top \boldsymbol{H}_g\boldsymbol{W} \ \text{ where } \boldsymbol{H}_g=\boldsymbol{H}_N-\kappa a_g a_g^\top,\label{eq:sec_fast_S_g_contrast_allocation}\\
\text{and }\quad  & T_{\boldsymbol{R}_i,g}^2=\kappa
a_g^\top\boldsymbol{W} \boldsymbol{R}_{i}
\left(\boldsymbol{R}_{i}^\top S_g \boldsymbol{R}_{i}\right)^{-1}\boldsymbol{R}_{i}^\top \boldsymbol{W}^\top a_{g}. \label{eq:sec_fast_g_contrast_Projected_hotelling_T2}
\end{align}
For $i\in\{1,2,\ldots,m\}$, let 
\begin{align}\label{eq:sec5_def_C_v}
C_i:=\boldsymbol{R}_i^\top \boldsymbol{W}^\top \boldsymbol{H}_N\boldsymbol{W}\boldsymbol{R}_i; \quad v_{i,g}:=\boldsymbol{R}_i^\top \boldsymbol{W}^\top a_g.
\end{align}
Then, by using \eqref{eq:sec_fast_S_g_contrast_allocation} and \eqref{eq:sec5_def_C_v}, we have
\begin{equation}\label{eq:sec5_simplified_projected_Sg}
n\boldsymbol{R}_i^\top S_g\boldsymbol{R}_i
=C_i-\kappa v_{i,g}v_{i,g}^\top\quad \text{ for } i=1,2\ldots,m.
\end{equation}
Equation~\eqref{eq:sec5_simplified_projected_Sg} gives the usual decomposition of the total projected scatter $C_i$ into the within-group scatter $n\boldsymbol{R}_i^\top S_g \boldsymbol{R}_i$ and the between-group scatter $\kappa v_{i,g}v_{i,g}^\top$. The total projected scatter is common to all allocations, whereas the between-group scatter is an allocation-dependent matrix of rank at most one. Since the within-group scatter is positive definite almost surely for all $i$ and $g$, so is $C_i$. For $i\in\{1,\ldots,m\}$, let
\begin{align}\label{eq:sec_fast_def_omega}
\omega_{i,g}
:=\kappa v_{i,g}^\top C_i^{-1}v_{i,g}.
\end{align}
By the matrix determinant lemma
(see Theorem~18.1.1 of \citet{harville1997})
and \eqref{eq:sec5_simplified_projected_Sg}, we have
\[
\det(n\boldsymbol{R}_i^\top S_g\boldsymbol{R}_i)
=\det(C_i)(1-\omega_{i,g}).
\]
Since $\boldsymbol{R}_i^\top S_g\boldsymbol{R}_i>0$ and $C_i>0$,
we have $0\leq\omega_{i,g}<1$. By using \eqref{eq:sec_fast_def_omega}, multiplying \eqref{eq:sec5_simplified_projected_Sg} on the right
by $C_i^{-1}v_{i,g}$ yields
\begin{align}\label{eq:sec5_simplify_projected_Sg_step2}
(n\boldsymbol{R}_i^\top S_g\boldsymbol{R}_i)C_i^{-1}v_{i,g}
=(1-\omega_{i,g})v_{i,g}.
\end{align}
Therefore, by using \eqref{eq:sec5_simplify_projected_Sg_step2},
\begin{equation}\label{eq:sec5_simplify_projected_Sg_step3}
(\boldsymbol{R}_i^\top S_g\boldsymbol{R}_i)^{-1}v_{i,g}
=\frac{n}{1-\omega_{i,g}}C_i^{-1}v_{i,g}.    
\end{equation}
Now, by using \eqref{eq:sec_fast_g_contrast_Projected_hotelling_T2}, \eqref{eq:sec5_def_C_v}, \eqref{eq:sec_fast_def_omega} and \eqref{eq:sec5_simplify_projected_Sg_step3}, we have
\begin{align}\label{eq:sec_fast_fast_projected_T2_Rg}
T_{\boldsymbol{R}_i,g}^2
=\frac{n\omega_{i,g}}{1-\omega_{i,g}}.
\end{align}
Equation~\eqref{eq:sec_fast_fast_projected_T2_Rg} requires one factorization per projection. We evaluate the allocation-specific quadratic forms using the thin QR factorization
\begin{align}\label{eq:sec_fast_QR_HNWR}
\boldsymbol{H}_N\boldsymbol{W}\boldsymbol{R}_i
=
Q_iK_i,
\qquad Q_i^\top Q_i=\boldsymbol{I}_k,
\end{align}
where $Q_i\in\mathbb R^{N\times k}$ and $K_i$ is a nonsingular upper triangular matrix. Therefore, since $\mathbf1_N^\top a_g=0$ implies $\boldsymbol{H}_Na_g=a_g$, we have
\begin{align}\label{eq:sec_fast_QR_simpli}
  \boldsymbol{R}_i^\top \boldsymbol{W}^\top a_g=\boldsymbol{R}_i^\top \boldsymbol{W}^\top\boldsymbol{H}_N^\top a_g=K_i^\top Q_i^\top a_g; \quad  \boldsymbol{R}_i^\top \boldsymbol{W}^\top
\boldsymbol{H}_N
\boldsymbol{W}\boldsymbol{R}_i=K_i^\top K_i.
\end{align}
Thus, by using \eqref{eq:sec_fast_QR_simpli},  \eqref{eq:sec_fast_def_omega} and \eqref{eq:sec_fast_fast_projected_T2_Rg}, we have
\begin{align}\label{eq:w_terms_Q}
\omega_{i,g}
=
\kappa\|Q_i^\top a_g\|_2^2\implies T_{\boldsymbol{R}_i,g}^{2}
=
\frac{n\kappa\|Q_i^\top a_g\|_2^2}
{1-\kappa\|Q_i^\top a_g\|_2^2}.
\end{align}
The computation based on \eqref{eq:w_terms_Q} is summarized in Algorithm~\ref{alg:fast-praptt}.
\begin{algorithm}[!htbp]
\setstretch{1.0}
\caption{Fast Monte Carlo P-RAPTT}
\label{alg:fast-praptt}

\KwIn{Data matrices
$\boldsymbol{X}\in\mathbb R^{n_1\times p}$,
$\boldsymbol{Y}\in\mathbb R^{n_2\times p}$;
integers $k,m,B$ satisfying
$n_1,n_2\ge 2$, $1\le k<\min(n,p)$, $m\ge1$,
and $1\le B<G$;
level $\alpha\in(0,1)$.}

\KwOut{Permutation $p$-value $\vartheta_B$
and P-RAPTT decision.}

Set $\boldsymbol{W}=[\boldsymbol{X}^\top,\boldsymbol{Y}^\top]^\top$,
$N=n_1+n_2$, $n=N-2$,
$\kappa=\dfrac{n_1n_2}{N}$,
and $g_0=\{1,\ldots,n_1\}$\;

Draw iid $\boldsymbol{R}_1,\ldots,\boldsymbol{R}_m$ from the prescribed RAPTT-admissible
projection distribution, independently of $\boldsymbol{W}$\;

Draw
$g_1,\ldots,g_B$ using SRSWOR from
$\mathcal G\setminus\{g_0\}$, independently of $(\boldsymbol{W},\mathcal{R})$\;

Form $A=(a_{g_0},a_{g_1},\ldots,a_{g_B})$
and initialize
$\bar\theta_{m,g_b}^*=0$,
$b=0,\ldots,B$\;

\For{$i=1,\ldots,m$}{
  Compute the thin QR factorization
  $\boldsymbol{H}_N\boldsymbol{W}\boldsymbol{R}_i=Q_iK_i$\;

  Set $U_i=Q_i^\top A$\;

  \For{$b=0,\ldots,B$}{
    Set
    $\omega_{i,g_b}
      =\kappa\|(U_i)_{\cdot,b+1}\|_2^2$  \tcp*[r]{Stop if $\omega_{i,g_b}\notin[0,1)$} 

    Set
    $x_{i,g_b}
      =\dfrac{n-k+1}{k}
       \dfrac{\omega_{i,g_b}}
             {1-\omega_{i,g_b}}$\;

    Compute
    $\theta_{i,g_b}^*
    =1-F_{k,n-k+1}(x_{i,g_b})$
    \tcp*[r]{Use the upper tail directly}

    Update
    $\bar\theta_{m,g_b}^*
      \leftarrow
      \bar\theta_{m,g_b}^*
      +m^{-1}\theta_{i,g_b}^*$\;
  }
}

Compute $\vartheta_B=
\frac{
1+\displaystyle\sum_{b=1}^{B}
I\{\bar\theta_{m,g_b}^*
\le\bar\theta_{m,g_0}^*\}
}{B+1}.$

\If{$\vartheta_B\le\alpha$}{
  \Return{$\vartheta_B$, ``Reject $H_0$''}\;
}
\Else{
  \Return{$\vartheta_B$, ``Do not reject $H_0$''}\;
}
\end{algorithm}

The representation in \eqref{eq:w_terms_Q} provides a regression interpretation of the projected Hotelling statistic. This interpretation also gives a statistical explanation of why the same QR factorization can be used for all allocations corresponding to a given projection matrix. Let $\boldsymbol{z}_g\in\mathbb{R}^N$ denote the group-membership indicator vector with $j$th entry $I\{j\in g\}$. Since
\[
\boldsymbol{H}_N \boldsymbol{z}_g=\kappa a_g
\quad\text{and}\quad
\|\boldsymbol{H}_N \boldsymbol{z}_g\|_2^2=\kappa,
\]
we have
\[
\omega_{i,g}
=
\frac{
\|Q_i^\top\boldsymbol{H}_N \boldsymbol{z}_g\|_2^2
}{
\|\boldsymbol{H}_N \boldsymbol{z}_g\|_2^2
}.
\]
Thus, $\omega_{i,g}$ is the coefficient of determination in the least-squares regression of the group-membership indicator $\boldsymbol{z}_g$ on the columns of $\boldsymbol{W}\boldsymbol{R}_i$ with an intercept. By \eqref{eq:sec_fast_fast_projected_T2_Rg}, a larger coefficient of determination corresponds to a larger projected Hotelling statistic and hence a smaller projected $p$-value.

From this regression perspective, reallocating the observations changes the response vector while leaving the projected design matrix unchanged. Consequently, the same matrix $\boldsymbol{Q}_i$ can be used to evaluate $\omega_{i,g}$ for all allocations, avoiding repeated factorization of the allocation-specific projected covariance matrices.

The centered projected data matrix $\boldsymbol{H}_N\boldsymbol{W}\boldsymbol{R}_i$ is obtained by subtracting the corresponding sample mean from each column of $\boldsymbol{W}\boldsymbol{R}_i$. The arithmetic cost of the fast P-RAPTT algorithm is $O\left(m\left\{Npk+Nk^2+N(B+1)k \right\}\right)$, excluding projection generation, allocation sampling, and scalar $F$-distribution evaluations. The allocation calculations can be processed in blocks, and computations over projections can be distributed across workers. Each worker returns partial sums for the same $B+1$ allocations.

\FloatBarrier

\section{Choice of $B$}\label{sec:choiceB}
P-RAPTT retains the number of projections $m$ used to define the RAPTT aggregate and introduces a separate reference count $B$ for permutation calibration. Theorem~\ref{thm:exactness of test} gives finite-sample validity for every permitted finite $B$. We discuss its choice in terms of the attainable significance level, Monte Carlo precision, and computation.

For a prescribed significance level $\alpha\in(0,1)$, rejection is possible only if $\alpha(B+1)\geq1$, or equivalently,
\[
B\geq\left\lceil\frac1\alpha\right\rceil-1.
\]
Since $B\leq G-1$, no permissible choice of $B$ allows rejection when $\alpha<1/G$. For $k\geq2$, Theorem~\ref{thm:exactness of test}(ii) shows that the null rejection probability equals $\alpha$ whenever $\alpha(B+1)$ is an integer. More generally, the difference between the nominal level and the actual null rejection probability satisfies
\begin{align}\label{eq:sec6_grid}
0
\le
\alpha-
\frac{\lfloor\alpha(B+1)\rfloor}{B+1}
<
\frac1{B+1}.
\end{align}
The spacing between consecutive attainable $p$-values decreases as $B$ increases. However, the difference between the nominal level and the actual null rejection probability need not decrease monotonically. For example, when $\alpha=0.05$, $k\geq2$ and $G\geq21$, the null rejection probability is $0.05$ for $B=19$ and $1/21$ for $B=20$. When computationally feasible, complete enumeration corresponds to $B=G-1$ and provides the finest available resolution, $1/G$.

The variability attributable to reference sampling can be quantified conditionally on the observations and projection collection. Let
\begin{align}
q_m:=
\frac1{G-1}
\sum_{g\in\mathcal G\setminus\{g_0\}}
I\!\left\{
\bar\theta^*_{m,g}
\le
\bar\theta^*_{m,g_0}
\right\}.
\end{align}
Given $(\boldsymbol{W},\mathcal{R})$, let $K_B=(B+1)\vartheta_B-1$. Then $K_B$ counts the number of reference allocations yielding aggregate scores no greater than the observed aggregate score. Since the reference allocations are sampled without replacement,
\[
K_B\mid(\boldsymbol{W},\mathcal{R})
\sim
\operatorname{Hypergeometric}
\left(G-1,(G-1)q_m,B\right),
\]
where the three arguments denote the population size, the number of successes in the population, and the sample size, respectively. Thus,
\begin{align}
E(\vartheta_B\mid \boldsymbol{W},\mathcal R)
&=
\frac{1+Bq_m}{B+1}\label{eq:sec6_hyper_mean}\\
\operatorname{Var}(\vartheta_B\mid \boldsymbol{W},\mathcal R)
&=
\frac{Bq_m(1-q_m)}{(B+1)^2}
\frac{G-1-B}{G-2}.\label{eq:sec6_hyper_var}
\end{align}
Equations~\eqref{eq:sec6_hyper_mean} and \eqref{eq:sec6_hyper_var} hold under both the null and alternative hypotheses. They quantify the variability attributable to repeated sampling of the reference allocations for the same observations and projection collection.

In contrast, the null rejection probability in Theorem~\ref{thm:exactness of test} is conditional on the projection collection and averages over the observations and reference allocations. For the same projection collection, the complete-permutation \(p\)-value is
\begin{align}\label{eq:sec6_complete_score_B_equal_G}
\vartheta_{G-1}
=
\frac{1+(G-1)q_m}{G}.
\end{align}
Therefore, by using \eqref{eq:sec6_complete_score_B_equal_G} and \eqref{eq:sec6_hyper_mean}, we have
\begin{align}\label{eq:sec6_cond_diff}
0\le \left[E(\vartheta_B\mid \boldsymbol{W},\mathcal R)
-
\vartheta_{G-1}\right]
&=
\frac{(G-1-B)(1-q_m)}{G(B+1)}\le
\frac1{B+1}.
\end{align}
Equation~\eqref{eq:sec6_cond_diff} shows that, conditionally on the observations and projection collection, the Monte Carlo permutation $p$-value has a nonnegative bias relative to the complete-permutation $p$-value, bounded above by $1/(B+1)$. The nonnegative conditional bias does not, however, imply that $\vartheta_B\geq\vartheta_{G-1}$ for every reference sample.

The value $q_m$ generally requires complete enumeration and is unavailable in a Monte Carlo implementation. However, using $q_m(1-q_m)\le 1/4$, equation \eqref{eq:sec6_hyper_var} gives
\begin{align}\label{eq:sec6_var_bdd}
\operatorname{Var}(\vartheta_B\mid \boldsymbol{W},\mathcal R)
\le
\frac{B(G-1-B)}
     {4(B+1)^2(G-2)}.
\end{align}
The upper bound in \eqref{eq:sec6_var_bdd} depends only on $B$ and $G$. It decreases with $B$ and vanishes at complete enumeration. In particular,
\[
\operatorname{sd}(\vartheta_B
\mid\boldsymbol{W},\mathcal{R})
\leq
\frac{\sqrt{B}}{2(B+1)}
\leq
\frac{1}{2\sqrt{B}}.
\]
Thus, for a prescribed $s>0$, a sufficient condition for the conditional standard deviation of $\vartheta_B$ to be at most $s$ is
\[
B\geq\left\lceil\frac{1}{4s^2}\right\rceil.
\]
The finite-population correction in \eqref{eq:sec6_var_bdd} may permit a smaller reference count.

We recommend choosing $B$ in advance to ensure that rejection is attainable at the prescribed significance level. Among the computationally feasible choices, both the significance-level resolution in \eqref{eq:sec6_grid} and the Monte Carlo precision in \eqref{eq:sec6_var_bdd} should be considered. For $k\geq2$, choosing $B$ such that $\alpha(B+1)$ is an integer ensures exact size $\alpha$. Each additional reference allocation reuses the QR factorizations but increases the computational cost. The reference count used in Section~\ref{sec:simulation} is fixed in advance.

\section{Simulation Study}\label{sec:simulation}
The simulation study has two objectives. First, we examine how closely the empirical null distribution of the P-RAPTT permutation $p$-value agrees with the exact discrete distribution established in Theorem~\ref{thm:exactness of test}(ii). We assess agreement over the full unit interval, with particular attention to the rejection probability at the nominal level $0.05$. Second, we compare the power of P-RAPTT and RAPTT under the alternatives considered by \citet{srivastava2016raptt}. In each repetition, the two procedures use the same observations and the same realized projection matrices. They therefore have the same observed aggregate $\bar\theta_{m,g_0}^{*}$ in \eqref{eq:g_allocate_raptt_stats} and differ only in how they calibrate it.

\subsection{Data-generating settings}\label{sec:simulation:data}

We follow the simulation settings in Sections~5.2--5.4 of \citet{srivastava2016raptt}. The rows of $\boldsymbol{X}$ and $\boldsymbol{Y}$ are independently generated from $\mathcal{N}_p(\mu_1,\Sigma)$ and $\mathcal{N}_p(\mu_2,\Sigma)$, respectively. We consider two dimension configurations,
\[
(p,n_1,n_2,k)=(200,50,50,43)\quad\text{and}\quad(1000,70,70,62).
\]
With $n=n_1+n_2-2$, the projected dimension $k$ is chosen by minimizing $F_{k,n-k+1}^{-1}(0.95)$ over the integers $1\leq k<\min(n,p)$. The four covariance matrices are
\begin{align*}
\Sigma_1&=\boldsymbol{I}_p,\\
\Sigma_2&=\operatorname{diag}(20,20/2,\ldots,20/20,\mathbf{1}_{p-20}),\\
(\Sigma_3)_{j\ell}&=I\{j=\ell\}+0.4I\{|j-\ell|=1\},\qquad j,\ell\in\{1,2,\ldots,p\},\\
\Sigma_4&=\boldsymbol{I}_{p/25}\otimes(0.85\boldsymbol{I}_{25}+0.15\mathbf{1}_{25}\mathbf{1}_{25}^{\top}).
\end{align*}
These matrices represent, respectively, independent coordinates with equal variances, independent coordinates with unequal variances, dependence between adjacent coordinates, and dependence within blocks.

We use the Haar and permuted-block projection constructions considered in RAPTT. Haar projections are generated by QR orthonormalization of $p\times k$ matrices with independent standard Gaussian entries, with a positive diagonal in the triangular factor. For the permuted-block construction, the coordinates are uniformly permuted and partitioned into $k$ blocks. The first $p-k\lfloor p/k\rfloor$ blocks contain $\lceil p/k\rceil$ coordinates, and the remaining blocks contain $\lfloor p/k\rfloor$ coordinates. Independent $\mathcal{N}(0,1)$ weights are assigned to the coordinates within each block, and the corresponding projection column is normalized. The weight distribution and the treatment of unequal block sizes are implementation conventions of the present study.

\subsection{Matched comparison and calibration}\label{sec:simulation:calibration}

Throughout the study, we set
\[
\alpha=0.05,\qquad N_{\mathrm{sim}}=1000,\qquad m=5000,\qquad B=4999,
\]
where $N_{\mathrm{sim}}$ is the number of evaluation repetitions per scenario. As in the RAPTT study, each repetition uses $m=5000$ projections to compute the observed aggregate. For P-RAPTT, $B=4999$ reference allocations give $B+1=5000$ possible ranks for this aggregate.

Following Section~5.4 of \citet{srivastava2016raptt}, we obtain the RAPTT cutoff by pooling the empirical null distributions across the four covariance settings. We estimate a separate cutoff for each combination of $p$ and projection mechanism. For each combination, we generate $1000$ independent null datasets under each $\Sigma_j$, $j=1,\ldots,4$, with $\mu_1=\mu_2=0$. We compute one RAPTT aggregate per dataset using the same $k$, $m$ and projection mechanism as in the evaluation study. We take the lower $0.05$-quantile of the $4000$ pooled aggregates, defined by the inverse empirical distribution function. Thus, $\widehat u_\alpha$ is the $200$th smallest aggregate. We fix this cutoff before evaluation and use it for all four covariance settings under both the null and the alternatives. RAPTT rejects when
\[
\bar\theta_{m,g_0}^{*}<\widehat u_\alpha.
\]

P-RAPTT calibrates the same observed aggregate by reallocating the pooled observations within each evaluation repetition. We sample $B$ distinct reference allocations uniformly without replacement from $\mathcal{G}\setminus\{g_0\}$, independently of the observations and projections. Since $n_1=n_2$, observation~1 belongs to the first group in every effective allocation as in Section~\ref{sec:PRAPTT}. We use the same projections for all allocations and the same allocations for all projections. Using the QR representation in Section~\ref{sec:fast}, we compute $\vartheta_B$ in \eqref{eq:PRAPTT_Stats} and reject when $\vartheta_B\leq\alpha$.

The RAPTT calibration samples are independent of the evaluation data and projections. Within each scenario, we generate the data, projections and reference allocations independently across repetitions. The null and alternative studies use separate random-number streams. All Monte Carlo uncertainty estimates involving RAPTT condition on the estimated cutoff. Under the alternatives, we also hold the population means fixed.

\subsection{Null distribution and empirical size}\label{sec:simulation:size}
\FloatBarrier

Under $H_0$, we set $\mu_1=\mu_2=0$. We consider all sixteen combinations of dimension, covariance matrix and projection mechanism. Both projection constructions give matrices of full column rank almost surely and are generated independently of the observations. Since $k\geq2$ in both dimension configurations, Theorem~\ref{thm:exactness of test}(ii), together with Remark~\ref{remark5}, implies that, conditional on the realized projections, the rank $\rho=(B+1)\vartheta_B$ is uniform on $\{1,\ldots,5000\}$ almost surely. The same law therefore holds when we regenerate the projections in each repetition. In all sixteen settings, the null cumulative distribution function (CDF) of the permutation $p$-value is
\[
F_0(t)=P_{H_0}(\vartheta_B\leq t)
      =\frac{\lfloor5000t\rfloor}{5000},\qquad 0\leq t\leq1.
\]
In particular, P-RAPTT rejects for the $250$ smallest ranks, so $F_0(0.05)=250/5000=0.05$.

For each setting, let $\widehat F$ denote the empirical CDF of the $N_{\mathrm{sim}}$ permutation $p$-values. The empirical sizes of the two procedures are
\begin{align*}
\widehat\alpha_{\mathrm{P\text{-}RAPTT}}
&=\widehat F(0.05)
=\frac{1}{N_{\mathrm{sim}}}\sum_{s=1}^{N_{\mathrm{sim}}}
 I\{\vartheta_B^{(s)}\leq0.05\},\\
\widehat\alpha_{\mathrm{RAPTT}}
&=\frac{1}{N_{\mathrm{sim}}}\sum_{s=1}^{N_{\mathrm{sim}}}
 I\{\bar\theta_{m,g_0}^{*,(s)}<\widehat u_\alpha\},
\end{align*}
where $(s)$ indexes the evaluation repetition. Table~\ref{tab:praptt-size} reports each estimate $\widehat\alpha$, its estimated Monte Carlo standard error (MCSE) $\{\widehat\alpha(1-\widehat\alpha)/N_{\mathrm{sim}}\}^{1/2}$ and a $95\%$ Wilson binomial confidence interval \citep{wilson1927}.

\begin{table}[!tbp]
\PRfloatspacing
\centering
\caption{Empirical null rejection probabilities of RAPTT
and P-RAPTT. Each entry reports the empirical rejection
probability (Monte Carlo standard error), followed by
the 95\% Wilson confidence interval in brackets.
Both procedures use the same observations and realized
projections within each repetition. The nominal level
is $\alpha=0.05$, with $N_{\mathrm{sim}}=1000$,
$m=5000$, and $B=4999$ reference allocations
for P-RAPTT. Within each method pair, italics indicate the
empirical rejection probability closer to $0.05$; equal distances are
unmarked. Italics are descriptive, not significance indicators. RAPTT uncertainty is conditional on its frozen calibration cutoff.}
\label{tab:praptt-size}
\begingroup
\PRtableformat
\fontsize{10.95}{13}\selectfont
\setlength{\tabcolsep}{3pt}%
\renewcommand{\arraystretch}{1.08}%
\begin{tabular}{@{}clcc@{\hspace{15pt}}cc@{}}
\toprule
\PRdimensionheader
Covariance & Projection & RAPTT & P-RAPTT & RAPTT & P-RAPTT\\
\midrule
\multirow{2}{*}{$\Sigma_{1}$} & Haar & \PRresult{\textit{0.050}}{0.007}{0.038}{0.065} & \PRresult{0.061}{0.008}{0.048}{0.078} & \PRresult{0.034}{0.006}{0.024}{0.047} & \PRresult{\textit{0.055}}{0.007}{0.042}{0.071} \\
 & Permuted block & \PRresult{\textit{0.053}}{0.007}{0.041}{0.069} & \PRresult{0.064}{0.008}{0.050}{0.081} & \PRresult{0.032}{0.006}{0.023}{0.045} & \PRresult{\textit{0.055}}{0.007}{0.042}{0.071} \\
\midrule[0.35pt]
\multirow{2}{*}{$\Sigma_{2}$} & Haar & \PRresult{\textit{0.053}}{0.007}{0.041}{0.069} & \PRresult{0.043}{0.006}{0.032}{0.057} & \PRresult{0.041}{0.006}{0.030}{0.055} & \PRresult{\textit{0.044}}{0.006}{0.033}{0.059} \\
 & Permuted block & \PRresult{\textit{0.053}}{0.007}{0.041}{0.069} & \PRresult{0.055}{0.007}{0.042}{0.071} & \PRresult{0.042}{0.006}{0.031}{0.056} & \PRresult{\textit{0.052}}{0.007}{0.040}{0.068} \\
\midrule[0.35pt]
\multirow{2}{*}{$\Sigma_{3}$} & Haar & \PRresult{0.060}{0.008}{0.047}{0.076} & \PRresult{\textit{0.053}}{0.007}{0.041}{0.069} & \PRresult{0.053}{0.007}{0.041}{0.069} & \PRresult{\textit{0.049}}{0.007}{0.037}{0.064} \\
 & Permuted block & \PRresult{0.069}{0.008}{0.055}{0.086} & \PRresult{\textit{0.055}}{0.007}{0.042}{0.071} & \PRresult{0.069}{0.008}{0.055}{0.086} & \PRresult{\textit{0.062}}{0.008}{0.049}{0.079} \\
\midrule[0.35pt]
\multirow{2}{*}{$\Sigma_{4}$} & Haar & \PRresult{0.052}{0.007}{0.040}{0.068} & \PRresult{\textit{0.049}}{0.007}{0.037}{0.064} & \PRresult{0.067}{0.008}{0.053}{0.084} & \PRresult{\textit{0.054}}{0.007}{0.042}{0.070} \\
 & Permuted block & \PRresult{0.061}{0.008}{0.048}{0.078} & \PRresult{\textit{0.053}}{0.007}{0.041}{0.069} & \PRresult{0.065}{0.008}{0.051}{0.082} & \PRresult{\textit{0.052}}{0.007}{0.040}{0.068} \\
\bottomrule
\end{tabular}
\endgroup
\end{table}

Empirical size ranges from $0.043$ to $0.064$ for P-RAPTT and from $0.032$ to $0.069$ for RAPTT. With $1000$ repetitions, a true rejection probability of $0.05$ gives an MCSE of approximately $0.0069$. The empirical size of P-RAPTT is closer to $0.05$ than that of RAPTT in twelve of the sixteen settings. Based on their unrounded endpoints, the Wilson intervals contain $0.05$ in fifteen settings for P-RAPTT and ten for RAPTT.

The pooled RAPTT cutoff targets an equally weighted mixture of four null distributions. Proposition~\ref{counter_ex} shows that covariance invariance cannot be invoked to justify this calibration in general. The counterexample does not, however, establish the null distributions for the particular simulation settings considered here. If the component null distributions differ at the pooled cutoff, the corresponding rejection probabilities need not equal the nominal level. Estimation of the cutoff and Monte Carlo variation in the evaluation samples can also contribute to the observed departures from $0.05$. Section~\ref{sec:supp-size} of the supplementary material compares the two null rejection probabilities using the paired decisions in each setting. These comparisons address whether the rejection probabilities differ. They do not test which procedure is closer to the nominal level.

\begin{figure}[p]
\PRfloatspacing
\centering
\PRpanel{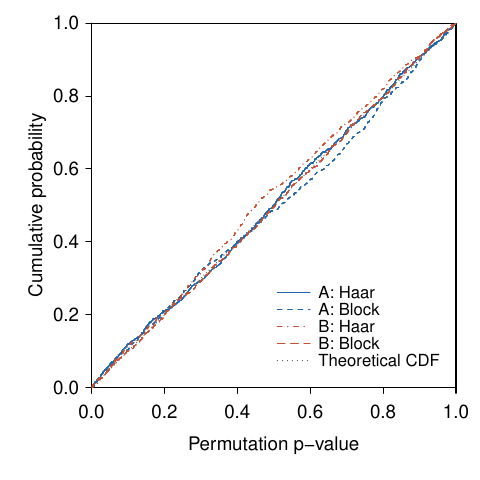}{(a) $\Sigma_1$}\hfill
\PRpanel{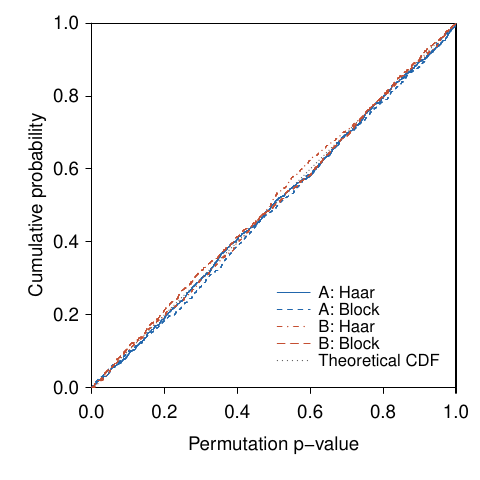}{(b) $\Sigma_2$}
\par\medskip
\PRpanel{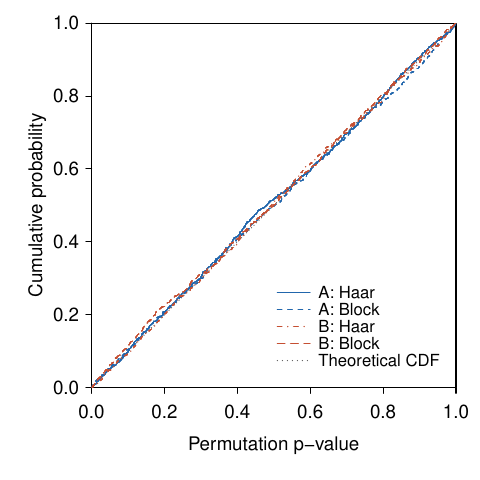}{(c) $\Sigma_3$}\hfill
\PRpanel{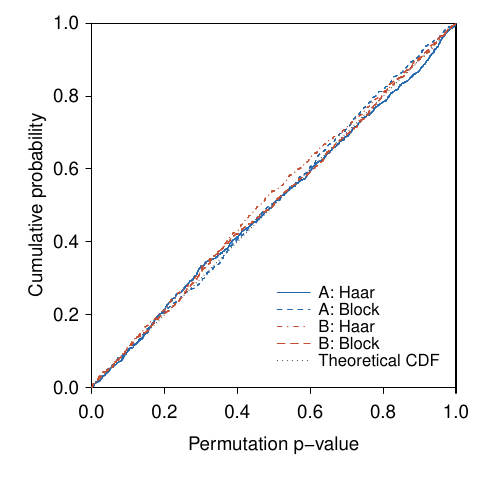}{(d) $\Sigma_4$}
\caption{Empirical cumulative distribution functions of the
P-RAPTT permutation $p$-values under $H_0$.
Each panel corresponds to one covariance matrix and contains
four empirical curves representing the two dimension
configurations and two projection mechanisms. In the legend, A and B
denote $(p,n_1,n_2,k)=(200,50,50,43)$ and $(1000,70,70,62)$,
respectively; Block denotes permuted-block projections.
The theoretical CDF is
$\lfloor(B+1)t\rfloor/(B+1)$, $0\le t\le1$.
The settings are $N_{\mathrm{sim}}=1000$, $m=5000$,
and $B=4999$.}
\label{fig:praptt-rank-ecdf}
\end{figure}

The empirical size of P-RAPTT in Table~\ref{tab:praptt-size} is the value of $\widehat{F}$ at $0.05$. Figure~\ref{fig:praptt-rank-ecdf} compares $\widehat{F}$ with $F_0$ over the full unit interval. Figure~\ref{fig:supp-centered} of the supplementary material displays the corresponding differences $\widehat{F}-F_0$. Across the sixteen settings, the largest value of $\sup_{0\leq t\leq 1}|\widehat{F}(t)-F_0(t)|$ is $0.0534$. Fourteen curves lie within the individual 95\% bound of $0.04295$, and all sixteen lie within the simultaneous 95\% bound of $0.05684$ derived in Section~\ref{sec:supp-cdf} of the supplementary material.

\FloatBarrier

\subsection{Power under the RAPTT alternatives}\label{sec:simulation:power}

Under the alternatives, we set $\mu_1=0$ and consider support proportions of $1\%$, $5\%$, $25\%$, $50\%$ and $75\%$. For each dimension and support proportion, we select the support uniformly from subsets of the specified size. Let $v\in\mathbb{R}^p$ be zero outside this support, with its nonzero entries independently drawn from $\mathcal{N}(1,1)$. Following Section~5.3 of \citet{srivastava2016raptt}, we rescale $v$ in two ways,
\[
\begin{aligned}
\text{Alternative 1:}\quad \mu_2^{(1)}&=\left(\frac{2}{v^{\top}\Sigma^{-1}v}\right)^{1/2}v,\\
\text{Alternative 2:}\quad \mu_2^{(2)}&=\left(\frac{0.1\sqrt{\operatorname{tr}(\Sigma^2)}}{v^{\top}v}\right)^{1/2}v.
\end{aligned}
\]
Alternative~1 fixes the squared Mahalanobis distance between the means, whereas Alternative~2 fixes the squared Euclidean distance relative to $\sqrt{\operatorname{tr}(\Sigma^2)}$. Specifically,
\[
\frac12(\mu_1-\mu_2^{(1)})^{\top}\Sigma^{-1}(\mu_1-\mu_2^{(1)})=1,
\qquad
\frac{\|\mu_1-\mu_2^{(2)}\|_2^2}{\sqrt{\operatorname{tr}(\Sigma^2)}}=0.1.
\]
For each dimension and support proportion, we use the same support and vector $v$ across covariance settings and alternative families. After rescaling, we hold each mean difference fixed across repetitions, projection mechanisms, and procedures. Thus each power estimate corresponds to a specified population mean difference.

We estimate power by the proportion of rejections under each alternative and compute its MCSE and Wilson interval as in Section~\ref{sec:simulation:size}. To compare the procedures, let $I_s^P$ and $I_s^R$ denote the rejection indicators for P-RAPTT and RAPTT, respectively, in repetition $s$. The estimated power difference and its paired MCSE are
\[
D_s=I_s^P-I_s^R,\qquad
\overline D=\frac{1}{N_{\mathrm{sim}}}\sum_{s=1}^{N_{\mathrm{sim}}}D_s,
\qquad
\widehat{\operatorname{MCSE}}(\overline D)=\frac{s_D}{\sqrt{N_{\mathrm{sim}}}}.
\]
Here, $s_D$ is the sample standard deviation of $D_1,\ldots,D_{N_{\rm sim}}$. Only repetitions in which the decisions differ contribute nonzero terms to the sum defining $\overline D$. Sections~\ref{sec:supp-method}--\ref{sec:supp-power} of the supplementary material give the matched analysis, including exact conditional McNemar tests with separate Holm adjustments for the $16$ null and $160$ power comparisons.

Tables~\ref{tab:praptt-power-sigma1}--\ref{tab:praptt-power-sigma4} report empirical power under $\Sigma_1,\ldots,\Sigma_4$, respectively. P-RAPTT has higher empirical power in all forty scenarios under $\Sigma_1$. RAPTT has higher empirical power in all forty scenarios under each of $\Sigma_3$ and $\Sigma_4$. Under $\Sigma_2$, P-RAPTT has higher empirical power in all twenty scenarios for $p=1000$. For $p=200$ under $\Sigma_2$, RAPTT has higher empirical power with Haar projections, and the ordering varies with permuted-block projections.


\begin{table}[p]
\PRfloatspacing
\centering
\caption{Empirical power under $\Sigma_1$ for RAPTT and P-RAPTT.
Entries give power (MCSE) and 95\% Wilson intervals.
Matched data and projections within repetitions. Support: percentage of nonzero components of $\mu_1-\mu_2$.
Alternatives 1 and 2 satisfy $\frac12(\mu_1-\mu_2)^\top\Sigma^{-1}(\mu_1-\mu_2)=1$
and $\|\mu_1-\mu_2\|_2^2/\sqrt{\operatorname{tr}(\Sigma^2)}=0.1$, respectively.
Settings: $\alpha=0.05$, $N_{\mathrm{sim}}=1000$, $m=5000$, $B=4999$.
\PRpowernote}
\label{tab:praptt-power-sigma1}
\begingroup
\PRpowerformat
\begin{tabular}{@{}ccccc@{\hspace{17pt}}cc@{}}
\toprule
\PRpowerheader
\midrule
\multirow{20}{*}[-10pt]{\rotatebox[origin=c]{90}{Haar}} & \multirow{10}{*}[-4pt]{1} & \multirow{2}{*}{1} & \PRpowerpoint{0.660}{0.015} & \PRpowerhigh{0.694}{0.015} & \PRpowerpoint{0.374}{0.015} & \PRpowerhigh{0.445}{0.016} \\
 &  &  & \PRpowerinterval{0.630}{0.689} & \PRpowerinterval{0.665}{0.722} & \PRpowerinterval{0.345}{0.404} & \PRpowerinterval{0.414}{0.476} \\
\noalign{\vskip 0.7pt}
\cdashline{3-7}
\noalign{\vskip 1.5pt}
 &  & \multirow{2}{*}{5} & \PRpowerpoint{0.657}{0.015} & \PRpowerhigh{0.691}{0.015} & \PRpowerpoint{0.407}{0.016} & \PRpowerhigh{0.475}{0.016} \\
 &  &  & \PRpowerinterval{0.627}{0.686} & \PRpowerinterval{0.662}{0.719} & \PRpowerinterval{0.377}{0.438} & \PRpowerinterval{0.444}{0.506} \\
\noalign{\vskip 0.7pt}
\cdashline{3-7}
\noalign{\vskip 1.5pt}
 &  & \multirow{2}{*}{25} & \PRpowerpoint{0.645}{0.015} & \PRpowerhigh{0.680}{0.015} & \PRpowerpoint{0.384}{0.015} & \PRpowerhigh{0.439}{0.016} \\
 &  &  & \PRpowerinterval{0.615}{0.674} & \PRpowerinterval{0.650}{0.708} & \PRpowerinterval{0.354}{0.415} & \PRpowerinterval{0.409}{0.470} \\
\noalign{\vskip 0.7pt}
\cdashline{3-7}
\noalign{\vskip 1.5pt}
 &  & \multirow{2}{*}{50} & \PRpowerpoint{0.640}{0.015} & \PRpowerhigh{0.680}{0.015} & \PRpowerpoint{0.378}{0.015} & \PRpowerhigh{0.429}{0.016} \\
 &  &  & \PRpowerinterval{0.610}{0.669} & \PRpowerinterval{0.650}{0.708} & \PRpowerinterval{0.348}{0.408} & \PRpowerinterval{0.399}{0.460} \\
\noalign{\vskip 0.7pt}
\cdashline{3-7}
\noalign{\vskip 1.5pt}
 &  & \multirow{2}{*}{75} & \PRpowerpoint{0.679}{0.015} & \PRpowerhigh{0.718}{0.014} & \PRpowerpoint{0.383}{0.015} & \PRpowerhigh{0.430}{0.016} \\
 &  &  & \PRpowerinterval{0.649}{0.707} & \PRpowerinterval{0.689}{0.745} & \PRpowerinterval{0.353}{0.414} & \PRpowerinterval{0.400}{0.461} \\
\cmidrule(lr){2-7}
 & \multirow{10}{*}[-4pt]{2} & \multirow{2}{*}{1} & \PRpowerpoint{0.410}{0.016} & \PRpowerhigh{0.448}{0.016} & \PRpowerpoint{0.693}{0.015} & \PRpowerhigh{0.752}{0.014} \\
 &  &  & \PRpowerinterval{0.380}{0.441} & \PRpowerinterval{0.417}{0.479} & \PRpowerinterval{0.664}{0.721} & \PRpowerinterval{0.724}{0.778} \\
\noalign{\vskip 0.7pt}
\cdashline{3-7}
\noalign{\vskip 1.5pt}
 &  & \multirow{2}{*}{5} & \PRpowerpoint{0.427}{0.016} & \PRpowerhigh{0.474}{0.016} & \PRpowerpoint{0.701}{0.014} & \PRpowerhigh{0.757}{0.014} \\
 &  &  & \PRpowerinterval{0.397}{0.458} & \PRpowerinterval{0.443}{0.505} & \PRpowerinterval{0.672}{0.729} & \PRpowerinterval{0.729}{0.783} \\
\noalign{\vskip 0.7pt}
\cdashline{3-7}
\noalign{\vskip 1.5pt}
 &  & \multirow{2}{*}{25} & \PRpowerpoint{0.451}{0.016} & \PRpowerhigh{0.497}{0.016} & \PRpowerpoint{0.698}{0.015} & \PRpowerhigh{0.750}{0.014} \\
 &  &  & \PRpowerinterval{0.420}{0.482} & \PRpowerinterval{0.466}{0.528} & \PRpowerinterval{0.669}{0.726} & \PRpowerinterval{0.722}{0.776} \\
\noalign{\vskip 0.7pt}
\cdashline{3-7}
\noalign{\vskip 1.5pt}
 &  & \multirow{2}{*}{50} & \PRpowerpoint{0.444}{0.016} & \PRpowerhigh{0.479}{0.016} & \PRpowerpoint{0.707}{0.014} & \PRpowerhigh{0.754}{0.014} \\
 &  &  & \PRpowerinterval{0.413}{0.475} & \PRpowerinterval{0.448}{0.510} & \PRpowerinterval{0.678}{0.734} & \PRpowerinterval{0.726}{0.780} \\
\noalign{\vskip 0.7pt}
\cdashline{3-7}
\noalign{\vskip 1.5pt}
 &  & \multirow{2}{*}{75} & \PRpowerpoint{0.410}{0.016} & \PRpowerhigh{0.448}{0.016} & \PRpowerpoint{0.709}{0.014} & \PRpowerhigh{0.768}{0.013} \\
 &  &  & \PRpowerinterval{0.380}{0.441} & \PRpowerinterval{0.417}{0.479} & \PRpowerinterval{0.680}{0.736} & \PRpowerinterval{0.741}{0.793} \\
\midrule
\multirow{20}{*}[-10pt]{\rotatebox[origin=c]{90}{Permuted block}} & \multirow{10}{*}[-4pt]{1} & \multirow{2}{*}{1} & \PRpowerpoint{0.542}{0.016} & \PRpowerhigh{0.577}{0.016} & \PRpowerpoint{0.376}{0.015} & \PRpowerhigh{0.436}{0.016} \\
 &  &  & \PRpowerinterval{0.511}{0.573} & \PRpowerinterval{0.546}{0.607} & \PRpowerinterval{0.347}{0.406} & \PRpowerinterval{0.406}{0.467} \\
\noalign{\vskip 0.7pt}
\cdashline{3-7}
\noalign{\vskip 1.5pt}
 &  & \multirow{2}{*}{5} & \PRpowerpoint{0.654}{0.015} & \PRpowerhigh{0.679}{0.015} & \PRpowerpoint{0.367}{0.015} & \PRpowerhigh{0.425}{0.016} \\
 &  &  & \PRpowerinterval{0.624}{0.683} & \PRpowerinterval{0.649}{0.707} & \PRpowerinterval{0.338}{0.397} & \PRpowerinterval{0.395}{0.456} \\
\noalign{\vskip 0.7pt}
\cdashline{3-7}
\noalign{\vskip 1.5pt}
 &  & \multirow{2}{*}{25} & \PRpowerpoint{0.671}{0.015} & \PRpowerhigh{0.690}{0.015} & \PRpowerpoint{0.407}{0.016} & \PRpowerhigh{0.474}{0.016} \\
 &  &  & \PRpowerinterval{0.641}{0.699} & \PRpowerinterval{0.661}{0.718} & \PRpowerinterval{0.377}{0.438} & \PRpowerinterval{0.443}{0.505} \\
\noalign{\vskip 0.7pt}
\cdashline{3-7}
\noalign{\vskip 1.5pt}
 &  & \multirow{2}{*}{50} & \PRpowerpoint{0.660}{0.015} & \PRpowerhigh{0.688}{0.015} & \PRpowerpoint{0.408}{0.016} & \PRpowerhigh{0.454}{0.016} \\
 &  &  & \PRpowerinterval{0.630}{0.689} & \PRpowerinterval{0.659}{0.716} & \PRpowerinterval{0.378}{0.439} & \PRpowerinterval{0.423}{0.485} \\
\noalign{\vskip 0.7pt}
\cdashline{3-7}
\noalign{\vskip 1.5pt}
 &  & \multirow{2}{*}{75} & \PRpowerpoint{0.664}{0.015} & \PRpowerhigh{0.685}{0.015} & \PRpowerpoint{0.378}{0.015} & \PRpowerhigh{0.426}{0.016} \\
 &  &  & \PRpowerinterval{0.634}{0.693} & \PRpowerinterval{0.656}{0.713} & \PRpowerinterval{0.348}{0.408} & \PRpowerinterval{0.396}{0.457} \\
\cmidrule(lr){2-7}
 & \multirow{10}{*}[-4pt]{2} & \multirow{2}{*}{1} & \PRpowerpoint{0.378}{0.015} & \PRpowerhigh{0.411}{0.016} & \PRpowerpoint{0.657}{0.015} & \PRpowerhigh{0.711}{0.014} \\
 &  &  & \PRpowerinterval{0.348}{0.408} & \PRpowerinterval{0.381}{0.442} & \PRpowerinterval{0.627}{0.686} & \PRpowerinterval{0.682}{0.738} \\
\noalign{\vskip 0.7pt}
\cdashline{3-7}
\noalign{\vskip 1.5pt}
 &  & \multirow{2}{*}{5} & \PRpowerpoint{0.443}{0.016} & \PRpowerhigh{0.462}{0.016} & \PRpowerpoint{0.688}{0.015} & \PRpowerhigh{0.736}{0.014} \\
 &  &  & \PRpowerinterval{0.412}{0.474} & \PRpowerinterval{0.431}{0.493} & \PRpowerinterval{0.659}{0.716} & \PRpowerinterval{0.708}{0.762} \\
\noalign{\vskip 0.7pt}
\cdashline{3-7}
\noalign{\vskip 1.5pt}
 &  & \multirow{2}{*}{25} & \PRpowerpoint{0.457}{0.016} & \PRpowerhigh{0.480}{0.016} & \PRpowerpoint{0.686}{0.015} & \PRpowerhigh{0.752}{0.014} \\
 &  &  & \PRpowerinterval{0.426}{0.488} & \PRpowerinterval{0.449}{0.511} & \PRpowerinterval{0.657}{0.714} & \PRpowerinterval{0.724}{0.778} \\
\noalign{\vskip 0.7pt}
\cdashline{3-7}
\noalign{\vskip 1.5pt}
 &  & \multirow{2}{*}{50} & \PRpowerpoint{0.477}{0.016} & \PRpowerhigh{0.503}{0.016} & \PRpowerpoint{0.693}{0.015} & \PRpowerhigh{0.736}{0.014} \\
 &  &  & \PRpowerinterval{0.446}{0.508} & \PRpowerinterval{0.472}{0.534} & \PRpowerinterval{0.664}{0.721} & \PRpowerinterval{0.708}{0.762} \\
\noalign{\vskip 0.7pt}
\cdashline{3-7}
\noalign{\vskip 1.5pt}
 &  & \multirow{2}{*}{75} & \PRpowerpoint{0.457}{0.016} & \PRpowerhigh{0.486}{0.016} & \PRpowerpoint{0.678}{0.015} & \PRpowerhigh{0.737}{0.014} \\
 &  &  & \PRpowerinterval{0.426}{0.488} & \PRpowerinterval{0.455}{0.517} & \PRpowerinterval{0.648}{0.706} & \PRpowerinterval{0.709}{0.763} \\
\bottomrule
\end{tabular}
\endgroup
\end{table}


\begin{table}[p]
\PRfloatspacing
\centering
\caption{Empirical power under $\Sigma_2$ for RAPTT and P-RAPTT.
Entries give power (MCSE) and 95\% Wilson intervals.
Matched data and projections within repetitions. Support: percentage of nonzero components of $\mu_1-\mu_2$.
Alternatives 1 and 2 satisfy $\frac12(\mu_1-\mu_2)^\top\Sigma^{-1}(\mu_1-\mu_2)=1$
and $\|\mu_1-\mu_2\|_2^2/\sqrt{\operatorname{tr}(\Sigma^2)}=0.1$, respectively.
Settings: $\alpha=0.05$, $N_{\mathrm{sim}}=1000$, $m=5000$, $B=4999$.
\PRpowernote}
\label{tab:praptt-power-sigma2}
\begingroup
\PRpowerformat
\begin{tabular}{@{}ccccc@{\hspace{17pt}}cc@{}}
\toprule
\PRpowerheader
\midrule
\multirow{20}{*}[-10pt]{\rotatebox[origin=c]{90}{Haar}} & \multirow{10}{*}[-4pt]{1} & \multirow{2}{*}{1} & \PRpowerhigh{0.594}{0.016} & \PRpowerpoint{0.570}{0.016} & \PRpowerpoint{0.352}{0.015} & \PRpowerhigh{0.363}{0.015} \\
 &  &  & \PRpowerinterval{0.563}{0.624} & \PRpowerinterval{0.539}{0.600} & \PRpowerinterval{0.323}{0.382} & \PRpowerinterval{0.334}{0.393} \\
\noalign{\vskip 0.7pt}
\cdashline{3-7}
\noalign{\vskip 1.5pt}
 &  & \multirow{2}{*}{5} & \PRpowerhigh{0.582}{0.016} & \PRpowerpoint{0.563}{0.016} & \PRpowerpoint{0.389}{0.015} & \PRpowerhigh{0.404}{0.016} \\
 &  &  & \PRpowerinterval{0.551}{0.612} & \PRpowerinterval{0.532}{0.593} & \PRpowerinterval{0.359}{0.420} & \PRpowerinterval{0.374}{0.435} \\
\noalign{\vskip 0.7pt}
\cdashline{3-7}
\noalign{\vskip 1.5pt}
 &  & \multirow{2}{*}{25} & \PRpowerhigh{0.655}{0.015} & \PRpowerpoint{0.627}{0.015} & \PRpowerpoint{0.371}{0.015} & \PRpowerhigh{0.380}{0.015} \\
 &  &  & \PRpowerinterval{0.625}{0.684} & \PRpowerinterval{0.597}{0.656} & \PRpowerinterval{0.342}{0.401} & \PRpowerinterval{0.350}{0.410} \\
\noalign{\vskip 0.7pt}
\cdashline{3-7}
\noalign{\vskip 1.5pt}
 &  & \multirow{2}{*}{50} & \PRpowerhigh{0.600}{0.015} & \PRpowerpoint{0.587}{0.016} & \PRpowerpoint{0.408}{0.016} & \PRpowerhigh{0.421}{0.016} \\
 &  &  & \PRpowerinterval{0.569}{0.630} & \PRpowerinterval{0.556}{0.617} & \PRpowerinterval{0.378}{0.439} & \PRpowerinterval{0.391}{0.452} \\
\noalign{\vskip 0.7pt}
\cdashline{3-7}
\noalign{\vskip 1.5pt}
 &  & \multirow{2}{*}{75} & \PRpowerhigh{0.604}{0.015} & \PRpowerpoint{0.587}{0.016} & \PRpowerpoint{0.386}{0.015} & \PRpowerhigh{0.399}{0.015} \\
 &  &  & \PRpowerinterval{0.573}{0.634} & \PRpowerinterval{0.556}{0.617} & \PRpowerinterval{0.356}{0.417} & \PRpowerinterval{0.369}{0.430} \\
\cmidrule(lr){2-7}
 & \multirow{10}{*}[-4pt]{2} & \multirow{2}{*}{1} & \PRpowerhigh{0.823}{0.012} & \PRpowerpoint{0.814}{0.012} & \PRpowerpoint{0.853}{0.011} & \PRpowerhigh{0.858}{0.011} \\
 &  &  & \PRpowerinterval{0.798}{0.845} & \PRpowerinterval{0.789}{0.837} & \PRpowerinterval{0.830}{0.874} & \PRpowerinterval{0.835}{0.878} \\
\noalign{\vskip 0.7pt}
\cdashline{3-7}
\noalign{\vskip 1.5pt}
 &  & \multirow{2}{*}{5} & \PRpowerhigh{0.824}{0.012} & \PRpowerpoint{0.804}{0.013} & \PRpowerpoint{0.819}{0.012} & \PRpowerhigh{0.832}{0.012} \\
 &  &  & \PRpowerinterval{0.799}{0.846} & \PRpowerinterval{0.778}{0.827} & \PRpowerinterval{0.794}{0.842} & \PRpowerinterval{0.808}{0.854} \\
\noalign{\vskip 0.7pt}
\cdashline{3-7}
\noalign{\vskip 1.5pt}
 &  & \multirow{2}{*}{25} & \PRpowerhigh{0.752}{0.014} & \PRpowerpoint{0.734}{0.014} & \PRpowerpoint{0.824}{0.012} & \PRpowerhigh{0.831}{0.012} \\
 &  &  & \PRpowerinterval{0.724}{0.778} & \PRpowerinterval{0.706}{0.760} & \PRpowerinterval{0.799}{0.846} & \PRpowerinterval{0.807}{0.853} \\
\noalign{\vskip 0.7pt}
\cdashline{3-7}
\noalign{\vskip 1.5pt}
 &  & \multirow{2}{*}{50} & \PRpowerhigh{0.835}{0.012} & \PRpowerpoint{0.825}{0.012} & \PRpowerpoint{0.832}{0.012} & \PRpowerhigh{0.841}{0.012} \\
 &  &  & \PRpowerinterval{0.811}{0.857} & \PRpowerinterval{0.800}{0.847} & \PRpowerinterval{0.808}{0.854} & \PRpowerinterval{0.817}{0.862} \\
\noalign{\vskip 0.7pt}
\cdashline{3-7}
\noalign{\vskip 1.5pt}
 &  & \multirow{2}{*}{75} & \PRpowerhigh{0.826}{0.012} & \PRpowerpoint{0.812}{0.012} & \PRpowerpoint{0.856}{0.011} & \PRpowerhigh{0.861}{0.011} \\
 &  &  & \PRpowerinterval{0.801}{0.848} & \PRpowerinterval{0.787}{0.835} & \PRpowerinterval{0.833}{0.876} & \PRpowerinterval{0.838}{0.881} \\
\midrule
\multirow{20}{*}[-10pt]{\rotatebox[origin=c]{90}{Permuted block}} & \multirow{10}{*}[-4pt]{1} & \multirow{2}{*}{1} & \PRpowerpoint{0.525}{0.016} & \PRpowerpoint{0.525}{0.016} & \PRpowerpoint{0.347}{0.015} & \PRpowerhigh{0.386}{0.015} \\
 &  &  & \PRpowerinterval{0.494}{0.556} & \PRpowerinterval{0.494}{0.556} & \PRpowerinterval{0.318}{0.377} & \PRpowerinterval{0.356}{0.417} \\
\noalign{\vskip 0.7pt}
\cdashline{3-7}
\noalign{\vskip 1.5pt}
 &  & \multirow{2}{*}{5} & \PRpowerpoint{0.595}{0.016} & \PRpowerhigh{0.598}{0.016} & \PRpowerpoint{0.415}{0.016} & \PRpowerhigh{0.452}{0.016} \\
 &  &  & \PRpowerinterval{0.564}{0.625} & \PRpowerinterval{0.567}{0.628} & \PRpowerinterval{0.385}{0.446} & \PRpowerinterval{0.421}{0.483} \\
\noalign{\vskip 0.7pt}
\cdashline{3-7}
\noalign{\vskip 1.5pt}
 &  & \multirow{2}{*}{25} & \PRpowerpoint{0.663}{0.015} & \PRpowerhigh{0.664}{0.015} & \PRpowerpoint{0.376}{0.015} & \PRpowerhigh{0.414}{0.016} \\
 &  &  & \PRpowerinterval{0.633}{0.692} & \PRpowerinterval{0.634}{0.693} & \PRpowerinterval{0.347}{0.406} & \PRpowerinterval{0.384}{0.445} \\
\noalign{\vskip 0.7pt}
\cdashline{3-7}
\noalign{\vskip 1.5pt}
 &  & \multirow{2}{*}{50} & \PRpowerpoint{0.652}{0.015} & \PRpowerhigh{0.660}{0.015} & \PRpowerpoint{0.362}{0.015} & \PRpowerhigh{0.389}{0.015} \\
 &  &  & \PRpowerinterval{0.622}{0.681} & \PRpowerinterval{0.630}{0.689} & \PRpowerinterval{0.333}{0.392} & \PRpowerinterval{0.359}{0.420} \\
\noalign{\vskip 0.7pt}
\cdashline{3-7}
\noalign{\vskip 1.5pt}
 &  & \multirow{2}{*}{75} & \PRpowerpoint{0.638}{0.015} & \PRpowerhigh{0.641}{0.015} & \PRpowerpoint{0.389}{0.015} & \PRpowerhigh{0.422}{0.016} \\
 &  &  & \PRpowerinterval{0.608}{0.667} & \PRpowerinterval{0.611}{0.670} & \PRpowerinterval{0.359}{0.420} & \PRpowerinterval{0.392}{0.453} \\
\cmidrule(lr){2-7}
 & \multirow{10}{*}[-4pt]{2} & \multirow{2}{*}{1} & \PRpowerhigh{0.731}{0.014} & \PRpowerpoint{0.730}{0.014} & \PRpowerpoint{0.822}{0.012} & \PRpowerhigh{0.848}{0.011} \\
 &  &  & \PRpowerinterval{0.703}{0.758} & \PRpowerinterval{0.702}{0.757} & \PRpowerinterval{0.797}{0.844} & \PRpowerinterval{0.824}{0.869} \\
\noalign{\vskip 0.7pt}
\cdashline{3-7}
\noalign{\vskip 1.5pt}
 &  & \multirow{2}{*}{5} & \PRpowerpoint{0.839}{0.012} & \PRpowerhigh{0.845}{0.011} & \PRpowerpoint{0.838}{0.012} & \PRpowerhigh{0.854}{0.011} \\
 &  &  & \PRpowerinterval{0.815}{0.860} & \PRpowerinterval{0.821}{0.866} & \PRpowerinterval{0.814}{0.860} & \PRpowerinterval{0.831}{0.875} \\
\noalign{\vskip 0.7pt}
\cdashline{3-7}
\noalign{\vskip 1.5pt}
 &  & \multirow{2}{*}{25} & \PRpowerpoint{0.764}{0.013} & \PRpowerhigh{0.768}{0.013} & \PRpowerpoint{0.823}{0.012} & \PRpowerhigh{0.847}{0.011} \\
 &  &  & \PRpowerinterval{0.737}{0.789} & \PRpowerinterval{0.741}{0.793} & \PRpowerinterval{0.798}{0.845} & \PRpowerinterval{0.823}{0.868} \\
\noalign{\vskip 0.7pt}
\cdashline{3-7}
\noalign{\vskip 1.5pt}
 &  & \multirow{2}{*}{50} & \PRpowerhigh{0.863}{0.011} & \PRpowerpoint{0.862}{0.011} & \PRpowerpoint{0.852}{0.011} & \PRpowerhigh{0.877}{0.010} \\
 &  &  & \PRpowerinterval{0.840}{0.883} & \PRpowerinterval{0.839}{0.882} & \PRpowerinterval{0.829}{0.873} & \PRpowerinterval{0.855}{0.896} \\
\noalign{\vskip 0.7pt}
\cdashline{3-7}
\noalign{\vskip 1.5pt}
 &  & \multirow{2}{*}{75} & \PRpowerhigh{0.861}{0.011} & \PRpowerpoint{0.857}{0.011} & \PRpowerpoint{0.862}{0.011} & \PRpowerhigh{0.881}{0.010} \\
 &  &  & \PRpowerinterval{0.838}{0.881} & \PRpowerinterval{0.834}{0.877} & \PRpowerinterval{0.839}{0.882} & \PRpowerinterval{0.859}{0.900} \\
\bottomrule
\end{tabular}
\endgroup
\end{table}


\begin{table}[p]
\PRfloatspacing
\centering
\caption{Empirical power under $\Sigma_3$ for RAPTT and P-RAPTT.
Entries give power (MCSE) and 95\% Wilson intervals.
Matched data and projections within repetitions. Support: percentage of nonzero components of $\mu_1-\mu_2$.
Alternatives 1 and 2 satisfy $\frac12(\mu_1-\mu_2)^\top\Sigma^{-1}(\mu_1-\mu_2)=1$
and $\|\mu_1-\mu_2\|_2^2/\sqrt{\operatorname{tr}(\Sigma^2)}=0.1$, respectively.
Settings: $\alpha=0.05$, $N_{\mathrm{sim}}=1000$, $m=5000$, $B=4999$.
\PRpowernote}
\label{tab:praptt-power-sigma3}
\begingroup
\PRpowerformat
\begin{tabular}{@{}ccccc@{\hspace{17pt}}cc@{}}
\toprule
\PRpowerheader
\midrule
\multirow{20}{*}[-10pt]{\rotatebox[origin=c]{90}{Haar}} & \multirow{10}{*}[-4pt]{1} & \multirow{2}{*}{1} & \PRpowerhigh{0.431}{0.016} & \PRpowerpoint{0.384}{0.015} & \PRpowerhigh{0.222}{0.013} & \PRpowerpoint{0.199}{0.013} \\
 &  &  & \PRpowerinterval{0.401}{0.462} & \PRpowerinterval{0.354}{0.415} & \PRpowerinterval{0.197}{0.249} & \PRpowerinterval{0.175}{0.225} \\
\noalign{\vskip 0.7pt}
\cdashline{3-7}
\noalign{\vskip 1.5pt}
 &  & \multirow{2}{*}{5} & \PRpowerhigh{0.373}{0.015} & \PRpowerpoint{0.333}{0.015} & \PRpowerhigh{0.232}{0.013} & \PRpowerpoint{0.212}{0.013} \\
 &  &  & \PRpowerinterval{0.344}{0.403} & \PRpowerinterval{0.304}{0.363} & \PRpowerinterval{0.207}{0.259} & \PRpowerinterval{0.188}{0.238} \\
\noalign{\vskip 0.7pt}
\cdashline{3-7}
\noalign{\vskip 1.5pt}
 &  & \multirow{2}{*}{25} & \PRpowerhigh{0.418}{0.016} & \PRpowerpoint{0.375}{0.015} & \PRpowerhigh{0.246}{0.014} & \PRpowerpoint{0.230}{0.013} \\
 &  &  & \PRpowerinterval{0.388}{0.449} & \PRpowerinterval{0.346}{0.405} & \PRpowerinterval{0.220}{0.274} & \PRpowerinterval{0.205}{0.257} \\
\noalign{\vskip 0.7pt}
\cdashline{3-7}
\noalign{\vskip 1.5pt}
 &  & \multirow{2}{*}{50} & \PRpowerhigh{0.485}{0.016} & \PRpowerpoint{0.439}{0.016} & \PRpowerhigh{0.289}{0.014} & \PRpowerpoint{0.265}{0.014} \\
 &  &  & \PRpowerinterval{0.454}{0.516} & \PRpowerinterval{0.409}{0.470} & \PRpowerinterval{0.262}{0.318} & \PRpowerinterval{0.239}{0.293} \\
\noalign{\vskip 0.7pt}
\cdashline{3-7}
\noalign{\vskip 1.5pt}
 &  & \multirow{2}{*}{75} & \PRpowerhigh{0.512}{0.016} & \PRpowerpoint{0.469}{0.016} & \PRpowerhigh{0.315}{0.015} & \PRpowerpoint{0.290}{0.014} \\
 &  &  & \PRpowerinterval{0.481}{0.543} & \PRpowerinterval{0.438}{0.500} & \PRpowerinterval{0.287}{0.344} & \PRpowerinterval{0.263}{0.319} \\
\cmidrule(lr){2-7}
 & \multirow{10}{*}[-4pt]{2} & \multirow{2}{*}{1} & \PRpowerhigh{0.564}{0.016} & \PRpowerpoint{0.513}{0.016} & \PRpowerhigh{0.787}{0.013} & \PRpowerpoint{0.766}{0.013} \\
 &  &  & \PRpowerinterval{0.533}{0.594} & \PRpowerinterval{0.482}{0.544} & \PRpowerinterval{0.761}{0.811} & \PRpowerinterval{0.739}{0.791} \\
\noalign{\vskip 0.7pt}
\cdashline{3-7}
\noalign{\vskip 1.5pt}
 &  & \multirow{2}{*}{5} & \PRpowerhigh{0.555}{0.016} & \PRpowerpoint{0.505}{0.016} & \PRpowerhigh{0.812}{0.012} & \PRpowerpoint{0.786}{0.013} \\
 &  &  & \PRpowerinterval{0.524}{0.586} & \PRpowerinterval{0.474}{0.536} & \PRpowerinterval{0.787}{0.835} & \PRpowerinterval{0.760}{0.810} \\
\noalign{\vskip 0.7pt}
\cdashline{3-7}
\noalign{\vskip 1.5pt}
 &  & \multirow{2}{*}{25} & \PRpowerhigh{0.552}{0.016} & \PRpowerpoint{0.510}{0.016} & \PRpowerhigh{0.794}{0.013} & \PRpowerpoint{0.777}{0.013} \\
 &  &  & \PRpowerinterval{0.521}{0.583} & \PRpowerinterval{0.479}{0.541} & \PRpowerinterval{0.768}{0.818} & \PRpowerinterval{0.750}{0.802} \\
\noalign{\vskip 0.7pt}
\cdashline{3-7}
\noalign{\vskip 1.5pt}
 &  & \multirow{2}{*}{50} & \PRpowerhigh{0.560}{0.016} & \PRpowerpoint{0.501}{0.016} & \PRpowerhigh{0.760}{0.014} & \PRpowerpoint{0.741}{0.014} \\
 &  &  & \PRpowerinterval{0.529}{0.590} & \PRpowerinterval{0.470}{0.532} & \PRpowerinterval{0.733}{0.785} & \PRpowerinterval{0.713}{0.767} \\
\noalign{\vskip 0.7pt}
\cdashline{3-7}
\noalign{\vskip 1.5pt}
 &  & \multirow{2}{*}{75} & \PRpowerhigh{0.535}{0.016} & \PRpowerpoint{0.502}{0.016} & \PRpowerhigh{0.767}{0.013} & \PRpowerpoint{0.749}{0.014} \\
 &  &  & \PRpowerinterval{0.504}{0.566} & \PRpowerinterval{0.471}{0.533} & \PRpowerinterval{0.740}{0.792} & \PRpowerinterval{0.721}{0.775} \\
\midrule
\multirow{20}{*}[-10pt]{\rotatebox[origin=c]{90}{Permuted block}} & \multirow{10}{*}[-4pt]{1} & \multirow{2}{*}{1} & \PRpowerhigh{0.338}{0.015} & \PRpowerpoint{0.282}{0.014} & \PRpowerhigh{0.198}{0.013} & \PRpowerpoint{0.176}{0.012} \\
 &  &  & \PRpowerinterval{0.309}{0.368} & \PRpowerinterval{0.255}{0.311} & \PRpowerinterval{0.174}{0.224} & \PRpowerinterval{0.154}{0.201} \\
\noalign{\vskip 0.7pt}
\cdashline{3-7}
\noalign{\vskip 1.5pt}
 &  & \multirow{2}{*}{5} & \PRpowerhigh{0.395}{0.015} & \PRpowerpoint{0.332}{0.015} & \PRpowerhigh{0.219}{0.013} & \PRpowerpoint{0.193}{0.012} \\
 &  &  & \PRpowerinterval{0.365}{0.426} & \PRpowerinterval{0.304}{0.362} & \PRpowerinterval{0.194}{0.246} & \PRpowerinterval{0.170}{0.219} \\
\noalign{\vskip 0.7pt}
\cdashline{3-7}
\noalign{\vskip 1.5pt}
 &  & \multirow{2}{*}{25} & \PRpowerhigh{0.445}{0.016} & \PRpowerpoint{0.385}{0.015} & \PRpowerhigh{0.220}{0.013} & \PRpowerpoint{0.201}{0.013} \\
 &  &  & \PRpowerinterval{0.414}{0.476} & \PRpowerinterval{0.355}{0.416} & \PRpowerinterval{0.195}{0.247} & \PRpowerinterval{0.177}{0.227} \\
\noalign{\vskip 0.7pt}
\cdashline{3-7}
\noalign{\vskip 1.5pt}
 &  & \multirow{2}{*}{50} & \PRpowerhigh{0.487}{0.016} & \PRpowerpoint{0.443}{0.016} & \PRpowerhigh{0.242}{0.014} & \PRpowerpoint{0.219}{0.013} \\
 &  &  & \PRpowerinterval{0.456}{0.518} & \PRpowerinterval{0.412}{0.474} & \PRpowerinterval{0.216}{0.270} & \PRpowerinterval{0.194}{0.246} \\
\noalign{\vskip 0.7pt}
\cdashline{3-7}
\noalign{\vskip 1.5pt}
 &  & \multirow{2}{*}{75} & \PRpowerhigh{0.541}{0.016} & \PRpowerpoint{0.481}{0.016} & \PRpowerhigh{0.304}{0.015} & \PRpowerpoint{0.275}{0.014} \\
 &  &  & \PRpowerinterval{0.510}{0.572} & \PRpowerinterval{0.450}{0.512} & \PRpowerinterval{0.276}{0.333} & \PRpowerinterval{0.248}{0.303} \\
\cmidrule(lr){2-7}
 & \multirow{10}{*}[-4pt]{2} & \multirow{2}{*}{1} & \PRpowerhigh{0.493}{0.016} & \PRpowerpoint{0.436}{0.016} & \PRpowerhigh{0.769}{0.013} & \PRpowerpoint{0.749}{0.014} \\
 &  &  & \PRpowerinterval{0.462}{0.524} & \PRpowerinterval{0.406}{0.467} & \PRpowerinterval{0.742}{0.794} & \PRpowerinterval{0.721}{0.775} \\
\noalign{\vskip 0.7pt}
\cdashline{3-7}
\noalign{\vskip 1.5pt}
 &  & \multirow{2}{*}{5} & \PRpowerhigh{0.548}{0.016} & \PRpowerpoint{0.489}{0.016} & \PRpowerhigh{0.794}{0.013} & \PRpowerpoint{0.777}{0.013} \\
 &  &  & \PRpowerinterval{0.517}{0.579} & \PRpowerinterval{0.458}{0.520} & \PRpowerinterval{0.768}{0.818} & \PRpowerinterval{0.750}{0.802} \\
\noalign{\vskip 0.7pt}
\cdashline{3-7}
\noalign{\vskip 1.5pt}
 &  & \multirow{2}{*}{25} & \PRpowerhigh{0.577}{0.016} & \PRpowerpoint{0.522}{0.016} & \PRpowerhigh{0.786}{0.013} & \PRpowerpoint{0.757}{0.014} \\
 &  &  & \PRpowerinterval{0.546}{0.607} & \PRpowerinterval{0.491}{0.553} & \PRpowerinterval{0.760}{0.810} & \PRpowerinterval{0.729}{0.783} \\
\noalign{\vskip 0.7pt}
\cdashline{3-7}
\noalign{\vskip 1.5pt}
 &  & \multirow{2}{*}{50} & \PRpowerhigh{0.563}{0.016} & \PRpowerpoint{0.524}{0.016} & \PRpowerhigh{0.797}{0.013} & \PRpowerpoint{0.767}{0.013} \\
 &  &  & \PRpowerinterval{0.532}{0.593} & \PRpowerinterval{0.493}{0.555} & \PRpowerinterval{0.771}{0.821} & \PRpowerinterval{0.740}{0.792} \\
\noalign{\vskip 0.7pt}
\cdashline{3-7}
\noalign{\vskip 1.5pt}
 &  & \multirow{2}{*}{75} & \PRpowerhigh{0.554}{0.016} & \PRpowerpoint{0.493}{0.016} & \PRpowerhigh{0.762}{0.013} & \PRpowerpoint{0.746}{0.014} \\
 &  &  & \PRpowerinterval{0.523}{0.585} & \PRpowerinterval{0.462}{0.524} & \PRpowerinterval{0.735}{0.787} & \PRpowerinterval{0.718}{0.772} \\
\bottomrule
\end{tabular}
\endgroup
\end{table}


\begin{table}[p]
\PRfloatspacing
\centering
\caption{Empirical power under $\Sigma_4$ for RAPTT and P-RAPTT.
Entries give power (MCSE) and 95\% Wilson intervals.
Matched data and projections within repetitions. Support: percentage of nonzero components of $\mu_1-\mu_2$.
Alternatives 1 and 2 satisfy $\frac12(\mu_1-\mu_2)^\top\Sigma^{-1}(\mu_1-\mu_2)=1$
and $\|\mu_1-\mu_2\|_2^2/\sqrt{\operatorname{tr}(\Sigma^2)}=0.1$, respectively.
Settings: $\alpha=0.05$, $N_{\mathrm{sim}}=1000$, $m=5000$, $B=4999$.
\PRpowernote}
\label{tab:praptt-power-sigma4}
\begingroup
\PRpowerformat
\begin{tabular}{@{}ccccc@{\hspace{17pt}}cc@{}}
\toprule
\PRpowerheader
\midrule
\multirow{20}{*}[-10pt]{\rotatebox[origin=c]{90}{Haar}} & \multirow{10}{*}[-4pt]{1} & \multirow{2}{*}{1} & \PRpowerhigh{0.598}{0.016} & \PRpowerpoint{0.575}{0.016} & \PRpowerhigh{0.353}{0.015} & \PRpowerpoint{0.318}{0.015} \\
 &  &  & \PRpowerinterval{0.567}{0.628} & \PRpowerinterval{0.544}{0.605} & \PRpowerinterval{0.324}{0.383} & \PRpowerinterval{0.290}{0.348} \\
\noalign{\vskip 0.7pt}
\cdashline{3-7}
\noalign{\vskip 1.5pt}
 &  & \multirow{2}{*}{5} & \PRpowerhigh{0.642}{0.015} & \PRpowerpoint{0.632}{0.015} & \PRpowerhigh{0.368}{0.015} & \PRpowerpoint{0.308}{0.015} \\
 &  &  & \PRpowerinterval{0.612}{0.671} & \PRpowerinterval{0.602}{0.661} & \PRpowerinterval{0.339}{0.398} & \PRpowerinterval{0.280}{0.337} \\
\noalign{\vskip 0.7pt}
\cdashline{3-7}
\noalign{\vskip 1.5pt}
 &  & \multirow{2}{*}{25} & \PRpowerhigh{0.610}{0.015} & \PRpowerpoint{0.596}{0.016} & \PRpowerhigh{0.408}{0.016} & \PRpowerpoint{0.363}{0.015} \\
 &  &  & \PRpowerinterval{0.579}{0.640} & \PRpowerinterval{0.565}{0.626} & \PRpowerinterval{0.378}{0.439} & \PRpowerinterval{0.334}{0.393} \\
\noalign{\vskip 0.7pt}
\cdashline{3-7}
\noalign{\vskip 1.5pt}
 &  & \multirow{2}{*}{50} & \PRpowerhigh{0.668}{0.015} & \PRpowerpoint{0.657}{0.015} & \PRpowerhigh{0.433}{0.016} & \PRpowerpoint{0.393}{0.015} \\
 &  &  & \PRpowerinterval{0.638}{0.696} & \PRpowerinterval{0.627}{0.686} & \PRpowerinterval{0.403}{0.464} & \PRpowerinterval{0.363}{0.424} \\
\noalign{\vskip 0.7pt}
\cdashline{3-7}
\noalign{\vskip 1.5pt}
 &  & \multirow{2}{*}{75} & \PRpowerhigh{0.761}{0.013} & \PRpowerpoint{0.756}{0.014} & \PRpowerhigh{0.517}{0.016} & \PRpowerpoint{0.470}{0.016} \\
 &  &  & \PRpowerinterval{0.734}{0.786} & \PRpowerinterval{0.728}{0.782} & \PRpowerinterval{0.486}{0.548} & \PRpowerinterval{0.439}{0.501} \\
\cmidrule(lr){2-7}
 & \multirow{10}{*}[-4pt]{2} & \multirow{2}{*}{1} & \PRpowerhigh{0.612}{0.015} & \PRpowerpoint{0.599}{0.015} & \PRpowerhigh{0.847}{0.011} & \PRpowerpoint{0.821}{0.012} \\
 &  &  & \PRpowerinterval{0.581}{0.642} & \PRpowerinterval{0.568}{0.629} & \PRpowerinterval{0.823}{0.868} & \PRpowerinterval{0.796}{0.844} \\
\noalign{\vskip 0.7pt}
\cdashline{3-7}
\noalign{\vskip 1.5pt}
 &  & \multirow{2}{*}{5} & \PRpowerhigh{0.595}{0.016} & \PRpowerpoint{0.584}{0.016} & \PRpowerhigh{0.838}{0.012} & \PRpowerpoint{0.802}{0.013} \\
 &  &  & \PRpowerinterval{0.564}{0.625} & \PRpowerinterval{0.553}{0.614} & \PRpowerinterval{0.814}{0.860} & \PRpowerinterval{0.776}{0.826} \\
\noalign{\vskip 0.7pt}
\cdashline{3-7}
\noalign{\vskip 1.5pt}
 &  & \multirow{2}{*}{25} & \PRpowerhigh{0.594}{0.016} & \PRpowerpoint{0.582}{0.016} & \PRpowerhigh{0.824}{0.012} & \PRpowerpoint{0.797}{0.013} \\
 &  &  & \PRpowerinterval{0.563}{0.624} & \PRpowerinterval{0.551}{0.612} & \PRpowerinterval{0.799}{0.846} & \PRpowerinterval{0.771}{0.821} \\
\noalign{\vskip 0.7pt}
\cdashline{3-7}
\noalign{\vskip 1.5pt}
 &  & \multirow{2}{*}{50} & \PRpowerhigh{0.547}{0.016} & \PRpowerpoint{0.533}{0.016} & \PRpowerhigh{0.801}{0.013} & \PRpowerpoint{0.776}{0.013} \\
 &  &  & \PRpowerinterval{0.516}{0.578} & \PRpowerinterval{0.502}{0.564} & \PRpowerinterval{0.775}{0.825} & \PRpowerinterval{0.749}{0.801} \\
\noalign{\vskip 0.7pt}
\cdashline{3-7}
\noalign{\vskip 1.5pt}
 &  & \multirow{2}{*}{75} & \PRpowerhigh{0.502}{0.016} & \PRpowerpoint{0.488}{0.016} & \PRpowerhigh{0.767}{0.013} & \PRpowerpoint{0.724}{0.014} \\
 &  &  & \PRpowerinterval{0.471}{0.533} & \PRpowerinterval{0.457}{0.519} & \PRpowerinterval{0.740}{0.792} & \PRpowerinterval{0.695}{0.751} \\
\midrule
\multirow{20}{*}[-10pt]{\rotatebox[origin=c]{90}{Permuted block}} & \multirow{10}{*}[-4pt]{1} & \multirow{2}{*}{1} & \PRpowerhigh{0.536}{0.016} & \PRpowerpoint{0.509}{0.016} & \PRpowerhigh{0.359}{0.015} & \PRpowerpoint{0.323}{0.015} \\
 &  &  & \PRpowerinterval{0.505}{0.567} & \PRpowerinterval{0.478}{0.540} & \PRpowerinterval{0.330}{0.389} & \PRpowerinterval{0.295}{0.353} \\
\noalign{\vskip 0.7pt}
\cdashline{3-7}
\noalign{\vskip 1.5pt}
 &  & \multirow{2}{*}{5} & \PRpowerhigh{0.601}{0.015} & \PRpowerpoint{0.577}{0.016} & \PRpowerhigh{0.334}{0.015} & \PRpowerpoint{0.286}{0.014} \\
 &  &  & \PRpowerinterval{0.570}{0.631} & \PRpowerinterval{0.546}{0.607} & \PRpowerinterval{0.305}{0.364} & \PRpowerinterval{0.259}{0.315} \\
\noalign{\vskip 0.7pt}
\cdashline{3-7}
\noalign{\vskip 1.5pt}
 &  & \multirow{2}{*}{25} & \PRpowerhigh{0.627}{0.015} & \PRpowerpoint{0.602}{0.015} & \PRpowerhigh{0.375}{0.015} & \PRpowerpoint{0.330}{0.015} \\
 &  &  & \PRpowerinterval{0.597}{0.656} & \PRpowerinterval{0.571}{0.632} & \PRpowerinterval{0.346}{0.405} & \PRpowerinterval{0.302}{0.360} \\
\noalign{\vskip 0.7pt}
\cdashline{3-7}
\noalign{\vskip 1.5pt}
 &  & \multirow{2}{*}{50} & \PRpowerhigh{0.697}{0.015} & \PRpowerpoint{0.670}{0.015} & \PRpowerhigh{0.440}{0.016} & \PRpowerpoint{0.406}{0.016} \\
 &  &  & \PRpowerinterval{0.668}{0.725} & \PRpowerinterval{0.640}{0.698} & \PRpowerinterval{0.410}{0.471} & \PRpowerinterval{0.376}{0.437} \\
\noalign{\vskip 0.7pt}
\cdashline{3-7}
\noalign{\vskip 1.5pt}
 &  & \multirow{2}{*}{75} & \PRpowerhigh{0.752}{0.014} & \PRpowerpoint{0.721}{0.014} & \PRpowerhigh{0.522}{0.016} & \PRpowerpoint{0.472}{0.016} \\
 &  &  & \PRpowerinterval{0.724}{0.778} & \PRpowerinterval{0.692}{0.748} & \PRpowerinterval{0.491}{0.553} & \PRpowerinterval{0.441}{0.503} \\
\cmidrule(lr){2-7}
 & \multirow{10}{*}[-4pt]{2} & \multirow{2}{*}{1} & \PRpowerhigh{0.516}{0.016} & \PRpowerpoint{0.490}{0.016} & \PRpowerhigh{0.822}{0.012} & \PRpowerpoint{0.792}{0.013} \\
 &  &  & \PRpowerinterval{0.485}{0.547} & \PRpowerinterval{0.459}{0.521} & \PRpowerinterval{0.797}{0.844} & \PRpowerinterval{0.766}{0.816} \\
\noalign{\vskip 0.7pt}
\cdashline{3-7}
\noalign{\vskip 1.5pt}
 &  & \multirow{2}{*}{5} & \PRpowerhigh{0.592}{0.016} & \PRpowerpoint{0.567}{0.016} & \PRpowerhigh{0.829}{0.012} & \PRpowerpoint{0.782}{0.013} \\
 &  &  & \PRpowerinterval{0.561}{0.622} & \PRpowerinterval{0.536}{0.597} & \PRpowerinterval{0.804}{0.851} & \PRpowerinterval{0.755}{0.806} \\
\noalign{\vskip 0.7pt}
\cdashline{3-7}
\noalign{\vskip 1.5pt}
 &  & \multirow{2}{*}{25} & \PRpowerhigh{0.600}{0.015} & \PRpowerpoint{0.572}{0.016} & \PRpowerhigh{0.819}{0.012} & \PRpowerpoint{0.787}{0.013} \\
 &  &  & \PRpowerinterval{0.569}{0.630} & \PRpowerinterval{0.541}{0.602} & \PRpowerinterval{0.794}{0.842} & \PRpowerinterval{0.761}{0.811} \\
\noalign{\vskip 0.7pt}
\cdashline{3-7}
\noalign{\vskip 1.5pt}
 &  & \multirow{2}{*}{50} & \PRpowerhigh{0.536}{0.016} & \PRpowerpoint{0.509}{0.016} & \PRpowerhigh{0.780}{0.013} & \PRpowerpoint{0.753}{0.014} \\
 &  &  & \PRpowerinterval{0.505}{0.567} & \PRpowerinterval{0.478}{0.540} & \PRpowerinterval{0.753}{0.805} & \PRpowerinterval{0.725}{0.779} \\
\noalign{\vskip 0.7pt}
\cdashline{3-7}
\noalign{\vskip 1.5pt}
 &  & \multirow{2}{*}{75} & \PRpowerhigh{0.534}{0.016} & \PRpowerpoint{0.510}{0.016} & \PRpowerhigh{0.784}{0.013} & \PRpowerpoint{0.757}{0.014} \\
 &  &  & \PRpowerinterval{0.503}{0.565} & \PRpowerinterval{0.479}{0.541} & \PRpowerinterval{0.757}{0.808} & \PRpowerinterval{0.729}{0.783} \\
\bottomrule
\end{tabular}
\endgroup
\end{table}

To interpret these differences, consider two settings from Table~\ref{tab:praptt-size}. For $p=1000$ under $\Sigma_1$ with Haar projections, the empirical sizes of RAPTT and P-RAPTT are $0.034$ and $0.055$, respectively. Under Alternative~1 with $1\%$ support, their empirical powers are $0.374$ and $0.445$. In $71$ of the $1000$ repetitions, only P-RAPTT rejects. In the remaining $929$, the two decisions agree. Thus the estimated power difference is $0.071$ (paired MCSE $0.0081$).

For $p=200$ under $\Sigma_3$ with permuted-block projections, the empirical sizes of RAPTT and P-RAPTT are $0.069$ and $0.055$, respectively. Under Alternative~1 with $5\%$ support, their empirical powers are $0.395$ and $0.332$. In all $63$ repetitions in which the decisions differ, RAPTT alone rejects, giving an estimated difference of $-0.063$ (paired MCSE $0.0077$).

In each of the sixteen settings, the average of the ten empirical power differences has the same sign as the empirical size difference. This association does not establish how much of the difference in power is attributable to the difference in size. The two procedures are compared at a common nominal level of $0.05$, and their actual sizes may differ. Theorem~\ref{thm:exactness of test}(ii) guarantees that P-RAPTT attains size $0.05$ for each covariance matrix in the study while retaining the observed RAPTT aggregate.

\FloatBarrier

\section{Conclusion}\label{sec:conclusion}

In this article, we have revisited the calibration of RAPTT proposed by \citet{srivastava2016raptt}. Although each projected $p$-value is uniformly distributed under the null hypothesis, the dependence among the projected $p$-values computed from the same observations can depend on the common population covariance matrix. As a consequence, the null distribution of their average can depend on the covariance matrix, even as the number of projections tends to infinity. This corrects the covariance invariance assertion in Theorem~2 of \citet{srivastava2016raptt}.

We have proposed P-RAPTT, which retains the RAPTT statistic and calibrates it using a Monte Carlo permutation procedure. Under the original Gaussian two-sample model, P-RAPTT provides finite-sample level control. For $k\geq2$, the permutation rank is exactly uniform conditional on the realized projection matrices, yielding exact size whenever $\alpha(B+1)$ is an integer. Further, for a fixed number of projections, P-RAPTT is consistent under the projected-signal condition used in RAPTT, even with a fixed number of reference allocations, provided that $1/(B+1)\leq\alpha$. The QR representation facilitates computation by avoiding repeated factorization of the allocation-specific projected covariance matrices.

The simulation study illustrates the exact finite-sample null distribution of the P-RAPTT permutation $p$-value. Under the simulation settings of \citet{srivastava2016raptt}, the matched comparison shows that the change in calibration can lead to either an increase or a decrease in empirical power. These differences should be interpreted in conjunction with the corresponding null rejection probabilities.

Thus, P-RAPTT retains the random projection and aggregation framework of RAPTT while providing finite-sample calibration through permutation, without requiring covariance invariance of the null distribution of the aggregate.

\section*{Code Availability}
The R implementation of P-RAPTT, together with illustrative examples and numerical verification scripts, is available at \url{https://github.com/Radhendushka/P-RAPTT}. Version 1.0.0 accompanies the present article.

\section*{Declaration of Generative AI Use}

The author used ChatGPT (OpenAI; model versions: GPT-6.2) to assist in exploring and reviewing mathematical arguments, refining manuscript text, developing and verifying computational code, analysing simulation results, and preparing statistical displays.  The author has critically reviewed and independently verified the final mathematical arguments, numerical results and references, has reviewed the applicable terms of use, and takes full responsibility for the originality, accuracy and integrity of the work.

\clearpage
\appendix
\section*{Appendix}

\setcounter{subsection}{0}
\renewcommand{\thesubsection}{A.\arabic{subsection}}

\setcounter{equation}{0}
\renewcommand{\theequation}{A.\arabic{equation}}

\renewcommand{\theHequation}{appendix.\arabic{equation}}
\renewcommand{\theHsubsection}{appendix.\arabic{subsection}}

\subsection{Proof of Proposition~\ref{counter_ex}}\label{subsec:A1}
{\bf Overview of proof:} To show that the limiting null law depends on $\Sigma_\lambda$, we compare $\operatorname{Var}(M_\lambda)$, where $M_\lambda=E(\theta_{1,\lambda}^*\mid \boldsymbol{X},\boldsymbol{Y})$. We verify admissibility and show that $\bar\theta_{m,\lambda}^*$ converges to $M_\lambda$ in $L^2$ for each fixed $\lambda$. We then prove that $\operatorname{Var}(M_1)<1/12$, whereas $\operatorname{Var}(M_\lambda)\to1/12$ as $\lambda\to\infty$, which gives the required finite $\lambda_0$. The covariance dependence of the finite-$m$ aggregate then follows from its variance representation in terms of $\operatorname{Var}(M_\lambda)$.

\begin{proof} {\it Part (a)}. By construction, $\{\boldsymbol{R}_i\}_{i\ge 1}$ is a sequence of iid random matrices, independent of data matrices $\boldsymbol{X}$ and $\boldsymbol{Y}$. In addition, note that
$$\boldsymbol{R}_i^\top \boldsymbol{R}_i=
\cos^2\Phi_i+\sin^2\Phi_i= 1=
\boldsymbol{I}_1, \text{ for } i\ge 1.$$
Now, let $\boldsymbol{\delta}= [\delta_1, \delta_2]^\top \in\mathbb{R}^2$ be a fixed nonzero vector. Then, by using polar coordinates, $\boldsymbol{\delta}= r_\delta[ \cos\phi_\delta, \sin\phi_\delta]^\top$ with $r_\delta=\sqrt{\delta_1^2+\delta_2^2}>0$, $\cos\phi_\delta=\frac{\delta_1}{r_\delta}$ and $\sin\phi_\delta=\frac{\delta_2}{r_\delta}$. Then, we have
\begin{equation}
\delta^\top \boldsymbol{R}_i
=
r_\delta \cos(\Phi_i-\phi_\delta).
\end{equation}
Since $\Phi_i\sim\operatorname{Uniform}(0,2\pi)$, $\|\boldsymbol{\delta}^\top\boldsymbol{R}_i\|_2^2 =r_\delta^2\cos^2(\Phi_i-\phi_\delta)$ has a continuous distribution with
\[
E\|\boldsymbol{\delta}^\top\boldsymbol{R}_i\|_2^2
=r_\delta^2 E\{\cos^2(\Phi_i-\phi_\delta)\}
=\frac{r_\delta^2}{2}<\infty.
\]
Thus, $\{\boldsymbol{R}_i\}_{i\ge 1}$ is a sequence of iid RAPTT admissible projection matrices. This completes the proof of part~(a). 

\bigskip\noindent
{\it Part (b).} 
Let $\boldsymbol{U}\in\mathbb{R}^{n_1\times2}$ and $\boldsymbol{V}\in\mathbb{R}^{n_2\times2}$ have mutually independent $N(0,1)$ entries, independent of $\{\Phi_i\}_{i\geq1}$. For each fixed $\lambda>0$, the data matrices $\boldsymbol{X}$ and $\boldsymbol{Y}$ in Proposition~\ref{counter_ex} can be represented as $\boldsymbol{X}\equiv\boldsymbol{U}D_\lambda$ and  $\boldsymbol{Y}\equiv\boldsymbol{V}D_\lambda$ with $D_\lambda=\operatorname{diag}(\sqrt{\lambda},1)$. We use the same realizations of $\boldsymbol{U}$, $\boldsymbol{V}$ and $\{\Phi_i\}_{i\geq1}$ for all $\lambda>0$. For notational simplicity, we suppress the dependence on $\lambda$ in $\boldsymbol{X}$, $\boldsymbol{Y}$ and $S$. Let $\overline{U}$, $\overline{V}$ and $\widetilde S$ denote the sample means and the pooled sample covariance matrix corresponding to $\boldsymbol{U}$ and $\boldsymbol{V}$. Then, the sample means and the pooled sample covariance matrix corresponding to $\boldsymbol{X}$ and $\boldsymbol{Y}$ are given by
\[
\overline{X}
=D_\lambda\overline{U},
\qquad
\overline{Y}
=D_\lambda\overline{V},
\qquad
S=D_\lambda\widetilde S D_\lambda.
\]
By using \eqref{raptt_stats} and \eqref{eq:Projected_hotelling_T2}, with $k=1$, we have
\begin{align}
\bar{\theta}^*_{m,\lambda}
&=\frac1m\sum_{i=1}^m \theta_{i,\lambda}^*=\frac{1}{m}\sum_{i=1}^m 
\left[1-F_{1,n}\left(T_{\boldsymbol{R}_i,\lambda}^2\right)\right]\label{eq:simplified_raptt_stats}\\
    T_{\boldsymbol{R}_i,\lambda}^2&=\kappa\frac{(\boldsymbol{R}_i^\top D_\lambda(\overline{U}-\overline{V}))^2}{\boldsymbol{R}_i^\top  D_\lambda\widetilde{S}D_\lambda\boldsymbol{R}_i}. \label{eq:simplified_TR2}
\end{align}
Here, we use the subscript $\lambda$ in the test statistic and the corresponding projected $p$-values to indicate their dependence on $\lambda$. Since $D_\lambda$ is nonsingular for each $\lambda>0$, conditioning on $(\boldsymbol{X},\boldsymbol{Y})$ is equivalent to conditioning on $(\boldsymbol{U},\boldsymbol{V})$. Thus,
\[
M_\lambda:=E(\theta_{1,\lambda}^*\mid
\boldsymbol{X},\boldsymbol{Y})=
E(\theta_{1,\lambda}^*\mid
\boldsymbol{U},\boldsymbol{V}).
\]
Conditional on $\boldsymbol{U}$ and $\boldsymbol{V}$, the projected $p$-values
$\{\theta_{i,\lambda}^*\}_{i\geq1}$ are iid and bounded. Further, since $T_{\boldsymbol{R}_i,\lambda}^2 \mid\boldsymbol{R}_i\sim F_{1,n}$, we have $\theta_{i,\lambda}^* \mid\boldsymbol{R}_i\sim\operatorname{Uniform}(0,1)$. From now on, unless conditioning is displayed explicitly, probabilities, expectations, and covariances include randomness from both the data and the projections. Therefore, for each fixed $\lambda>0$, we have
\begin{align}\label{eq:limiting_dist_M_lambda}
E\left[
(\bar{\theta}_{m,\lambda}^*-M_\lambda)^2
\right]
=
\frac1m
E\left[
\text{Var}
(\theta_{1,\lambda}^*| \boldsymbol{U},\boldsymbol{V})
\right]\le\frac1{4m}\implies \bar{\theta}_{m,\lambda}^*\stackrel{L^2}{\to} M_\lambda \text{ as } m\to\infty.
\end{align}
Conditional iid property and the uniform marginal null distributions give
\[
E(M_\lambda)=\frac12,
\qquad
E(M_\lambda^2)
=E(\theta_{1,\lambda}^*\theta_{2,\lambda}^*).
\]
Therefore,
\begin{align}
c_\lambda
&:=\operatorname{Var}(M_\lambda)
=E(M_\lambda^2)-\frac14  =E[\theta_{1,\lambda}^*\theta_{2,\lambda}^*]
-\frac14 =\operatorname{Cov}
(\theta_{1,\lambda}^*,\theta_{2,\lambda}^*)
\nonumber\\
&=\frac1{12}
-\frac12 E\left[
(\theta_{1,\lambda}^*-\theta_{2,\lambda}^*)^2
\right].
\label{eq:c_lambda}
\end{align}
To complete the proof, it suffices to find $\lambda_0>1$ such that $c_{\lambda_0}> c_{1}$.

Let $\lambda=1$. Since $D_1=\boldsymbol{I}_2$, we have $\boldsymbol{X}=\boldsymbol{U}$ and $\boldsymbol{Y}=\boldsymbol{V}$. Thus, by using \eqref{eq:simplified_TR2},
\begin{equation}\label{eq:simplified_TR2_lambda_1}
T_{\boldsymbol{R}_i,1}^2
=
\left\{
A_i^\top
(\overline{U}
-\overline{V})
\right\}^2,
\qquad
A_i:=
\frac{\sqrt{\kappa}\,\boldsymbol{R}_i}
{\sqrt{\boldsymbol{R}_i^\top
\widetilde S\boldsymbol{R}_i}},
\quad i=1,2.
\end{equation}
Since $F_{1,n}(\cdot)$ is strictly increasing on $[0,\infty)$, equality of the projected $p$-values is equivalent to equality of the corresponding Hotelling statistics. Therefore, by using \eqref{eq:simplified_raptt_stats} and \eqref{eq:simplified_TR2_lambda_1}, we have
\begin{equation}\label{eq:Diff_TRi_TRj}
    T_{\boldsymbol{R}_1,1}^2-T_{\boldsymbol{R}_2,1}^2=\left[(A_1-A_2)^\top(\overline{U}-\overline{V})\right]\left[(A_1+A_2)^\top(\overline{U}-\overline{V})\right]. 
\end{equation}
Note that $\overline{U}-\overline{V} \sim N_2(\boldsymbol{0},\kappa^{-1}I_2)$ and is independent of $\widetilde{ S}$. Since $\boldsymbol{R}_1$ and $\boldsymbol{R}_2$ are independent of $(\boldsymbol{U},\boldsymbol{V})$, we have
\begin{equation}\label{eq:Cond_dist_factors}
(A_1\pm A_2)^\top(\overline{U}-\overline{V})\Big|\widetilde{S},\boldsymbol{R}_1,\boldsymbol{R}_2\sim \mathcal{N}\left(0, \frac1\kappa\|A_1\pm A_2\|_2^2\right).
\end{equation}
Since $\{\Phi_i\}_{i\ge1}$ are iid Uniform($0,\ 2\pi$), we have
\begin{equation}\label{eq:equality_Ri_Rj}
    P(\boldsymbol{R}_1=\pm\boldsymbol{R}_2)=0.
\end{equation}
Since, conditional on $\boldsymbol{R}_i$, $n\boldsymbol{R}_i^\top\widetilde S\boldsymbol{R}_i \sim\chi_n^2$, we have
\begin{equation}\label{eq:S_positive}
P\left(
\boldsymbol{R}_i^\top\widetilde S\boldsymbol{R}_i>0,
\ i=1,2
\right)=1.
\end{equation}
Therefore, by using \eqref{eq:equality_Ri_Rj} and \eqref{eq:S_positive}, we have
\begin{equation}\label{eq:norm_Bi_Bj_prob_1}
P\left(
\|A_1-A_2\|_2^2>0,\,
\|A_1+A_2\|_2^2>0
\right)=1.
\end{equation}
By \eqref{eq:Cond_dist_factors} and \eqref{eq:norm_Bi_Bj_prob_1}, each of the two factors in \eqref{eq:Diff_TRi_TRj} has a nondegenerate conditional Gaussian distribution. Since their product can vanish only if at least one of the factors vanishes, we have
\begin{equation}\label{eq:cond_eqality_Tri_TRj}
P\left(T_{\boldsymbol{R}_1,1}^2=T_{\boldsymbol{R}_2,1}^2\Big|\widetilde{S},\boldsymbol{R}_1,\boldsymbol{R}_2\right)=0 \text{ almost surely}.
\end{equation}
Further, by using \eqref{eq:cond_eqality_Tri_TRj}, \eqref{eq:simplified_raptt_stats} and taking expectations with respect to the conditioning variables, we have
\begin{equation}\label{eq:eqality_theta_i_theta_j}
P\left(T_{\boldsymbol{R}_1,1}^2=T_{\boldsymbol{R}_2,1}^2\right)=0 \implies P\left(\theta_{1,1}^*=\theta_{2,1}^*\right)=0\implies P\left((\theta_{1,1}^*-\theta_{2,1}^*)^2>0\right)=1. 
\end{equation}
Therefore, by using \eqref{eq:c_lambda} and \eqref{eq:eqality_theta_i_theta_j}, we have
\begin{equation}\label{eq:c_1_strict_less}
    c_1<\frac1{12}.
\end{equation}

We now examine the behavior of $c_\lambda$ as $\lambda\to\infty$. Let $\overline{U}\equiv(\bar{u}_1, \bar{u}_2)^\top$, $\overline{V}\equiv(\bar{v}_1, \bar{v}_2)^\top$ and $\widetilde{S}\equiv\begin{pmatrix}
\tilde{s}_{11} & \tilde{s}_{12}\\
\tilde{s}_{21} & \tilde{s}_{22}
\end{pmatrix}$ and $d_j=\bar{ u}_j-\bar{ v}_j$ for $j=1,2$.
Now, by using \eqref{eq:simplified_TR2}, for $i\in\{1,2\}$, we have
\begin{equation}\label{eq:2simp_TR}
T_{\boldsymbol{R}_i,\lambda}^2
=
\kappa
\frac{
\left(
d_1\cos\Phi_i+
\lambda^{-1/2}d_2\sin\Phi_i
\right)^2
}{
\tilde{s}_{11}\cos^2\Phi_i
+2\lambda^{-1/2}\tilde{s}_{12}
\cos\Phi_i\sin\Phi_i
+\lambda^{-1}\tilde{s}_{22}\sin^2\Phi_i
}.
\end{equation}
Since $n\tilde{s}_{11}\sim\chi_n^2$ and
$\Phi_i\sim\operatorname{Uniform}(0,2\pi)$,
we have
\begin{equation}\label{eq:event_E_prob}
P(\mathcal{ E})=1,\qquad
\mathcal{ E}:=\{\tilde{s}_{11}>0,\,
\cos\Phi_1\neq0,\,
\cos\Phi_2\neq0\}.
\end{equation}
By using \eqref{eq:2simp_TR} and \eqref{eq:event_E_prob}, we have
\begin{equation}\label{eq:prop_Convergence_T2_lambda}
 T_{\boldsymbol{R}_i,\lambda}^2\to \kappa \frac{d_1^2}{\tilde{s}_{11}}\equiv \tilde{T}^2 \text{ almost surely as  } \lambda\to\infty \text{ for } i=1,2.    
\end{equation}
Therefore, this coupling shows that 
\begin{align}
    T_{\boldsymbol{R}_1,\lambda}^2-T_{\boldsymbol{R}_2,\lambda}^2\to 0 \text{ almost surely as }\lambda\to \infty. 
\end{align}
By using \eqref{eq:simplified_raptt_stats}, \eqref{eq:prop_Convergence_T2_lambda} and continuity of distribution function $F_{1,n}$ , we have
\begin{align}\label{eq:as_lim_theta_ij}
    \theta_{1,\lambda}^*-\theta_{2,\lambda}^*=F_{1,n}(T_{\boldsymbol{R}_2,\lambda}^2)-F_{1,n}(T_{\boldsymbol{R}_1,\lambda}^2)\to 0 \text{ almost surely as } \lambda\to\infty.
\end{align}
Since $0\leq
(\theta_{1,\lambda}^*-\theta_{2,\lambda}^*)^2
\leq1$, the dominated convergence theorem and
\eqref{eq:as_lim_theta_ij} give
\[
E\left[
(\theta_{1,\lambda}^*-\theta_{2,\lambda}^*)^2
\right]\to0
\quad\text{as }\lambda\to\infty.
\]
Therefore, by using \eqref{eq:c_lambda}, we have  
\begin{equation}\label{eq:lim_c_lambda}
    c_\lambda\to \frac1{12} \text{ as } \lambda\to\infty. 
\end{equation}
Let $\gamma=1/12-c_1>0$. By using \eqref{eq:lim_c_lambda}, there exists a finite $\lambda_0>1$ such that $c_{\lambda_0}\geq c_1+\gamma/2>c_1$. Thus, $M_{\lambda_0}$ and $M_1$ have different variances and hence different distributions. Together with \eqref{eq:limiting_dist_M_lambda}, this establishes the covariance dependence of the limiting null distribution.

Further, by using \eqref{eq:c_lambda} and the uniform marginal null distributions of the projected $p$-values,
\[
\operatorname{Var}(\bar\theta_{m,\lambda}^*)
=
\frac{1}{12m}+\frac{m-1}{m}c_\lambda.
\]
Therefore,
\[
\operatorname{Var}(\bar\theta_{m,\lambda_0}^*)
-
\operatorname{Var}(\bar\theta_{m,1}^*)
=
\frac{m-1}{m}(c_{\lambda_0}-c_1)>0
\]
for every $m\geq2$. This completes the proof.
\end{proof}

\begin{proof}[Proof of Remark~\ref{rem:highdim}] 
By construction, $\boldsymbol{R}_i^\top \boldsymbol{R}_i=1$. Further, for any nonzero $\boldsymbol{\delta}\in\mathbb{R}^p$, by spherical symmetry,
\[
\frac{\|\boldsymbol{\delta}^\top
\boldsymbol{R}_i\|_2^2}
{\|\boldsymbol{\delta}\|_2^2}
\sim\operatorname{Beta}
\left(\frac12,\frac{p-1}{2}\right).
\]
Thus, $\{\boldsymbol{R}_i\}_{i\geq1}$ is a sequence of iid RAPTT-admissible projections.

We use the coupling in the proof of Proposition~\ref{counter_ex} with $\boldsymbol{U}$ and $\boldsymbol{V}$ having $p$ columns and $D_\lambda=\operatorname{diag}(\sqrt{\lambda},1, \ldots,1)$. The representation in \eqref{eq:simplified_TR2} remains valid with these modifications. Note that the argument establishing $c_1<1/12$ remains valid for any $p\geq2$, since $P(\boldsymbol{R}_1=\pm\boldsymbol{R}_2)=0$ and the projected sample variances are positive almost surely, even when $\widetilde S$ is singular.

Note that, as $\lambda\to\infty$,
\[
\lambda^{-1/2}D_\lambda\boldsymbol{R}_i
\longrightarrow (R_i)_1\boldsymbol{e}_1,
\]
where $(R_i)_1$ denotes the first coordinate of $\boldsymbol{R}_i$ and $\boldsymbol{e}_1$ denotes the first standard basis vector in $\mathbb{R}^p$. Since $(R_i)_1\neq0$ and $\tilde{s}_{11}>0$ almost surely, by using \eqref{eq:simplified_TR2}, we have
\[
T_{\boldsymbol{R}_i,\lambda}^2
\longrightarrow
\kappa\frac{(\bar u_1-\bar v_1)^2}{\tilde{s}_{11}}
\quad\text{almost surely},\qquad i=1,2.
\]
Thus, by continuity of $F_{1,n}$ and the dominated convergence theorem, \eqref{eq:c_lambda} gives $c_\lambda\to1/12$ as $\lambda\to\infty$. The remaining arguments are identical to those in the proof of Proposition~\ref{counter_ex}.
\end{proof}

\subsection{Proof of Theorem~\ref{thm:ND}}\label{Appendix:A2}
\noindent\textbf{Overview of proof:} Since the effective allocation space is finite, it suffices to show that the aggregate scores corresponding to any two distinct effective allocations $g$ and $h$ are almost surely different. For a fixed projection collection, the joint absolute continuity of the pooled observations reduces this probability statement to showing that the zero set of the deterministic score difference $\mathcal{D}_{g,h}$, defined in \eqref{eq:def_D_gh}, has Lebesgue measure zero.

The argument uses four auxiliary lemmas, which are stated and proved below. We first introduce two regular domains, $\Omega_{g,h}$ and $\Omega_{g,h}^{+}$, defined in \eqref{eq:def_Omega} and \eqref{eq:lem2_def_omega_plus}, respectively. On $\Omega_{g,h}$, all the projected Hotelling statistics are well defined and $\mathcal{D}_{g,h}$ is continuous, whereas on $\Omega_{g,h}^{+}$ the projected Hotelling statistics are strictly positive and $\mathcal D_{g,h}$ is real analytic. Lemma~\ref{lem:lemma~2} establishes that both domains are open, path-connected, and of full Lebesgue measure. This is achieved by representing their complements as finite unions of smooth embedded submanifolds of codimension at least two and applying the geometric result in Lemma~\ref{lem:avoid_geometry}. The restrictions $k<n$ and $k\geq2$ enter through the codimension calculations for the rank-deficient sets and the zero-contrast sets, respectively.

Lemma~\ref{lem:lemma1} establishes the linear independence of the allocation contrast vectors and shows that their common orthogonal complement within $(\boldsymbol{1}_N)^\perp$ has dimension $N-3=n-1$. Since $k<n$, this space has dimension at least $k$, which allows us to construct in Lemma~\ref{lem:lemma~3} a matrix $\mathsf{W}^{\dagger}\in\Omega_{g,h}$ satisfying
\[
T_{\boldsymbol{R}_i,h}^{2}(\mathsf{W}^{\dagger})=0, \qquad
T_{\boldsymbol{R}_i,g}^{2}(\mathsf{W}^{\dagger})>0, \quad i=1,\ldots,m.
\]
Consequently, $\mathcal{D}_{g,h}(\mathsf{W}^{\dagger})<0$. Although $\mathsf{W}^{\dagger}$ does not belong to $\Omega_{g,h}^{+}$, continuity of $\mathcal D_{g,h}$ on $\Omega_{g,h}$ and the full-measure property of $\Omega_{g,h}^{+}$ establish that $\mathcal D_{g,h}$ is nonzero at some point in the latter domain. The zero-set property of nontrivial real-analytic functions on connected open domains, joint absolute continuity, and a finite union over distinct allocation pairs then complete the proof.

\begin{proof}
To establish \eqref{eq:nd_result}, it suffices to show that
\begin{equation}\label{eq:thm1_suffi_cond_result_ND}
P\left( \exists\,g,h\in\mathcal{G},\ g\neq h: \bar{\theta}_{m,g}^*(\boldsymbol{W})
=
\bar{\theta}_{m,h}^*(\boldsymbol{W}) \mid\mathcal{R} \right)
=0
\quad\text{almost surely}.
\end{equation}
Since $\mathcal{G}$ is finite, it suffices to fix $g\ne h$ and establish
\begin{equation}\label{eq:equality_bar_theta_g_h_fixed}
\ P\!\left( \bar\theta_{m,g}^*(\boldsymbol{W})=\bar\theta_{m,h}^*(\boldsymbol{W}) \mid\mathcal{ R} \right)=0\quad \text{almost surely}.
\end{equation}
Fix distinct allocations $g,h\in\mathcal{G}$. Under the assumptions of Theorem~\ref{thm:ND}, the joint distribution of $\boldsymbol{W}$ is absolutely continuous with respect to Lebesgue measure on $\mathbb{R}^{N\times p}$. Since $\boldsymbol{W}$ is independent of $\mathcal{R}$, its conditional distribution given $\mathcal{R}$ coincides with its marginal distribution almost surely. We now fix a realization of $\mathcal{R}$ for which all the projection matrices have full column rank. Throughout the deterministic argument below, the projection matrices $\boldsymbol{R}_1,\ldots,\boldsymbol{R}_m$ are held fixed.

For a generic deterministic matrix $\mathsf{W}\in\mathbb{R}^{N\times p}$, we define the pooled covariance matrix, the projected Hotelling statistics, and the aggregate score corresponding to $\mathsf{b}\in\{g,h\}$, by replacing the random matrix $\boldsymbol{W}$ in \eqref{eq:g_allocate_raptt_stats}, \eqref{eq:sec_fast_S_g_contrast_allocation}, and \eqref{eq:sec_fast_g_contrast_Projected_hotelling_T2} with $\mathsf{W}$. Specifically, wherever the required matrix inverses exist, we have
\begin{align} 
S_\mathsf{b}(\mathsf{W})&=\frac1n\mathsf{W}^\top \boldsymbol{H}_\mathsf{b}\mathsf{W} \text{ where } \boldsymbol{H}_\mathsf{b}=\boldsymbol{H}_N-\kappa a_\mathsf{b}a_\mathsf{b}^\top.\label{eq:S_g_contrast_allocation}\\
T_{\boldsymbol{R}_i,\mathsf{b}}^2(\mathsf{W})&=\kappa
a_\mathsf{b}^\top\mathsf{W} \boldsymbol{R}_{i}
\left(\boldsymbol{R}_{i}^\top S_\mathsf{b}(\mathsf{W}) \boldsymbol{R}_{i}\right)^{-1}\boldsymbol{R}_{i}^\top \mathsf{W}^\top a_\mathsf{b}, \label{eq:g_contrast_Projected_hotelling_T2}\\
\bar{\theta}^*_{m,\mathsf{b}}(\mathsf{W})
&= 
1-\frac1m\sum_{i=1}^m F_{k,n-k+1}\left(\frac{n-k+1}{nk}T_{\boldsymbol{R}_i,\mathsf{b}}^2(\mathsf{W})\right) \label{eq:g_contrast_raptt_stats}.
\end{align}
The projected pooled covariance matrices in \eqref{eq:g_contrast_Projected_hotelling_T2} need not be nonsingular for every $\mathsf{W}\in\mathbb{R}^{N\times p}$. To ensure that all the projected Hotelling statistics corresponding to the allocations $g$ and $h$ are well defined, we restrict our attention to the following regular domain:
\begin{align}\label{eq:def_Omega}
  \Omega_{g,h}
&:=
\left\{
\mathsf{W}\in\mathbb{R}^{N\times p}:
\boldsymbol{R}_i^\top S_\mathsf{b}(\mathsf{W})\boldsymbol{R}_i>0 
\text{ for } i=1,2,\ldots,m, \mathsf{b}\in\{g,h\}
\right\}.
\end{align}

By Lemma~\ref{lem:lemma~2}(a) below, $\Omega_{g,h}$ is open and path-connected, and its complement has Lebesgue measure zero, i.e., $\lambda_{Np} (\mathbb{R}^{N\times p} \setminus\Omega_{g,h})=0$, where $\lambda_{Np}$ denotes Lebesgue measure on the matrix space identified with $\mathbb{R}^{Np}$. For every $\mathsf{W}\in\Omega_{g,h}$, the functions in \eqref{eq:g_contrast_Projected_hotelling_T2} and \eqref{eq:g_contrast_raptt_stats} are well defined. Since the conditional distribution of $\boldsymbol{W}$ given $\mathcal{R}$ is absolutely continuous, we have
\[
P(\boldsymbol{W}\in\Omega_{g,h} \mid\mathcal{R})=1 \quad\text{almost surely}.
\]
Here, the dependence of $\Omega_{g,h}$ on the fixed projection collection is suppressed in the notation. The random aggregate score $\bar{\theta}_{m,\mathsf{b}}^*(\boldsymbol{W})$ in \eqref{eq:equality_bar_theta_g_h_fixed} is obtained by evaluating the deterministic function $\mathsf{W}\mapsto\bar{\theta}_{m,\mathsf b}^*(\mathsf{W})$ defined in \eqref{eq:g_contrast_raptt_stats} at the pooled random matrix $\boldsymbol{W}$. Thus, by using \eqref{eq:g_contrast_raptt_stats}, define the difference between the two aggregate scores as
\begin{align}\label{eq:def_D_gh}
\mathcal{D}_{g,h}(\mathsf{W})&:= \bar{\theta}_{m,g}^*(\mathsf{W})-\bar{\theta}_{m,h}^*(\mathsf{W})\nonumber\\
 &=\frac1m\sum_{i=1}^m \left[ F_{k,n-k+1}\left(\frac{n-k+1}{nk}T_{\boldsymbol{R}_i,h}^2(\mathsf{W})\right)
-
F_{k,n-k+1}\left(\frac{n-k+1}{nk}T_{\boldsymbol{R}_i,g}^2(\mathsf{ W})\right)\right].
\end{align}
Therefore, conditional on $\mathcal{R}$, the event in \eqref{eq:equality_bar_theta_g_h_fixed} coincides almost surely with the event $\{\boldsymbol{W}\in\Omega_{g,h}, \mathcal D_{g,h}(\boldsymbol{W})=0\}$. By absolute continuity of the conditional distribution of $\boldsymbol{W}$, to establish \eqref{eq:equality_bar_theta_g_h_fixed}, it is therefore sufficient to show that
\begin{equation}\label{eq:thm1_zeta_set_measure}
    \lambda_{Np}\left(\zeta_{g,h}\right)=0; \quad \zeta_{g,h}:=\left\{\mathsf{W}\in\Omega_{g,h}: \mathcal{D}_{g,h}(\mathsf{W})=0\right\}.
\end{equation}

To establish \eqref{eq:thm1_zeta_set_measure}, we use the zero-set property of real-analytic functions. Although the projected Hotelling statistics are real analytic on $\Omega_{g,h}$, the $F$-distribution function need not admit a real-analytic extension to a neighborhood of zero. Note that the density of the central $F$-distribution with degrees of freedom $(k,n-k+1)$ is given by
\[
\frac{\Gamma((n+1)/2)}{\Gamma(k/2)\Gamma((n-k+1)/2)} \left(\frac{k}{n-k+1}\right)^{k/2} x^{k/2-1} \left(1+\frac{kx}{n-k+1}\right)^{-(n+1)/2}, \qquad x>0.
\]
Since the density is real analytic on $(0,\infty)$, so is its antiderivative, the distribution function $F_{k,n-k+1}$. Further, we have
\[
F_{k,n-k+1}(x) = \frac{\Gamma((n+1)/2)}{\Gamma(k/2+1)\Gamma((n-k+1)/2)} \left(\frac{k}{n-k+1}\right)^{k/2} \  x^{k/2}\{1+O(x)\}, \qquad x\downarrow 0.
\]
For odd $k$, the noninteger exponent $k/2$ precludes a real-analytic extension to a neighborhood of zero. Moreover, even though $t\mapsto t^2$ is real analytic, the composition $F_{k,n-k+1}(t^2)$ is not real analytic at zero for odd $k$, since its leading term is $\text{constant}\times |t|^k$. Thus, to ensure real analyticity of the aggregate-score difference for all permitted values of $k$, we further restrict $\Omega_{g,h}$ so that the projected Hotelling statistics corresponding to $g$ and $h$ are strictly positive. Since the projected pooled covariance matrices are positive definite on $\Omega_{g,h}$, by using \eqref{eq:g_contrast_Projected_hotelling_T2}, we have
\[
T_{\boldsymbol{R}_i,\mathsf{b}}^2(\mathsf{W})>0\quad\Longleftrightarrow\quad\boldsymbol{R}_i^\top\mathsf{W}^\top a_\mathsf{b}
\neq0.
\]
Accordingly, define
\begin{equation}\label{eq:lem2_def_omega_plus}
\Omega_{g,h}^{+}
:=
\left\{\mathsf{W}\in\Omega_{g,h}:\boldsymbol{R}_i^\top \mathsf{W}^\top a_\mathsf{b}\neq0\text{ for }i=1,2,\ldots,m, \mathsf{b}\in\{g,h\}\right\}.   
\end{equation}
By Lemma~\ref{lem:lemma~2}(b) below, $\Omega_{g,h}^{+}$ is open and path-connected, and $\lambda_{Np}(\mathbb{R}^{N\times p}\setminus\Omega_{g,h}^{+})=0$. The path-connectedness of $\Omega_{g,h}^{+}$ ensures that it is a connected domain. This is important for our argument, since establishing that a real-analytic function is nonzero at a single point of a disconnected domain does not exclude the possibility that it is identically zero on another connected component.

Note that the entries of $S_\mathsf{b}(\mathsf{W})$ are polynomials in the entries of $\mathsf{W}$, and matrix inversion is real analytic wherever the matrix is nonsingular. Thus, $T_{\boldsymbol{R}_i,\mathsf{b}}^2(\mathsf{W})$ is real analytic on $\Omega_{g,h}$. Since these statistics are strictly positive on $\Omega_{g,h}^{+}$ and the $F$-distribution function is real analytic on $(0,\infty)$, the closure of real-analytic functions under composition implies that
\[
\mathsf{W}\mapsto F_{k,n-k+1} \left(\frac{n-k+1}{nk}T_{\boldsymbol{R}_i,\mathsf{b}}^2(\mathsf{W})\right)
\]
is real analytic on $\Omega_{g,h}^{+}$ for every $i=1,\ldots,m$ and $\mathsf{b}\in\{g,h\}$. Consequently, by \eqref{eq:def_D_gh}, the difference $\mathcal{D}_{g,h}(\mathsf{W})$ is real analytic on the connected open domain $\Omega_{g,h}^{+}$.

It remains to show that $\mathcal{D}_{g,h}$ is not identically zero on $\Omega_{g,h}^{+}$. For this purpose, we first construct a matrix $\mathsf{W}^{\dagger}\in\Omega_{g,h}$ for which the aggregate scores corresponding to $g$ and $h$ are different. We then use continuity and the full-measure property of $\Omega_{g,h}^{+}$ to establish the existence of a matrix in $\Omega_{g,h}^{+}$ at which the score difference is nonzero. Since $\operatorname{rank}(\boldsymbol R_i)=k$, the kernel of $\boldsymbol R_i^\top$ is a proper linear subspace of $\mathbb R^p$. Thus, $\lambda_p\left(\bigcup_{i=1}^{m}\ker(\boldsymbol R_i^\top)\right)=0$. By choosing $\boldsymbol r\in\mathbb R^p\setminus \bigcup_{i=1}^{m}\ker(\boldsymbol R_i^\top)$, we have $\boldsymbol R_i^\top\boldsymbol r\ne0$ for all $i=1,\ldots,m$. By Lemma~\ref{lem:lemma~3} below, there exists $\mathsf W^\dagger\in\Omega_{g,h}$ such that
\[
T_{\boldsymbol R_i,h}^{2}(\mathsf W^\dagger)=0,
\qquad T_{\boldsymbol R_i,g}^{2}(\mathsf W^\dagger)>0,\quad i=1,\ldots,m.
\]
Note that $\mathsf W^\dagger\notin\Omega_{g,h}^{+}$, since $\boldsymbol R_i^\top {\mathsf W^\dagger}^{\top}a_h=0$ for all $i$; see \eqref{eq:lem3_Wdagger_ah}. Nevertheless,
\[
\mathcal D_{g,h}(\mathsf W^\dagger)
=
-\frac1m\sum_{i=1}^{m} F_{k,n-k+1}\left(\frac{n-k+1}{nk} T_{\boldsymbol R_i,g}^{2}(\mathsf W^\dagger)\right)
<0.
\]
Since the projected Hotelling statistics are continuous on $\Omega_{g,h}$ and the $F$-distribution function is continuous on $[0,\infty)$, the score difference $\mathcal{D}_{g,h}$ is continuous on $\Omega_{g,h}$. Therefore, there exists a nonempty open neighborhood $\mathscr{U}\subseteq\Omega_{g,h}$ of $\mathsf{W}^{\dagger}$ such that
\begin{equation}
\label{eq:thm1_Dgh_Less0_Uset}
\mathcal D_{g,h}(\mathsf W)<0\qquad\text{for every }\mathsf W\in\mathscr U.
\end{equation}
The complement of $\Omega_{g,h}^{+}$ has Lebesgue measure zero and therefore cannot contain the nonempty open set $\mathscr U$. Hence, $\mathscr U\cap\Omega_{g,h}^{+}\ne\varnothing$. By \eqref{eq:thm1_Dgh_Less0_Uset}, $\mathcal D_{g,h}$ is not identically zero on $\Omega_{g,h}^{+}$. Note that a nontrivial real-analytic function on a connected open domain has a Lebesgue-null zero set (see Proposition~1 of \cite{mityagin2015zero}). Thus, we have
\begin{align}\label{eq:thm1_leb_Dgh_omegaplus}
\lambda_{Np}\left(\{\mathsf {W}\in\Omega_{g,h}^{+}:\mathcal{ D}_{g,h}(\mathsf{ W})=0\}\right)=0.
\end{align}
Note that, by using \eqref{eq:thm1_zeta_set_measure}, we have
\begin{align}
\zeta_{g,h}\subseteq&
\{\mathsf W\in\Omega_{g,h}^{+}:\mathcal D_{g,h}(\mathsf W)=0\}\cup(\Omega_{g,h}\setminus\Omega_{g,h}^{+}).
\end{align}
Further, by using  Lemma~\ref{lem:lemma~2}(b) below, $\lambda_{Np}(\Omega_{g,h}\setminus\Omega_{g,h}^{+})=0$. Thus, by using \eqref{eq:thm1_leb_Dgh_omegaplus}, we have 
\begin{align}\label{eq:thm1_completed_zeta_gh_measure}
\lambda_{Np}(\zeta_{g,h})=0
\end{align}
By \eqref{eq:thm1_completed_zeta_gh_measure} and Lemma~\ref{lem:lemma~2}(a) below, the set $\zeta_{g,h}\cup\Omega_{g,h}^{c}$ has Lebesgue measure zero. Since the conditional distribution of $\boldsymbol{W}$ given $\mathcal{R}$ is absolutely continuous almost surely, and the above argument holds for every fixed full-column-rank projection collection, \eqref{eq:equality_bar_theta_g_h_fixed} follows.

Finally, since $\mathcal{G}$ is finite, taking a finite union over all distinct allocation pairs establishes \eqref{eq:thm1_suffi_cond_result_ND}. This completes the proof.
\end{proof}
 
\begin{lemma}\label{lem:lemma1}
Let $g\ne h\in\mathcal G$, and let $a_g$ and $a_h$ be the corresponding allocation contrast vectors defined in \eqref{eq:sec_fast_def_contrast_allocation}. Define
\[
\mathcal C_{g,h}:=\left\{q\in\mathbb R^N:\mathbf 1_N^\top q=a_g^\top q=a_h^\top q=0\right\}.
\]
Then $\dim(\mathcal C_{g,h})=N-3$.
\end{lemma}
\begin{proof}
Suppose $a_g=ca_h$ for some $c\in\mathbb{R}$. Since $a_g^\top a_g=a_h^\top a_h=\frac{1}{\kappa}$, we have $c=\pm1$. If $c=1$, then $g=h$ which contradicts $g\ne h$. Now let $c=-1$. This reverses the signs of the coordinates of the allocation contrast vectors $a_g$ and $a_h$ and is possible only when $n_1=n_2$ and $h=g^c\notin\mathcal{G}$ (see \eqref{eq:allocation_space}). Thus, $a_g$ and $a_h$ are linearly independent. Further, both vectors are orthogonal to $\boldsymbol{1}_N$. Hence, $\boldsymbol{1}_N$, $a_g$ and $a_h$ are linearly independent, and by the rank-nullity theorem, $\dim(\mathcal{C}_{g,h})=N-3$.
\end{proof}

\begin{lemma}\label{lem:lemma~2}
Let $n_1,n_2\geq2$, $1\leq k<\min(n,p)$, and $1\leq m<\infty$. Let $\mathcal{R}=(\boldsymbol{R}_1,\ldots, \boldsymbol{R}_m)$ be a fixed collection of $p\times k$ matrices satisfying $\operatorname{rank}(\boldsymbol{R}_i)=k$ for $i=1,\ldots,m$, and let $g,h\in\mathcal{G}$ with $g\neq h$. Then the following statements hold.
\begin{enumerate}[(a)]
\item The set $\Omega_{g,h}$ defined in \eqref{eq:def_Omega} is open and path-connected, and its complement has Lebesgue measure zero.
\item For $k\ge2$, the set $\Omega_{g,h}^{+}$ defined in \eqref{eq:lem2_def_omega_plus} is open and path-connected, and its complement has Lebesgue measure zero.
\end{enumerate}
\end{lemma}
\begin{proof}
{\it Part (a):} Our objective is to represent the complement of $\Omega_{g,h}$ as a closed set that is a finite union of smooth embedded submanifolds of $\mathbb{R}^{N\times p}$, each having codimension at least two, so that the geometric result in Lemma~\ref{lem:avoid_geometry} below can be applied.  For this purpose, we first characterize the singularity of the projected pooled covariance matrices in terms of the ranks of appropriately defined rectangular matrices.

Let $\mathsf b\in\{g,h\}$. Since $a_\mathsf{b}^\top\boldsymbol{1}_N=0$ and $\kappa a_\mathsf{b}^\top a_\mathsf{b}=1$, the matrix $\kappa a_\mathsf{b}a_\mathsf{b}^\top$ is the orthogonal projector onto $\operatorname{span}(a_\mathsf{b})$, a one-dimensional subspace of $(\boldsymbol{1}_N)^\perp$. Hence, by \eqref{eq:S_g_contrast_allocation}, $\boldsymbol{H}_\mathsf{b}$ is the orthogonal projector onto $\operatorname{span}(\boldsymbol{1}_N,a_\mathsf{b})^\perp$, which has dimension $N-2=n$. This is the within-group residual space corresponding to allocation $\mathsf b$, since
\[
\operatorname{span}(\boldsymbol{1}_N,a_\mathsf b)^\perp
= \left\{v\in\mathbb{R}^N: \sum_{j\in \mathsf b}v_j=0,\; \sum_{j\in \mathsf b^c}v_j=0 \right\}.
\]
To express the projected pooled covariance matrix as a Gram matrix of an $n\times k$ matrix, let the rows of $L_{\mathsf b}\in\mathbb{R}^{n\times N}$ form an orthonormal basis of this residual space. Thus, we have
\begin{equation}\label{eq:lem2_H_b_decompose}
        L_\mathsf{b}^\top L_\mathsf{b}=\boldsymbol{H}_\mathsf{b}, \quad L_\mathsf{b}L_\mathsf{b}^\top=\boldsymbol{I}_n.
\end{equation}
By using  \eqref{eq:S_g_contrast_allocation} and \eqref{eq:lem2_H_b_decompose}, we have
\[
\boldsymbol{R}_i^\top S_\mathsf{b}(\mathsf{W}) \boldsymbol{R}_i
=
\frac{1}{n}(L_\mathsf{b}\mathsf{W}\boldsymbol{R}_i)^\top (L_\mathsf{b}\mathsf{W}\boldsymbol{R}_i),
\]
where $L_\mathsf{b}\mathsf{W}\boldsymbol{R}_i \in\mathbb{R}^{n\times k}$. Therefore, 
\begin{equation}\label{eq:lem2_iff_psd_projected_S}
   \text{For } i\in\{1,2,\ldots,m\}, \mathsf{b}\in\{g,h\}; \quad \boldsymbol{R}_i^\top S_\mathsf{b}(\mathsf{W})\boldsymbol{R}_i>0 \iff \text{rank}(L_\mathsf{b} \mathsf{W} \boldsymbol{R}_i)=k. 
\end{equation}
By \eqref{eq:lem2_iff_psd_projected_S}, failure of positive definiteness corresponds to rank deficiency of $L_\mathsf{b}\mathsf{W}\boldsymbol{R}_i$. Since the set of rank-deficient matrices may contain matrices of different ranks, we decompose it into fixed-rank strata, whose dimensions can be determined separately. For $i\in\{1,\ldots,m\}$ and $\mathsf b\in\{g,h\}$, define
\begin{equation}\label{eq:exclude_set_g}
    \mathscr{E}_{\mathsf{b},i}=\bigcup_{\ell=0}^{k-1}\mathscr{E}_{\mathsf{b},i,\ell},\quad \mathscr{E}_{\mathsf{b},i,\ell}:=\{\mathsf{W}\in\mathbb{R}^{N\times p}: \text{rank}(L_\mathsf{b} \mathsf{W} \boldsymbol{R}_i)=\ell\}.
\end{equation}
By using \eqref{eq:def_Omega}, we have
\begin{equation}\label{eq:lem2_Omega_RminusE}
 \Omega_{g,h}=\mathbb{R}^{N\times p}\setminus\mathscr{E} \quad\text{where } \mathscr{E}:=\bigcup_{\mathsf{b}\in\{g,h\}}\bigcup_{i=1}^{m}\bigcup_{\ell=0}^{k-1}\mathscr{E}_{\mathsf{b},i,\ell}.
\end{equation}
For each $\mathsf b$ and $i$, the set $\mathscr{E}_{\mathsf b,i}$ is closed, since rank deficiency is characterized by the simultaneous vanishing of all $k\times k$ minors of $L_\mathsf b\mathsf{W}\boldsymbol{R}_i$. Since $\mathscr{E}$ is a finite union of these closed sets, it is also closed.

Thus, to use Lemma~\ref{lem:avoid_geometry}, it remains to show that each fixed-rank stratum $\mathscr{E}_{\mathsf b,i,\ell}$ is a smooth embedded submanifold of $\mathbb{R}^{N\times p}$ with dimension at most $Np-2$.

Fix $i\in\{1,\ldots,m\}$ and $\mathsf b\in\{g,h\}$. To relate the fixed-rank strata in $\mathbb{R}^{N\times p}$ to the corresponding fixed-rank manifolds in $\mathbb{R}^{n\times k}$, consider the linear map
\[
\mathcal{L}_{\mathsf{b},i}: \mathbb{R}^{N\times p}\longrightarrow \mathbb{R}^{n\times k},
\qquad \mathcal{L}_{\mathsf{b},i}(\mathsf{W}) =L_\mathsf{b}\mathsf{W}\boldsymbol{R}_i.
\]
The domain and codomain of $\mathcal{L}_{\mathsf{b},i}$ have dimensions $Np$ and $nk$, respectively. Define the linear map
\[
\mathcal{T}_{\mathsf{b},i}: \mathbb{R}^{n\times k}\longrightarrow \mathbb{R}^{N\times p},
\qquad \mathcal{T}_{\mathsf{b},i}(A)
=
L_\mathsf{b}^\top A (\boldsymbol{R}_i^\top\boldsymbol{R}_i)^{-1} \boldsymbol{R}_i^\top.
\]
By \eqref{eq:lem2_H_b_decompose} and the full column rank of
$\boldsymbol{R}_i$, we have $\mathcal{L}_{\mathsf{b},i}(\mathcal{T}_{\mathsf{b},i}(A))=A$.
Thus, $\mathcal{T}_{\mathsf b,i}$ is a right inverse
of $\mathcal{L}_{\mathsf b,i}$, establishing that
$\mathcal{L}_{\mathsf b,i}$ is surjective.
Consequently, by the rank-nullity theorem,
\begin{equation}
\dim\ker(\mathcal L_{\mathsf b,i})=Np-nk.
\end{equation}
The kernel of $\mathcal{L}_{\mathsf b,i}$ consists of perturbations of the original data matrix that leave the projected within-group residual matrix $L_{\mathsf b}\mathsf{W}\boldsymbol{R}_i$ unchanged.

We now use the known geometric properties of fixed-rank matrices in the codomain $\mathbb{R}^{n\times k}$. For $\ell\in\{0,\ldots,k-1\}$, let
\[
\mathfrak{D}_{n,k,\ell}
=
\{A\in\mathbb{R}^{n\times k}:
\operatorname{rank}(A)=\ell\}.
\]
By \eqref{eq:exclude_set_g}, we have
\[
\mathscr{E}_{\mathsf b,i,\ell}
=
\mathcal{L}_{\mathsf b,i}^{-1} (\mathfrak{D}_{n,k,\ell}),
\]
where $\mathcal{L}_{\mathsf b,i}^{-1}$ denotes the preimage under $\mathcal{L}_{\mathsf b,i}$. For $\ell=0$, $\mathfrak{D}_{n,k,0}$ is the singleton containing the zero matrix. For $\ell\geq1$, the fixed-rank manifold formula (see Sec.~7.5, Eq.~(7.44) of \cite{boumal2020introduction}) shows that $\mathfrak{D}_{n,k,\ell}$ is a smooth embedded submanifold of $\mathbb{R}^{n\times k}$. Thus, for $\ell=0,\ldots,k-1$,
\[
\dim(\mathfrak{D}_{n,k,\ell})
=\ell(n+k-\ell).
\]

The right inverse $\mathcal{T}_{\mathsf b,i}$ provides a convenient decomposition of the original data space. Indeed, the linear map
\[
\Phi_{\mathsf b,i}(A,K)
=\mathcal{T}_{\mathsf b,i}(A)+K,
\]
where $A\in\mathbb{R}^{n\times k}$ and $K\in\ker(\mathcal{L}_{\mathsf b,i})$, is a bijection onto $\mathbb{R}^{N\times p}$ with inverse
\[
\Phi_{\mathsf b,i}^{-1}(\mathsf{W})
=
\left(
\mathcal{L}_{\mathsf b,i}(\mathsf{W}),
\mathsf{W}-\mathcal{T}_{\mathsf b,i}
(\mathcal{L}_{\mathsf b,i}(\mathsf{W}))
\right).
\]
Since both maps are linear, they are smooth. Under this diffeomorphism, the rank restriction applies only to the first component. Hence,
\begin{equation}
\mathscr E_{\mathsf b,i,\ell}
\cong
\mathfrak D_{n,k,\ell}
\times\ker(\mathcal L_{\mathsf b,i}).
\end{equation}
Since $\mathfrak{D}_{n,k,\ell}$ is a smooth embedded submanifold of $\mathbb{R}^{n\times k}$ and $\ker(\mathcal{L}_{\mathsf{b},i})$ is a linear subspace, their product is a smooth embedded submanifold of the product space. The above ambient diffeomorphism therefore implies that $\mathscr{E}_{\mathsf{b},i,\ell}$ is a smooth embedded submanifold of $\mathbb{R}^{N\times p}$ with
\begin{align}
\dim(\mathscr{E}_{\mathsf b,i,\ell})
&=\dim(\mathfrak{D}_{n,k,\ell})
+\dim\ker(\mathcal{L}_{\mathsf b,i})\nonumber\\
&=\ell(n+k-\ell)+Np-nk\ \ \ =Np-(n-\ell)(k-\ell)\nonumber \\
&\leq Np-(n-k+1)\leq Np-2.
\end{align}
The last two inequalities follow from $\ell\leq k-1$ and $k<n$. Thus, $\mathscr{E}$ is closed and is a finite union of smooth embedded submanifolds of codimension at least two. By Lemma~\ref{lem:avoid_geometry}, its complement $\Omega_{g,h}$ is open, path-connected, and has full Lebesgue measure. This completes the proof of part (a).

\medskip\noindent
\textit{Part (b):}
Having established the properties of $\Omega_{g,h}$ in part (a), we now examine the additional restrictions imposed in the definition of $\Omega_{g,h}^{+}$ in \eqref{eq:lem2_def_omega_plus}. These restrictions exclude matrices for which at least one projected allocation contrast vanishes.

Fix $i\in\{1,\ldots,m\}$ and $\mathsf b\in\{g,h\}$. To characterize the set of matrices with a zero projected allocation contrast, consider the linear map
\[
\Psi_{\mathsf b,i}:\mathbb{R}^{N\times p} \longrightarrow\mathbb{R}^k, \qquad
\Psi_{\mathsf b,i}(\mathsf{W}) =\boldsymbol{R}_i^\top\mathsf{W}^\top a_\mathsf{b}.
\]
The domain and codomain of $\Psi_{\mathsf b,i}$ have dimensions $Np$ and $k$, respectively. For any $u\in\mathbb{R}^k$, let $\mathsf{W}_u =\kappa a_\mathsf{b}\left[ \boldsymbol{R}_i (\boldsymbol{R}_i^\top\boldsymbol{R}_i)^{-1}u \right]^\top$. Since $\kappa a_\mathsf{b}^\top a_\mathsf{b}=1$, we have $\Psi_{\mathsf b,i}(\mathsf{W}_u)=u$. Thus, $\Psi_{\mathsf b,i}$ is surjective. Define the zero-contrast set
\begin{equation}
\mathcal{Z}_{\mathsf b,i}=
\{\mathsf{W}\in\mathbb{R}^{N\times p}: \Psi_{\mathsf b,i}(\mathsf{W})=0\}=\ker(\Psi_{\mathsf b,i}).
\end{equation}
By the rank-nullity theorem,  $\dim(\mathcal{Z}_{\mathsf b,i})=Np-k$. Hence, $\mathcal{Z}_{\mathsf b,i}$ is a closed linear subspace of $\mathbb{R}^{N\times p}$ of codimension $k$, and therefore is a smooth embedded submanifold. By \eqref{eq:lem2_def_omega_plus} and \eqref{eq:lem2_Omega_RminusE}, we have
\begin{equation}
\Omega_{g,h}^{+} =\mathbb{R}^{N\times p}\setminus\mathscr{E}^{+}, \qquad \mathscr{E}^{+}=\mathscr{E}\cup\bigcup_{\mathsf b\in\{g,h\}} \bigcup_{i=1}^{m}\mathcal{Z}_{\mathsf b,i}.
\end{equation}
By part (a), $\mathscr{E}$ is closed and is a finite union of smooth embedded submanifolds of codimension at least two. Further, each $\mathcal{Z}_{\mathsf b,i}$ is closed and, for $k\geq2$, has codimension at least two. Thus, $\mathscr{E}^{+}$ satisfies the assumptions of Lemma~\ref{lem:avoid_geometry}. It follows that $\Omega_{g,h}^{+}$ is open, path-connected, and has full Lebesgue measure. This completes the proof of part (b).
\end{proof}

\begin{lemma}\label{lem:lemma~3}
Under the assumptions of Lemma~\ref{lem:lemma~2} above, let $\boldsymbol{r}\in\mathbb{R}^p$ be such that $\boldsymbol{R}_i^\top \boldsymbol{r}\neq0$ for all $i=1,\ldots,m$. Then there exists a deterministic matrix $\mathsf{W}^{\dagger}\in\Omega_{g,h}$ such that
\begin{equation}\label{eq:lem3_result1}
{\mathsf{W}^\dagger}^\top a_h=0, \qquad {\mathsf{W}^\dagger}^\top a_g=\xi \boldsymbol{r} \ \quad\text{for some }   \xi>0.
\end{equation}
Further, $T_{\boldsymbol{R}_i,h}^2(\mathsf{W}^\dagger)=0$, $T_{\boldsymbol{R}_i,g}^2(\mathsf{W}^\dagger)>0$ for all $i=1,2,\ldots,m$, and  $\bar\theta_{m,g}^*(\mathsf{W}^\dagger)<\bar\theta_{m,h}^*(\mathsf{W}^\dagger)~=~1$.
\end{lemma}

\begin{proof}
By using Lemma~\ref{lem:lemma1} above, we have $\dim\mathcal{ C}_{g,h}=N-3(=n-1)$. Let $Q\in\mathbb R^{N\times(n-1)}$ have orthonormal columns spanning $\mathcal C_{g,h}$, i.e., 
\begin{align}
&Q^\top Q=\boldsymbol{I}_{n-1},
Q^\top\mathbf1_N=Q^\top a_g=Q^\top a_h=0.\label{eq:lem3_Q_property}
\end{align}
Since $k<n$, we have $n-1\ge k$. For each $i=1,\ldots,m$ and $A\in\mathbb R^{(n-1)\times p}$, let $M_i(A)$ denote the determinant of the first $k$ rows of $A\boldsymbol R_i$.  Note that $M_i(A)$ is a polynomial in the entries of $A$. Further, for each $i$, the polynomial $M_i(A)$ is not identically zero since choosing the first $k$ rows of $A$ to equal $\boldsymbol{R}_i^\top$ leads to $M_i(A)=\det(\boldsymbol{R}_i^\top \boldsymbol{R}_i)>0$. Therefore, we have $\lambda_{(n-1)p}(\{A\in\mathbb{R}^{(n-1)\times p}: M_i(A)=0\})=0$ (see Proposition~1 in \cite{mityagin2015zero}). Since $m$ is finite, the union of these zero sets has Lebesgue measure zero. Thus, we may choose $A_*\in\left(\bigcup_{i=1}^m \{A\in\mathbb{R}^{(n-1)\times p}: M_i(A)=0\}\right)^{c}$. Then we have 
\begin{equation}\label{eq:lem3_Astar_property}
\operatorname{rank}(A_*\boldsymbol{R}_i)=k
\quad\text{for every }i=1,2,\ldots,m.    
\end{equation}
We now construct $\mathsf{W}^{\dagger}$ as the sum of two matrices. The first matrix, $QA_*$, ensures the nonsingularity of the projected pooled covariance matrices for both allocations without contributing to their mean contrasts. The second matrix is chosen so that the mean contrast corresponding to $h$ is zero, while that corresponding to $g$ has a nonzero projection onto each of the prescribed projection subspaces. Specifically, let
\begin{equation}\label{eq:lem3_Wdagger_construct}
    \mathsf{W}^\dagger=QA_*+q\boldsymbol{r}^\top \text{ where } q=a_g-\frac{a_h^\top a_g}{a_h^\top a_h}a_h.
\end{equation}
The vector $q$ is the component of $a_g$ orthogonal to $a_h$. By Lemma~\ref{lem:lemma1}, $a_g$ and $a_h$ are linearly independent, and hence $q\neq0$. Further, since $q\in\operatorname{span}(a_g,a_h)$, we have $Q^\top q=0$. By using \eqref{eq:S_g_contrast_allocation}, \eqref{eq:lem3_Q_property} and \eqref{eq:lem3_Wdagger_construct}, for $\mathsf{b}\in\{g,h\}$, we have
\begin{align}\label{eq:lem3_S_Wconstruct}
nS_\mathsf{b}(\mathsf{ W}^\dagger)
&=
(QA_*+q\boldsymbol{r}^\top)^\top \boldsymbol{H}_\mathsf{b}(QA_*+q\boldsymbol{r}^\top)=A_*^\top A_*+(q^\top \boldsymbol{H}_{\mathsf{b}} q) \boldsymbol{r}\boldsymbol{r}^\top,
\end{align}
since $\boldsymbol{H}_\mathsf{b} Q=Q$, $Q^\top q=0$ and $Q^\top \boldsymbol{H}_\mathsf{b}q=0$ for $\mathsf{b}\in\{g,h\}$. Since $\boldsymbol{H}_{\mathsf b}$ is an orthogonal projector, $q^\top \boldsymbol{H}_{\mathsf b} q\geq0$. Further, by \eqref{eq:lem3_Astar_property}, $(A_*\boldsymbol{R}_i)^\top (A_*\boldsymbol{R}_i)$ is positive definite. Therefore, by using \eqref{eq:lem3_S_Wconstruct}, we have
\begin{align}\label{eq:lem3_projected_S_b}
n\boldsymbol{R}_i^\top S_\mathsf{b}(\mathsf W^\dagger)\boldsymbol{R}_i
&=
(A_*\boldsymbol{R}_i)^\top(A_*\boldsymbol{R}_i)+
(q^\top \boldsymbol{H}_\mathsf{b}q)(\boldsymbol{R}_i^\top \boldsymbol{r})(\boldsymbol{R}_i^\top \boldsymbol{r})^\top
>0.
\end{align}
Therefore, we have $\mathsf{W}^\dagger\in\Omega_{g,h}$. Now, by using \eqref{eq:lem3_Q_property} and \eqref{eq:lem3_Wdagger_construct}, we have
\begin{align}
    {\mathsf{W}^\dagger}^\top a_h&= A_*^\top Q^\top a_h+ \boldsymbol{r} \left[a_g^\top a_h -\frac{a_h^\top a_g}{a_h^\top a_h} a_h^\top a_h\right]=0\label{eq:lem3_Wdagger_ah}\\
    {\mathsf{W}^\dagger}^\top a_g&= A_*^\top Q^\top a_g+ \boldsymbol{r} \left[a_g^\top a_g -\frac{a_h^\top a_g}{a_h^\top a_h} a_h^\top a_g\right]=\|q\|_2^2 \boldsymbol{r}.\label{eq:lem3_Wdagger_ag}
\end{align}
Since $q\neq0$, taking $\xi=\|q\|_2^2>0$ establishes \eqref{eq:lem3_result1}.

By using \eqref{eq:g_contrast_Projected_hotelling_T2}, \eqref{eq:lem3_projected_S_b}, \eqref{eq:lem3_Wdagger_ah}, and \eqref{eq:lem3_Wdagger_ag}, we have  $T_{\boldsymbol{R}_i,h}^2(\mathsf W^\dagger)=0$ and $T_{\boldsymbol{R}_i,g}^2(\mathsf W^\dagger)>0$ for $i=1,2,\ldots,m$. Further, by using \eqref{eq:g_contrast_raptt_stats},  $\bar{\theta}_{m,h}^*(\mathsf{ W}^\dagger)=1$ and $\bar{\theta}_{m,g}^*(\mathsf{ W}^\dagger)<1$. This completes the proof.
\end{proof}

\begin{lemma}\label{lem:avoid_geometry}
Let \(\mathscr{ E}\subseteq\mathbb{ R}^D\) be a closed set admitting the representation
\begin{equation}\label{eq:def_lemma3_state}
\mathscr{ E}=\bigcup_{j=1}^{J}\mathscr{ M}_j,  \end{equation}
where $J<\infty$ and each $\mathscr{M}_j$ is a smooth embedded submanifold of $\mathbb{R}^D$. Suppose that $\dim(\mathscr{M}_j)\leq D-2$ for every $j=1,\ldots,J$. Then $\mathbb{R}^D\setminus\mathscr{E}$ is open, has full Lebesgue measure, and is path-connected.
\end{lemma}
\begin{proof}
Since $\mathscr{E}$ is closed, $\mathbb{R}^D\setminus\mathscr{E}$ is open. Further, since each $\mathscr{M}_j$ is a smooth embedded submanifold of $\mathbb{R}^D$ with $\dim(\mathscr{M}_j)\leq D-2$, by Corollary~6.12 of \cite{lee2013smooth}, we have $\lambda_D(\mathscr{M}_j)=0$ for every $j=1,\ldots,J$, where $\lambda_D$ denotes Lebesgue measure on $\mathbb{R}^D$. Therefore, by \eqref{eq:def_lemma3_state}, $\lambda_D(\mathscr{E})=0$.

Let $A,B\in\mathbb{ R}^D\setminus\mathscr{ E}$. We will find a $C$ such that the two line segments $[A,C]:=\{(1-t)A+tC: t\in[0,1]\}$ and $[C,B]:=\{(1-t)C+tB: t\in[0,1]\}$ do not intersect $\mathscr{ E}$. To choose such an intermediate point $C$, we first identify the set of points for which a line segment starting from $A$ may intersect one of the submanifolds $\mathscr{M}_j$. For a fixed $A\notin\mathscr{E}$, consider the smooth map
\begin{equation}
\Gamma_{A,j}:
\mathscr{ M}_j\times\mathbb R\longrightarrow\mathbb R^D,
\qquad
\Gamma_{A,j}(V,t)=A+t(V-A) \quad\text{for } j=1,2,\ldots,J.  
\end{equation}
By the dimension assumption and Corollary~6.11 of \cite{lee2013smooth}, we have
\begin{equation}\label{eq:lemma3_map_domain_measure}
    \dim(\mathscr{M}_j\times \mathbb{R})\le D-2+1<D\implies \lambda_D(\Gamma_{A,j}(\mathscr{M}_j\times \mathbb{R}))=0 \quad\text{for } j=1,2,\ldots,J. 
\end{equation}
Let $\mathscr{ K}_A :=\bigcup_{j=1}^{J} \Gamma_{A,j}(\mathscr{ M}_j\times\mathbb R)$. Then by using \eqref{eq:lemma3_map_domain_measure}, $\lambda_D(\mathscr{ K}_A)=0$. By using a similar line of argument, construct $\mathscr{ K}_B$ with $\lambda_D(\mathscr{ K}_B)=0$. Since $\lambda_D(\mathscr{K}_A\cup \mathscr{K}_B)=0$, its complement in $\mathbb{R}^D$ is nonempty. Choose $C\notin \mathscr{K}_A\cup \mathscr{K}_B$.

Suppose the segment $[A,C]$ intersects $\mathscr{ E}$. Then there exists $V\in\mathscr{ E}$ and $s\in[0,1]$ such that $V=A+s(C-A)$. Since $A\notin\mathscr{ E}$, we have \(s>0\). Thus, we have $C=A+\frac1s(V-A)$. Since $V$ belongs to some $\mathscr M_j$ for $j\in\{1,2,\ldots,J\}$, then $C\in \mathscr{ K}_A$ which contradicts the choice that $C\notin \mathscr{ K}_A$. Therefore $[A,C]\cap\mathscr{E}=\varnothing$. By using a similar line of argument, we have $[B,C]\cap\mathscr{ E}=\varnothing$. Thus, the polygonal path from $A$ to $C$ and then from $C$ to $B$ lies entirely in $\mathbb R^D\setminus\mathscr{E}$. This completes the proof.
\end{proof}

\subsection{Proof of Theorem~\ref{thm:exactness of test}}\label{Appendix:A3}
\noindent\textbf{Overview of proof.}
The null distribution of the RAPTT aggregate may depend on $\Sigma$. P-RAPTT uses the rank of the observed aggregate among the $B+1$ scores in \eqref{eq:PRAPTT_Stats}. These scores share the same data and projections and need not be independent. We use the conditional Monte Carlo interpretation of random permutation tests discussed in Section~3.3 of \cite{hemerik2018exact} (see their Theorem~2 and Proposition~2). Here we give a direct argument for sampling without replacement from the effective allocation space in~\eqref{eq:allocation_space}.

In an auxiliary experiment, we draw $J$ uniformly from $\mathcal G$ and treat it as the observed allocation. Under $H_0$, exchangeability of the pooled observations ensures that the resulting $p$-value and $\vartheta_B$ have the same conditional distribution given $\mathcal R$ (see \eqref{eq:thm2_law_equality_for_any_g_0}--\eqref{eq:thm2_distribution_equiv_vartheta_random_g}). In the auxiliary experiment, conditional on the data, the projections and the unordered set of selected allocations, each of the $B+1$ allocations is equally likely to be $J$ (see \eqref{eq:thm2_dist_rand_g_given_WAR}). Counting the allocations that lead to rejection gives the bound in \eqref{eq:thm2_conditional_dist_vartheta}, even in the presence of ties. For $k\geq 2$, Theorem~\ref{thm:ND} rules out ties, yielding the discrete uniform distribution of the rank in \eqref{eq:thm2_vartheta_dist_givenR}.

\begin{proof}
We first establish Theorem~\ref{thm:exactness of test}(i), i.e.,
\[
P_{H_0}(\vartheta_B\leq\alpha\mid\mathcal{R}) \leq\frac{\lfloor\alpha(B+1)\rfloor}{B+1} \leq\alpha \quad\text{almost surely}.
\]
By Lemma~\ref{lem:lemma~2}(a) in Appendix~\ref{Appendix:A2} and the finiteness of $\mathcal{G}$, all the projected statistics and aggregate scores are simultaneously well defined almost surely. 

To establish the above bound, we first examine the conditional distribution of the Monte Carlo permutation $p$-value when an arbitrary $g\in\mathcal{G}$ is treated as the observed allocation. For a fixed $g\in\mathcal{G}$, let $\mathcal{B}_g$ be a SRSWOR sample of size $B$ from $\mathcal{G}\setminus\{g\}$, drawn independently of $(\boldsymbol{W},\mathcal{R})$. Define the corresponding Monte Carlo permutation $p$-value as
\begin{align}\label{eq:PRAPTT_Stats_arbit_g0version}
\vartheta_B^{(g)}
=
\frac{ 1+\displaystyle\sum_{h\in\mathcal B_g} I\{\bar\theta_{m,h}^*(\boldsymbol{W})\le\bar\theta_{m,g}^*(\boldsymbol{W})\}}{B+1}.
\end{align}
In particular, for $g=g_0$ and $\mathcal{B}_{g_0}=\{g_1,\ldots,g_B\}$, we have $\vartheta_B^{(g_0)}=\vartheta_B$, where $\vartheta_B$ is defined in \eqref{eq:PRAPTT_Stats}. We now show that, under $H_0$, the conditional distribution of $\vartheta_B^{(g)}$ given $\mathcal{R}$ does not depend on the choice of $g\in\mathcal{G}$.

For a fixed $g\in\mathcal{G}$, let $\pi$ be a permutation of $\{1,\ldots,N\}$ satisfying $\pi(g_0)=g$. When $n_1=n_2$, we additionally require $\pi(1)=1$. Such a permutation exists since both $g_0$ and $g$ contain observation~1 in the balanced case. By the definition of $\mathcal{G}$ in \eqref{eq:allocation_space}, $\pi$ induces a bijection of $\mathcal{G}$ onto itself. Therefore,
\[
\pi(\mathcal{B}_{g_0}) := \{\pi(h):h\in\mathcal{B}_{g_0}\}
\]
is a SRSWOR sample of size $B$ from $\mathcal{G}\setminus\{g\}$. Let $\boldsymbol{W}_{\pi}$ denote the matrix obtained by moving the $j$th row of $\boldsymbol{W}$ to position $\pi(j)$, for $j=1,\ldots,N$. Under $H_0$, the rows of $\boldsymbol{W}$ are iid and hence exchangeable. Since $\mathcal{R}$ is independent of $\boldsymbol{W}$, we have
\begin{align}\label{eq:thm2_invariance data perm}
\boldsymbol{W}_\pi\mid\mathcal R
\mathrel{\mathop{=}\limits^{\mathcal{L}}_{\text{under }H_0}}
\boldsymbol{W}\mid\mathcal R.
\end{align}
Here $\overset{\mathcal L}{=}$ denotes
equality in distribution. Allocation $\pi(h)$ applied to $\boldsymbol W_\pi$ gives exactly the same two samples as allocation $h$ applied to $\boldsymbol W$, up to the order of observations within each group. Since we use the same projection collection for every allocation, we have
\begin{align}\label{eq:thm2_equality_raptt_under_permuation}
\bar\theta_{m,\pi(h)}^*(\boldsymbol{ W}_\pi)
=
\bar\theta_{m,h}^*(\boldsymbol W), \quad\text{for } h\in\mathcal{G}.    
\end{align}
Since $\mathcal{B}_{g_0}$ is independent of $(\boldsymbol{W},\mathcal{R})$ and $\pi$ is fixed, the transformed reference sample $\pi(\mathcal{B}_{g_0})$ is independent of $(\boldsymbol{W}_{\pi},\mathcal{R})$ and has the same distribution as $\mathcal{B}_g$. Together with \eqref{eq:thm2_invariance data perm}, this gives
\[
(\boldsymbol{W}_{\pi}, \pi(\mathcal{B}_{g_0}))\mid\mathcal{R} \overset{\mathcal{L}}{=} (\boldsymbol{W},\mathcal{B}_g)\mid\mathcal{R} \quad\text{under }H_0.
\]
Further, by \eqref{eq:thm2_equality_raptt_under_permuation}, relabelling both the observations and the allocations by $\pi$ leaves the corresponding aggregate scores unchanged. Thus, by using \eqref{eq:PRAPTT_Stats} and \eqref{eq:PRAPTT_Stats_arbit_g0version}, we have
\begin{align}\label{eq:thm2_law_equality_for_any_g_0}
\vartheta_B^{(g)}\mid\mathcal{ R} \mathrel{\mathop{=}\limits^{\mathcal{L}}_{\text{under }H_0}} \vartheta_B^{(g_0)}\mid\mathcal{ R}\equiv\vartheta_B\mid\mathcal R, \qquad g\in\mathcal{ G}.
\end{align}

In the test of Section~\ref{sec:PRAPTT}, $g_0$ is fixed. To study the rank of its score, we introduce the following auxiliary experiment. Draw $J$ uniformly from $\mathcal G$, independently of $(\boldsymbol W,\mathcal R)$. Given $J=g$, draw the $B$ reference allocations in $\mathcal B_J$ by SRSWOR from $\mathcal G\setminus\{g\}$, independently of $(\boldsymbol W,\mathcal R)$, and compute $\vartheta_B^{(J)}$ as in \eqref{eq:PRAPTT_Stats_arbit_g0version}. Conditioning on $J$ and using \eqref{eq:thm2_law_equality_for_any_g_0}, we obtain, for every $t\in\mathbb R$,
\begin{align}
&P_{H_0}\left(\vartheta_B^{(J)}\le t\mid\mathcal R\right)
=
\frac1G\sum_{g\in\mathcal G} P_{H_0}(\vartheta_B^{(g)}\le t\mid\mathcal R)=P_{H_0}(\vartheta_B\le t\mid\mathcal R)\nonumber\\ \implies& \vartheta_B^{(J)}\mid\mathcal{ R} \mathrel{\mathop{=}\limits^{\mathcal{L}}_{\text{under }H_0}}\vartheta_B\mid\mathcal R, \qquad J\sim\operatorname{Uniform}(\mathcal G). \label{eq:thm2_distribution_equiv_vartheta_random_g}
\end{align}
Equation~\eqref{eq:thm2_distribution_equiv_vartheta_random_g} conditions only on $\mathcal R$. In the auxiliary experiment, we now condition also on $\boldsymbol W$ and the unordered set $\mathcal A_B=\{J\}\cup\mathcal B_J$. This fixes the $B+1$ aggregate scores while leaving the choice of the observed allocation random. To determine the conditional distribution of $J$ given $(\boldsymbol W,\mathcal R,\mathcal A_B)$, we first derive the joint distribution of $(J,\mathcal A_B)$ conditional on $(\boldsymbol W,\mathcal R)$.

Fix $A\subseteq\mathcal G$ with $|A|=B+1$ and let $g\in A$. By independence, conditional on $(\boldsymbol W,\mathcal R)$, the probability of selecting $J=g$ is $1/G$. Given $J=g$, exactly one of the $\binom{G-1}{B}$ equally likely reference sets, namely $A\setminus\{g\}$, yields $\mathcal A_B=A$. Thus,
\begin{equation}\label{eq:thm2_joint_dist_g_Ballocation_set}
 P(J=g,\mathcal A_B=A\mid\boldsymbol W,\mathcal R)  =\frac{1}{G}\binom{G-1}{B}^{-1}.
\end{equation}
Since \eqref{eq:thm2_joint_dist_g_Ballocation_set} holds for every $g\in A$, summing over the $B+1$ elements of $A$ gives
\begin{align}\label{eq_thm2_dist_A_B_givenWR}
P(\mathcal{ A}_B=A\mid \boldsymbol{W},\mathcal{ R})
&= \frac{B+1}{G}\binom{G-1}{B}^{-1}=\binom{G}{B+1}^{-1}.
\end{align}
Therefore, by using \eqref{eq:thm2_joint_dist_g_Ballocation_set} and \eqref{eq_thm2_dist_A_B_givenWR}, we have
\begin{align}
P(J=g\mid \mathcal{ A}_B=A,\boldsymbol{W},\mathcal{ R})
&=
\frac1{B+1},\mbox{ for } g\in A.\label{eq:thm2_dist_rand_g_given_WAR}
\end{align}
Equivalently, we may first draw $B+1$ allocations by SRSWOR from $\mathcal G$ and then choose one of them uniformly to serve as the observed allocation. For $g\in A$, define the upper rank of its aggregate score by
\begin{equation}
\rho_A^+(g) =\sum_{h\in A} I\left\{ \bar{\theta}_{m,h}^*(\boldsymbol{W}) \leq \bar{\theta}_{m,g}^*(\boldsymbol{W})\right\}.
\end{equation}
Arrange the $B+1$ scores in nondecreasing order. If a block of tied scores occupies positions $u,\ldots,v$, each score in the block has upper rank $v$. Thus the upper rank of the score at position $j$ is at least $j$, so that
\begin{equation}\label{eq:thm2_rho+count}
\#\left\{ g\in A: \rho_A^+(g)\leq\lfloor\alpha(B+1)\rfloor \right\} \leq\lfloor\alpha(B+1)\rfloor.
\end{equation}
In particular, if $u\leq\lfloor\alpha(B+1)\rfloor<v$, none of the allocations in this block leads to rejection. This explains how ties can make the test conservative. The initial $1$ in \eqref{eq:PRAPTT_Stats_arbit_g0version} counts the observed allocation itself, so that
\begin{equation}\label{eq:thm_equiv_vartheta_rplus}
(B+1)\vartheta_B^{(J)}=\rho_{\mathcal{A}_B}^+(J).
\end{equation}
Since $J$ is conditionally uniform among the elements of $\mathcal{A}_B=A$, by using \eqref{eq:thm2_dist_rand_g_given_WAR}, \eqref{eq:thm2_rho+count} and \eqref{eq:thm_equiv_vartheta_rplus}, we have
\begin{equation}\label{eq:thm2_conditional_dist_vartheta}
P_{H_0}\left(\vartheta_B^{(J)}\leq\alpha \mid\boldsymbol{W},\mathcal{R},\mathcal{A}_B=A\right)=\frac{ \#\{g\in A:\rho_A^+(g)\leq\lfloor\alpha(B+1)\rfloor\}}{B+1}\leq\frac{\lfloor\alpha(B+1)\rfloor}{B+1}.
\end{equation}
Taking conditional expectations in \eqref{eq:thm2_conditional_dist_vartheta} given $\mathcal{R}$ and using the distributional equivalence in \eqref{eq:thm2_distribution_equiv_vartheta_random_g}, we obtain
\[
P_{H_0}(\vartheta_B\leq\alpha\mid\mathcal{R}) \leq\frac{\lfloor\alpha(B+1)\rfloor}{B+1} \leq\alpha\quad\text{almost surely}.
\]
This completes the proof of Theorem~\ref{thm:exactness of test}(i).

We now establish Theorem~\ref{thm:exactness of test}(ii). For $k\geq2$, Theorem~\ref{thm:ND} implies that the aggregate scores corresponding to all distinct effective allocations are almost surely different. Hence, the upper ranks coincide with the ordinary ranks and, for every $A\subseteq\mathcal{G}$ with $|A|=B+1$, we have
\[
\{\rho_A^+(g):g\in A\} =\{1,\ldots,B+1\} \quad\text{almost surely}.
\]
In particular, each rank in $\{1,\ldots,B+1\}$ is attained by exactly one allocation in $\mathcal{A}_B$. Since $J$ is conditionally uniform among the elements of $\mathcal{A}_B$, by using
\eqref{eq:thm2_dist_rand_g_given_WAR} and \eqref{eq:thm_equiv_vartheta_rplus}, we have
\begin{align}\label{eq:thm2_vartheta_dist_given_WAR}
P_{H_0}\!\left((B+1)\vartheta_B^{(J)}=r \mid \boldsymbol{W},\mathcal R,\mathcal A_B\right)
=
\frac1{B+1}, \text{ for } r=1,2,\ldots,B+1 \text{ almost surely}.
\end{align}
Taking conditional expectations in \eqref{eq:thm2_vartheta_dist_given_WAR} given $\mathcal{R}$ and using \eqref{eq:thm2_distribution_equiv_vartheta_random_g}, we obtain
\begin{equation}\label{eq:thm2_vartheta_dist_givenR}
P_{H_0}\left(
(B+1)\vartheta_B=r\mid\mathcal{R}
\right)
=\frac{1}{B+1},
\qquad r=1,\ldots,B+1,
\end{equation}
almost surely. Therefore, by using \eqref{eq:thm2_vartheta_dist_givenR}, we have
\begin{align}
P_{H_0}\label{eq:thm2_vartheta_le_alpha_prob}(\vartheta_B\le\alpha\mid\mathcal R)
&=
P_{H_0}\!\left(
(B+1)\vartheta_B\le\lfloor\alpha(B+1)\rfloor
\mid\mathcal R
\right)=
\frac{\lfloor\alpha(B+1)\rfloor}{B+1}.
\end{align}
Further, by taking expectations over $\mathcal{R}$ in \eqref{eq:thm2_vartheta_le_alpha_prob}, we have
\begin{align}
P_{H_0}(\vartheta_B\le\alpha)
=
\frac{\lfloor\alpha(B+1)\rfloor}{B+1}.
\end{align}
For $k\geq2$, any conservatism is therefore due solely to the discreteness of the permutation rank and vanishes whenever $\alpha(B+1)$ is an integer. This completes the proof.
\end{proof}

\subsection{Proof of Theorem~\ref{thm3}}\label{Appendix:A4}
\noindent\textbf{Overview of proof.}
P-RAPTT rejects $H_0$ when sufficiently few reference allocations yield aggregate scores no greater than the observed aggregate score. By using Markov's inequality, we first show that, to establish consistency, it suffices to prove that the probability of a randomly selected reference allocation yielding an aggregate score no greater than the observed aggregate score tends to zero (see \eqref{eq:thm3_vartheta_uppertail_bound}-- \eqref{eq:thm3_def_pn}).

Under $H_1^*$, we use the projected signal condition \eqref{eq:thm3_alternate_cond} and the conditional noncentral $F$ distribution of the scaled projected Hotelling statistic to establish that the observed aggregate score converges to zero in probability (see \eqref{eq:thm3_conv_theta_mg0_H1}). For a randomly selected reference allocation, Lemma~\ref{lem:lemma5} below establishes the asymptotic uniformity of an individual projected $p$-value. Since $m$ is fixed and the projected $p$-values are nonnegative, this allows us to control the probability that the corresponding aggregate score is close to zero (see \eqref{eq:thm3_bdd_theta_mJ_H1}). Combining these two results in \eqref{eq:thm3_final_bdd_pn} establishes consistency.

\begin{proof}
To establish \eqref{eq:thm3_result}, it suffices to show that 
\[
P_{H_1^*}(\vartheta_{B_n}>\alpha)\longrightarrow 0.
\]
By \eqref{eq:PRAPTT_Stats}, P-RAPTT fails to reject $H_0$ if and only if at least $\lfloor\alpha(B_n+1)\rfloor$ reference allocations yield aggregate scores no greater than the observed aggregate score. Thus,
\begin{align}\label{eq:thm3_vartheta_equiv_set}
\{\vartheta_{B_n}>\alpha\}=\left\{\sum_{b=1}^{B_n} I\{\bar\theta_{m,g_b}^{*}\le\bar\theta_{m,g_0}^{*}\}\ge \lfloor\alpha(B_n+1)\rfloor\right\}.    
\end{align}
Since $\lfloor\alpha(B_n+1)\rfloor\geq1$ by assumption, applying Markov's inequality to the number of such reference allocations in \eqref{eq:thm3_vartheta_equiv_set} gives
\begin{align}\label{eq:thm3_vartheta_Markov_ineq}
P_{H_1^*}(\vartheta_{B_n}>\alpha)
\le
\frac{\sum_{b=1}^{B_n} E_{H_1^*} [I\{\bar\theta_{m,g_b}^{*}\le\bar\theta_{m,g_0}^{*}\}]}{\lfloor\alpha(B_n+1)\rfloor}.
\end{align}
Recall that $(g_1,\ldots,g_{B_n})$ is an SRSWOR sample from $\mathcal{G}\setminus\{g_0\}$, drawn independently of $(\boldsymbol{W},\mathcal{R})$. Although the reference allocations are dependent, each $g_b$ is marginally uniform on $\mathcal{G}\setminus\{g_0\}$. Consequently, all the summands in the numerator of \eqref{eq:thm3_vartheta_Markov_ineq} are equal to
\[
P_{H_1^*}\left( \bar{\theta}_{m,g_1}^{*} \leq \bar{\theta}_{m,g_0}^{*}\right).
\]
Further, since $\lfloor x\rfloor\geq x/2$ for $x\geq1$, we have
\[
\frac{B_n}{\lfloor\alpha(B_n+1)\rfloor} \leq\frac{2B_n}{\alpha(B_n+1)} \leq\frac{2}{\alpha}.
\]
Therefore, by using \eqref{eq:thm3_vartheta_Markov_ineq}, we obtain
\begin{align}
\label{eq:thm3_vartheta_uppertail_bound}
P_{H_1^*}(\vartheta_{B_n}>\alpha) \leq \frac{2}{\alpha} P_{H_1^*}\left( \bar{\theta}_{m,g_1}^{*} \leq\bar{\theta}_{m,g_0}^{*} \right).
\end{align}
Thus, irrespective of whether $B_n$ is fixed or increases with $n$, it follows from \eqref{eq:thm3_vartheta_uppertail_bound} that, to establish \eqref{eq:thm3_result}, it suffices to show that
\begin{align}
\label{eq:thm3_def_pn}
p_n:= P_{H_1^*}\left( \bar{\theta}_{m,g_1}^{*} \leq\bar{\theta}_{m,g_0}^{*} \right)\longrightarrow0.
\end{align}
To establish \eqref{eq:thm3_def_pn}, observe that, for any $\varepsilon>0$, the event $\{\bar{\theta}_{m,g_1}^{*} \leq\bar{\theta}_{m,g_0}^{*}\}$ can occur only if either $\bar{\theta}_{m,g_0}^{*}>\varepsilon$ or $\bar{\theta}_{m,g_1}^{*}\leq\varepsilon$. We examine these two probabilities separately.

\medskip
\noindent\textit{Behaviour of the observed aggregate score.} Fix $\varepsilon\in(0,1)$. If the average of the $m$ projected $p$-values exceeds $\varepsilon$, then at least one of them exceeds $\varepsilon$. Therefore, by using \eqref{eq:g_allocate_raptt_stats}, the union bound and the identical marginal distributions of the projected $p$-values, we have
\begin{align}
P_{H_1^*}\!\left(\bar\theta_{m,g_0}^{*}>\varepsilon\right)
&\le
\sum_{i=1}^{m}
P_{H_1^*}\!\left[
1-F_{k,n-k+1}
\left(\frac{n-k+1}{nk}T_{\boldsymbol{R}_i,g_0}^{2}\right)
>\varepsilon
\right]\nonumber\\
&=m
P_{H_1^*}\!\left(
\frac{n-k+1}{nk}T_{\boldsymbol{R}_1,g_0}^{2}
<q_{n,\varepsilon}
\right)
\label{eq:thm3_PH1_theta_mg0_bound}
\end{align}
where $q_{n,\varepsilon}:= F_{k,n-k+1}^{-1}(1-\varepsilon)$. Since $k/n\to c\in(0,1)$, both $k$ and $n-k+1$ grow proportionally to $n$. Therefore, the central $F$ distribution with degrees of freedom $(k,n-k+1)$ has mean $1+O(n^{-1})$ and variance $O(n^{-1})$. Thus, by Chebyshev's inequality, there exists a constant $C_\varepsilon>0$ such that, for all sufficiently large $n$,
\begin{align}
\label{eq:thm3_central_F_quant_bdd}
q_{n,\varepsilon} \leq 1+\frac{C_\varepsilon}{\sqrt{n}}.
\end{align}
The projected signal varies with $\boldsymbol{R}_1$. We therefore restrict attention to projections for which the lower bound on the conditional mean shift in \eqref{eq:thm3_under_H1_mean} exceeds $2C_\varepsilon/\sqrt n$. By \eqref{eq:thm3_central_F_quant_bdd}, this ensures that the separation between the conditional mean and the critical value is at least half of this lower bound. Accordingly, define
\begin{align}
\label{eq:thm3_relation_Ceps_Delta}
\mathscr{E}_{n,\varepsilon}:=\left\{\frac{\sqrt n\,\kappa\Delta_{\boldsymbol{R}_1}}{k}>2C_\varepsilon\right\},\qquad P_{\boldsymbol{R}_1}(\mathscr{E}_{n,\varepsilon})\longrightarrow1,
\end{align}
where the convergence follows from \eqref{eq:thm3_alternate_cond}. Note that $\mathscr{E}_{n,\varepsilon}$ depends only on $\boldsymbol{R}_1$. Decomposing the probability on the right-hand side of \eqref{eq:thm3_PH1_theta_mg0_bound} according to $\mathscr{E}_{n,\varepsilon}$ and its complement, we obtain, for all sufficiently large $n$,
\begin{align}
P_{H_1^*}\!\left(\bar\theta_{m,g_0}^{*}>\varepsilon\right)
\le& m P_{H_1^*}\!\left(
\frac{n-k+1}{nk}T_{\boldsymbol{R}_1,g_0}^{2}
<q_{n,\varepsilon}\mid \mathscr{E}_{n,\varepsilon}
\right)+ m P_{\boldsymbol{R}_1}(\mathscr{E}_{n,\varepsilon}^c)\label{eq:thm3_bdd_theta_mg0_bdd_decompose}
\end{align}
Since $m$ is fixed, the second term on the right-hand side of \eqref{eq:thm3_bdd_theta_mg0_bdd_decompose} tends to zero by \eqref{eq:thm3_relation_Ceps_Delta}. It therefore remains to show that the conditional probability in the first term tends to zero. For this purpose, we compare the separation between the conditional mean of the scaled projected Hotelling statistic and the critical value with its conditional standard deviation.

Under $H_1^*$, conditional on $\boldsymbol{R}_1$, the projected samples are independent Gaussian samples with common covariance matrix $\boldsymbol{R}_1^\top\Sigma\boldsymbol{R}_1$ and mean difference $\boldsymbol{R}_1^\top(\mu_1-\mu_2)$. Consequently, $\frac{n-k+1}{nk}T_{\boldsymbol{R}_1,g_0}^2$ has a noncentral $F$ distribution with degrees of freedom $(k,n-k+1)$ and noncentrality parameter $\kappa\Delta_{\boldsymbol{R}_1}$. For all sufficiently large $n$, $n-k>3$, and hence
\begin{align}
 E_{H_1^*}\!\left(
\frac{n-k+1}{nk}T_{\boldsymbol{R}_1,g_0}^{2}\,\middle|\,\boldsymbol{R}_1
\right)
&=
\frac{(n-k+1)(k+\kappa\Delta_{\boldsymbol{R}_1})}{k(n-k-1)}\ge 1+\frac{\kappa\Delta_{\boldsymbol{R}_1}}{k}\label{eq:thm3_under_H1_mean}\\
\operatorname{Var}_{H_1^*}\!\left(
\frac{n-k+1}{nk}T_{\boldsymbol{R}_1,g_0}^{2}\,\middle|\,\boldsymbol{R}_1
\right)
&=
\frac{
2(n-k+1)^2\left[(k+\kappa\Delta_{\boldsymbol{R}_1})^2+(n-k-1)(k+2\kappa\Delta_{\boldsymbol{R}_1})\right]
}{
k^2(n-k-1)^2(n-k-3)
}.\label{eq:thm3_var_noncentral_F}
\end{align}
We now quantify the separation between the conditional mean and the critical value. By using \eqref{eq:thm3_central_F_quant_bdd}, \eqref{eq:thm3_relation_Ceps_Delta} and \eqref{eq:thm3_under_H1_mean}, on the event $\mathscr{E}_{n,\varepsilon}$, we have
\begin{align}
 E_{H_1^*}\!\left(
\frac{n-k+1}{nk}T_{\boldsymbol{R}_1,g_0}^{2}\,\middle|\,\boldsymbol{R}_1
\right)-q_{n,\varepsilon}
&\ge
\frac{\kappa\Delta_{\boldsymbol{R}_1}}{k}
-\frac{C_\varepsilon}{\sqrt n}>\frac{\kappa\Delta_{\boldsymbol{R}_1}}{2k}>0.\label{eq:thm3_relation_mean_quantile_H1}
\end{align}
For brevity, in the following argument, let
\[
Z_n:=\frac{n-k+1}{nk} T_{\boldsymbol{R}_1,g_0}^{2}, \qquad t_n:=\frac{\kappa\Delta_{\boldsymbol{R}_1}}{2k}.
\]
On $\mathscr{E}_{n,\varepsilon}$, $Z_n<q_{n,\varepsilon}$ implies a deviation of $Z_n$ from its conditional mean by more than $t_n$. It follows from \eqref{eq:thm3_relation_mean_quantile_H1} that
\begin{equation}\label{eq:thm3_subset_arg}
\{Z_n<q_{n,\varepsilon}\}\cap \mathscr E_{n,\varepsilon}
\subseteq
\left\{\left|Z_n-\mathbb{E}_{H_1^*} (Z_n\mid\boldsymbol{R}_1)\right|>t_n \right\}\cap \mathscr E_{n,\varepsilon}.
\end{equation}
Since $\mathscr{E}_{n,\varepsilon}$ is determined by $\boldsymbol{R}_1$, we first apply Chebyshev's inequality conditional on $\boldsymbol{R}_1$ and then average the resulting bound over the projections in $\mathscr{E}_{n,\varepsilon}$. By \eqref{eq:thm3_subset_arg}, we obtain 
\begin{align}
P_{H_1^*}
(Z_n<q_{n,\varepsilon}
\mid\mathscr{E}_{n,\varepsilon})
&=
E_{\boldsymbol{R}_1}\left[
P_{H_1^*}
(Z_n<q_{n,\varepsilon}
\mid\boldsymbol{R}_1)
\middle|\mathscr{E}_{n,\varepsilon}
\right]\nonumber\\
&\leq
E_{\boldsymbol{R}_1}\left[
\frac{
\operatorname{Var}_{H_1^*}
(Z_n\mid\boldsymbol{R}_1)}
{t_n^2}
\middle|\mathscr{E}_{n,\varepsilon}
\right].
\label{eq:thm3_bound_first_decompose}
\end{align}
On the event $\mathscr{E}_{n,\varepsilon}$, $t_n>0$. Therefore, substituting the conditional variance in \eqref{eq:thm3_var_noncentral_F} and simplifying, we obtain
\begin{align}
\frac{
\operatorname{Var}_{H_1^*}\!\left(
Z_n\,\middle|\,\boldsymbol{R}_1
\right)
}{
t_n^2
}
&=
\frac{8(n-k+1)^2}{(n-k-1)^2(n-k-3)}
\left[
1+\frac{2(n-1)}{\kappa\Delta_{\boldsymbol{R}_1}}
+\frac{k(n-1)}{\kappa^2\Delta_{\boldsymbol{R}_1}^2}
\right]\nonumber\\
&\le
C\left(
\frac1n+\frac1{\kappa\Delta_{\boldsymbol{R}_1}}+\frac{k}{\kappa^2\Delta_{\boldsymbol{R}_1}^2}
\right),\label{eq:thm3_var_H1_bound}
\end{align}
where $C$ is a deterministic constant independent of $n$ and $\boldsymbol{R}_1$ for all sufficiently large $n$, since $(n-k+1)/n\to1-c>0$. Combining \eqref{eq:thm3_bound_first_decompose} and \eqref{eq:thm3_var_H1_bound}, we obtain
\begin{align}\label{eq:thm3_bound_first_decompose_final}
P_{H_1^*}\!\left(
Z_n<q_{n,\varepsilon}
\,\middle|\,\mathscr{E}_{n,\varepsilon}
\right)
\le
E_{\boldsymbol{R}_1}\left[C\left(
\frac1n+\frac1{\kappa\Delta_{\boldsymbol{R}_1}}+\frac{k}{\kappa^2\Delta_{\boldsymbol{R}_1}^2}
\right)\middle |\mathscr{E}_{n,\varepsilon} \right].
\end{align}
We next show that the conditional expectation on the right-hand side of \eqref{eq:thm3_bound_first_decompose_final} tends to zero. We first establish uniform boundedness of the integrand on $\mathscr{E}_{n,\varepsilon}$. By the definition of this event and since $k/n\to c\in(0,1)$, we have
\begin{align}
\label{eq:thm3_uniform_conditional_bdd}
\frac{1}{\kappa\Delta_{\boldsymbol{R}_1}} &\leq \frac{\sqrt n}{2C_\varepsilon k}=O(n^{-1/2}),
\qquad
\frac{k}{\kappa^2\Delta_{\boldsymbol{R}_1}^2} \leq \frac{n}{4C_\varepsilon^2k}=O(1).
\end{align}
While \eqref{eq:thm3_uniform_conditional_bdd} ensures uniform boundedness, convergence to zero of the second quantity follows from the projected signal condition \eqref{eq:thm3_alternate_cond}. Indeed, since $k/n\to c\in(0,1)$, we have
\begin{align}
\label{eq:thm3_H1cond_implication_}
\frac{\kappa\Delta_{\boldsymbol{R}_1}}{\sqrt{k}} =\frac{\sqrt n\,\kappa \Delta_{\boldsymbol{R}_1}}{k} \sqrt{\frac{k}{n}}\xrightarrow{P_{\boldsymbol{R}_1}}\infty.
\end{align}
Therefore,
\[
\frac{1}{\kappa\Delta_{\boldsymbol{R}_1}} \xrightarrow{P_{\boldsymbol{R}_1}}0,
\qquad
\frac{k}{\kappa^2\Delta_{\boldsymbol{R}_1}^2}\xrightarrow{P_{\boldsymbol{R}_1}}0.
\]
Let $D_n$ denote the integrand on the right-hand side of \eqref{eq:thm3_bound_first_decompose_final} on $\mathscr{E}_{n,\varepsilon}$ and set $D_n=0$ on its complement. It follows from \eqref{eq:thm3_uniform_conditional_bdd} and \eqref{eq:thm3_H1cond_implication_} that, for all sufficiently large $n$,
\[
0\leq D_n\leq M_\varepsilon,
\qquad
D_n\xrightarrow{P_{\boldsymbol{R}_1}}0,
\]
where $M_\varepsilon$ is a finite deterministic constant. For any $\eta>0$, we have
\[
E_{\boldsymbol{R}_1}(D_n)
\leq
\eta+
M_\varepsilon
P_{\boldsymbol{R}_1}(D_n>\eta).
\]
Since $D_n\xrightarrow{P_{\boldsymbol{R}_1}}0$, taking the limit superior as $n\to\infty$ and subsequently letting $\eta\downarrow0$ gives $E_{\boldsymbol{R}_1}(D_n)\to0$. Further, since $D_n=0$ outside $\mathscr{E}_{n,\varepsilon}$, we have
\[
E_{\boldsymbol{R}_1}
(D_n\mid\mathscr{E}_{n,\varepsilon})
=
\frac{E_{\boldsymbol{R}_1}(D_n)}
{P_{\boldsymbol{R}_1}
(\mathscr{E}_{n,\varepsilon})}.
\]
By \eqref{eq:thm3_relation_Ceps_Delta}, the denominator tends to one. Therefore,
\begin{align}\label{eq:thm3_lim_conditional_expection}
E_{\boldsymbol{R}_1}\left[C\left(
\frac1n+\frac1{\kappa\Delta_{\boldsymbol{R}_1}}+\frac{k}{\kappa^2\Delta_{\boldsymbol{R}_1}^2}
\right)\middle |\mathscr{E}_{n,\varepsilon} \right]\to 0.
\end{align}
Thus, both terms on the right-hand side of \eqref{eq:thm3_bdd_theta_mg0_bdd_decompose} tend to zero by \eqref{eq:thm3_relation_Ceps_Delta}, \eqref{eq:thm3_bound_first_decompose_final} and \eqref{eq:thm3_lim_conditional_expection}. Since $\varepsilon\in(0,1)$ was arbitrary and $m$ is fixed, we conclude that 
\begin{align}\label{eq:thm3_conv_theta_mg0_H1}
\bar{\theta}_{m,g_0}^*\xrightarrow[]{P_{H_1^*}} 0.
\end{align}

\medskip
\noindent\textit{Behaviour of the reference aggregate score.} We now examine the probability that the aggregate score corresponding to a randomly selected reference allocation is close to zero. Since the projected $p$-values are nonnegative,
\[
\bar{\theta}_{m,g_1}^{*}\leq\varepsilon \quad\Longrightarrow\quad \theta_{i,g_1}^{*}\leq m\varepsilon \quad\text{for each }i=1,\ldots,m.
\]
It therefore suffices to consider the marginal distribution of a single projected $p$-value. For each fixed $0<\varepsilon<1/m$, Lemma~\ref{lem:lemma5} below gives
\begin{align}
\label{eq:thm3_bdd_theta_mJ_H1}
P_{H_1^*} (\bar{\theta}_{m,g_1}^{*}\leq\varepsilon) &\leq P_{H_1^*} (\theta_{1,g_1}^{*}\leq m\varepsilon) =m\varepsilon+o(1).
\end{align}
Observe that the above argument does not require independence among the projected $p$-values or knowledge of the limiting distribution of their aggregate.

\medskip
\noindent\textit{Establishing consistency.}
Returning to \eqref{eq:thm3_def_pn} and combining \eqref{eq:thm3_conv_theta_mg0_H1} and \eqref{eq:thm3_bdd_theta_mJ_H1}, we obtain
\begin{align}
\label{eq:thm3_final_bdd_pn}
p_n
&\leq P_{H_1^*} (\bar{\theta}_{m,g_0}^{*}>\varepsilon)
+ P_{H_1^*} (\bar{\theta}_{m,g_1}^{*}\leq\varepsilon),
\nonumber\\ 
\limsup_{n\to\infty}p_n
&\leq m\varepsilon.
\end{align}
Since $m$ is fixed and the above inequality holds for every $\varepsilon\in(0,1/m)$, letting $\varepsilon\downarrow0$ gives $p_n\to0$. It now follows from \eqref{eq:thm3_vartheta_uppertail_bound} that
\[
P_{H_1^*}(\vartheta_{B_n}>\alpha) \longrightarrow0,
\]
which establishes \eqref{eq:thm3_result} and completes the proof.
\end{proof}

\begin{proof}[Proof of Corollary~\ref{corr1}]
By \eqref{eq:PRAPTT_Stats}, the excess of $\vartheta_{B_n}$ over $1/(B_n+1)$ is the number of reference scores no greater than the observed score, divided by $B_n+1$. Each reference allocation has the same marginal distribution as $g_1$. Hence, with $p_n$ as in \eqref{eq:thm3_def_pn}, linearity of expectation gives
\begin{align}
\mathbb E_{H_1^*}\!\left[
\vartheta_{B_n}-\frac1{B_n+1}
\right]
&=
\frac1{B_n+1}
\sum_{b=1}^{B_n}
P_{H_1^*}\!\left(
\bar\theta_{m,g_b}^{*}
\le
\bar\theta_{m,g_0}^{*}
\right)=
\frac{B_n}{B_n+1}p_n
\longrightarrow0.
\end{align}
The convergence follows from $p_n\to0$, established in the proof of Theorem~\ref{thm3}. Since the excess is nonnegative, its expectation equals its $L^1$ norm. Thus,
\begin{align}
\vartheta_{B_n}-\frac1{B_n+1}
\xrightarrow{L^1}0 \implies \vartheta_{B_n}-\frac1{B_n+1}
\xrightarrow{P_{H_1^*}}0.
\end{align}
For $B_n=B$ fixed, $\vartheta_B$ therefore converges in probability to $1/(B+1)$. If $B_n\to\infty$, then $1/(B_n+1)\to0$ and $\vartheta_{B_n}$ converges in probability to zero.
\end{proof}

\begin{lemma}\label{lem:lemma5}
Suppose the assumptions of Theorem~\ref{thm3} hold. Let $g_1$ denote the first reference allocation, which is uniformly distributed on $\mathcal{G}\setminus\{g_0\}$ and independent of $(\boldsymbol{W},\mathcal{R})$. Define
\begin{align}
\theta_{1,g_1}^{*}(\boldsymbol{W})
=
1-F_{k,n-k+1}
\left(
\frac{n-k+1}{nk}T_{\boldsymbol{R}_1,g_1}^{2}(\boldsymbol{W})
\right),
\end{align}
where $T^2_{\boldsymbol{R}_1,g_1} (\boldsymbol{W})$ is given by \eqref{eq:sec_fast_g_contrast_Projected_hotelling_T2} with $i=1$ and $g=g_1$. Then, under $H_1^*$,
\begin{align}
\label{eq:lem5_result}
\theta_{1,g_1}^{*}(\boldsymbol{W})
\xrightarrow{\mathcal{L}}
\operatorname{Uniform}(0,1).
\end{align}
\end{lemma}
\begin{proof}
The convergence in \eqref{eq:lem5_result} averages over the random reference allocation. It need not hold for every fixed sequence of reallocations, since some reallocations may retain a substantial part of the original population mean separation. Under $H_1^*$, a reference allocation may place observations from both populations in the same group. To isolate the effect of the population mean difference on the reference $p$-value, we compare two calculations using the same allocation $g_1$ and projection $\boldsymbol{R}_1$. In the second calculation, we subtract from each observation the mean of its population of origin.

Let $\boldsymbol{E}=\boldsymbol{W} -E_{H_1^*}(\boldsymbol{W})$. Then the rows of $\boldsymbol{E}$ are iid $\mathcal{N}_p(\boldsymbol{0},\Sigma)$. Since $(\boldsymbol{R}_1,g_1)$ is independent of $\boldsymbol{E}$, conditional on $(\boldsymbol{R}_1,g_1)$, the two groups of projected rows of $\boldsymbol{E}$ form independent samples from the same $\mathcal{N}_k(\boldsymbol{0}, \boldsymbol{R}_1^\top\Sigma\boldsymbol{R}_1)$ distribution. The null distribution of the two-sample Hotelling statistic therefore gives
\begin{align}\label{eq:lem5_theta_J_E_dist}
    \theta_{1,g_1}^*(\boldsymbol{E})\mid (\boldsymbol{R}_1, g_1) \sim \operatorname{Uniform}(0,1).
\end{align}
The conditional distribution in \eqref{eq:lem5_theta_J_E_dist} is the same for every admissible projection and reference allocation. Therefore, the unconditional distribution of $\theta_{1,g_1}^{*}(\boldsymbol{E})$ is also uniform on $(0,1)$. To establish \eqref{eq:lem5_result}, it therefore suffices to show that
\begin{align}\label{eq:lem5_suffi_proof_statement}
E_{H_1^*}
\left|
\theta_{1,g_1}^{*}(\boldsymbol{W})-\theta_{1,g_1}^{*}(\boldsymbol{E})
\right|
\longrightarrow0.
\end{align}
Recall from Section~\ref{sec:fast} that, for a projection matrix $\boldsymbol{R}_i$ and an allocation $g$, the projected Hotelling statistic in \eqref{eq:sec_fast_g_contrast_Projected_hotelling_T2} can be expressed as
\[
T_{\boldsymbol{R}_i,g}^{2} =\frac{n\omega_{i,g}}{1-\omega_{i,g}}, \qquad \omega_{i,g} =\kappa v_{i,g}^{\top}C_i^{-1}v_{i,g} =\kappa\|Q_i^\top a_g\|_2^2,
\]
where $0\leq\omega_{i,g}<1$ (see \eqref{eq:sec_fast_def_omega}, \eqref{eq:sec_fast_fast_projected_T2_Rg} and \eqref{eq:w_terms_Q}). Thus, for fixed $n$ and $k$, the projected $p$-value is a decreasing function of $\omega_{i,g}$.

To establish \eqref{eq:lem5_suffi_proof_statement}, we first show that averaging over the reference allocation bounds the mean absolute change in $\omega_{1,g_1}$ by $O(n^{-1})$ (see \eqref{eq:lem5_final_bdd_Expe_w1j_diff}). We then use the beta density associated with the central $F$ distribution to obtain an $O(n^{-1/2})$ bound on the corresponding mean absolute change in the projected $p$-value (see \eqref{eq:lem5_L1_conv_theta_1J_WE}).

\medskip
\noindent\textit{Effect of the population mean difference.} For $\boldsymbol{D}\in \{\boldsymbol{W},\boldsymbol{E}\}$, the QR representation in \eqref{eq:sec_fast_QR_HNWR}-- \eqref{eq:w_terms_Q} gives
\begin{align}
\theta_{1,g_1}^{*}(\boldsymbol{D})
=
1-F_{k,n-k+1}\!\left(
\frac{n-k+1}{k}
\frac{\omega_{1,g_1}(\boldsymbol{D})}
     {1-\omega_{1,g_1}(\boldsymbol{D})}
\right),
\end{align}
where 
\begin{align}\label{eq:lem5_w1J}
\omega_{1,g_1}(\boldsymbol{D})
&=\kappa\left\|Q_1(\boldsymbol{D})^\top a_{g_1}\right\|_2^2; 
\ \boldsymbol{H}_N\boldsymbol{D}\boldsymbol{R}_1=Q_1(\boldsymbol{D})K_1(\boldsymbol{D}) \text{ and } Q_1(\boldsymbol{D})^\top Q_1(\boldsymbol{D})
=\boldsymbol{I}_k.
\end{align}
As in Section~\ref{sec:fast}, $K_1(\boldsymbol{D})$ is upper triangular and nonsingular almost surely. Let $\mathcal{U}_{\boldsymbol{D}}$ denote the column space of $\boldsymbol{H}_N\boldsymbol{D} \boldsymbol{R}_1$, and let
\[
\Pi_{\boldsymbol{D}} :=Q_1(\boldsymbol{D}) Q_1(\boldsymbol{D})^\top
\]
denote the orthogonal projector onto this space. By \eqref{eq:lem5_w1J}, $\omega_{1,g_1}(\boldsymbol{D})$ is the squared length of the projection of the unit contrast $\sqrt{\kappa}\, a_{g_1}$ onto $\mathcal{U}_{\boldsymbol{D}}$. Hence,
\begin{align}
\label{eq:lem5_diff_w1J_WE}
\omega_{1,g_1}(\boldsymbol{W})-\omega_{1,g_1}(\boldsymbol{E})
=
\kappa a_{g_1}^\top(\Pi_{\boldsymbol{W}}-\Pi_{\boldsymbol{E}})a_{g_1}.
\end{align}
Two allocation contrasts play different roles here. The reference contrast $a_{g_1}$ appears in \eqref{eq:lem5_diff_w1J_WE}, whereas the original contrast $a_{g_0}$ determines how the population means enter the centered data. Indeed, subtracting the weighted mean $(n_1\mu_1+n_2\mu_2)/N$ from $\mu_1$ and $\mu_2$ gives $(n_2/N)(\mu_1-\mu_2)$ and $-(n_1/N)(\mu_1-\mu_2)$, respectively. Thus, by using
\eqref{eq:sec_fast_def_contrast_allocation},
\begin{align}\label{eq:lem5_HNW_HNE_relation}
\boldsymbol{H}_N\boldsymbol{W}\boldsymbol{R}_1
=
\boldsymbol{H}_N\boldsymbol{E}\boldsymbol{R}_1
+
\kappa a_{g_0}(\mu_1-\mu_2)^\top \boldsymbol{R}_1.
\end{align}
The second term on the right-hand side of \eqref{eq:lem5_HNW_HNE_relation} is an outer product and hence has rank at most one, regardless of the magnitude of the population mean difference. We show that the intersection of the column spaces of $\boldsymbol{H}_N\boldsymbol{W}\boldsymbol{R}_1$ and $\boldsymbol{H}_N\boldsymbol{E}\boldsymbol{R}_1$, denoted by $\mathcal{U}_{\boldsymbol{W}}$ and $\mathcal{U}_{\boldsymbol{E}}$, respectively, has dimension at least $k-1$. This, in turn, implies that the difference of the corresponding orthogonal projectors has rank at most two, thereby restricting the number of directions contributing to the quadratic form in \eqref{eq:lem5_diff_w1J_WE} to at most two.

Consider the directions in $\mathbb{R}^k$ along which the projected population means agree. They form the subspace
\[
\mathcal{V}:=
\{v\in\mathbb{R}^k:
(\mu_1-\mu_2)^\top
\boldsymbol{R}_1v=0\}.
\]
This single linear constraint gives $\dim(\mathcal{V})\geq k-1$. For every $v\in\mathcal{V}$, \eqref{eq:lem5_HNW_HNE_relation} yields
\[
\boldsymbol{H}_N\boldsymbol{W}
\boldsymbol{R}_1v
=
\boldsymbol{H}_N\boldsymbol{E}
\boldsymbol{R}_1v.
\]
Since $\boldsymbol{H}_N\boldsymbol{E} \boldsymbol{R}_1$ has full column rank almost surely, its restriction to $\mathcal{V}$ is injective. The image of $\mathcal{V}$ therefore has dimension at least $k-1$ and lies in both column spaces. Hence,
\begin{align}
\label{eq:lem5_intersect_dim}
\dim\left(
\mathcal{U}_{\boldsymbol{W}}
\cap
\mathcal{U}_{\boldsymbol{E}}
\right)\geq k-1.
\end{align} 
Since both column spaces have dimension $k$, we have
\begin{align}
\label{eq:lem5_union_dim}
\dim(\mathcal{U}_{\boldsymbol{W}}
+\mathcal{U}_{\boldsymbol{E}})
=
2k-
\dim(\mathcal{U}_{\boldsymbol{W}}
\cap\mathcal{U}_{\boldsymbol{E}})
\leq k+1.
\end{align}
Both orthogonal projectors act as the identity on the intersection of the two column spaces and vanish on the orthogonal complement of their sum (see Chapter~6 of \cite{axler1997linear}). These two mutually orthogonal subspaces lie in the kernel of $\Pi_{\boldsymbol{W}}-\Pi_{\boldsymbol{E}}$ and, by \eqref{eq:lem5_intersect_dim} and \eqref{eq:lem5_union_dim}, have combined dimension at least $(k-1)+N-(k+1)=N-2$. It follows that
\begin{align}
\label{eq:lem5_rank_diff_Q1EW}
\operatorname{rank}
(\Pi_{\boldsymbol{W}}-\Pi_{\boldsymbol{E}})
\leq2.
\end{align}
To bound the contribution of each remaining direction, observe that, for every unit vector $v\in\mathbb{R}^N$,
\begin{align}
\label{eq:lem5_EIgen_value_bdd}
v^\top
(\Pi_{\boldsymbol{W}}-\Pi_{\boldsymbol{E}})v
=
\|Q_1(\boldsymbol{W})^\top v\|_2^2
-
\|Q_1(\boldsymbol{E})^\top v\|_2^2
\in[-1,1].
\end{align}
Thus, all eigenvalues of the symmetric matrix $\Pi_{\boldsymbol{W}}-\Pi_{\boldsymbol{E}}$ lie in $[-1,1]$. Further, since both column spaces are contained in $(\boldsymbol{1}_N)^\perp$ by centering, every eigenvector corresponding to a nonzero eigenvalue is orthogonal to $\boldsymbol{1}_N$. Therefore, by the spectral decomposition and \eqref{eq:lem5_rank_diff_Q1EW}, we have
\begin{align}
\label{eq:lem5_diff_spectral}
\Pi_{\boldsymbol{W}}-\Pi_{\boldsymbol{E}}
=
\sum_{\ell=1}^{d} \gamma_\ell v_\ell v_\ell^\top, \qquad 0\leq d\leq2,
\end{align}
where $d$ is the number of nonzero eigenvalues, the corresponding eigenvectors $v_\ell$ are orthonormal and satisfy 
\begin{align}\label{eq:lem5_diff_egen_valu_vector}
|\gamma_\ell|\le1,
\qquad
v_\ell^\top\mathbf1_N=0,
\qquad
\|v_\ell\|_2=1\quad \text{for }\ell=1,\ldots,d.
\end{align}
Substituting \eqref{eq:lem5_diff_spectral} in \eqref{eq:lem5_diff_w1J_WE} and using \eqref{eq:lem5_diff_egen_valu_vector}, we obtain
\begin{align}
\label{eq:lem5_w_WE_quard_bdd}
&\left|\omega_{1,g_1}(\boldsymbol{W})
-\omega_{1,g_1}(\boldsymbol{E})\right|
=
\kappa\left|
\sum_{\ell=1}^{d}
\gamma_\ell(a_{g_1}^\top v_\ell)^2
\right|
\leq
\kappa\sum_{\ell=1}^{d}
(a_{g_1}^\top v_\ell)^2.
\end{align}

\medskip
\noindent\textit{Averaging over the reference allocation.} Given $(\boldsymbol{E},\boldsymbol{R}_1)$, both projectors are fixed, since $\boldsymbol{W}=\boldsymbol{E} +E_{H_1^*}(\boldsymbol{W})$. Thus, the directions $v_\ell$ in \eqref{eq:lem5_w_WE_quard_bdd} are fixed, while $g_1$ remains uniformly distributed on $\mathcal{G}\setminus\{g_0\}$. We therefore need the mean squared component of the random contrast along each of these directions. Writing $E_{g_1}$ for expectation over the reference allocation, we have
\begin{align}\label{eq:lem5_EaJaJ_equal}
\kappa\,E_{g_1}(a_{g_1}a_{g_1}^\top)
&=
\frac{\kappa}{G-1}
\left(
\sum_{g\in\mathcal G}a_ga_g^\top
-
a_{g_0}a_{g_0}^\top
\right)
\end{align}
To evaluate the sum, first average over all allocations of size $n_1$. In the balanced case, $a_{g^c}=-a_g$, so retaining one member of each complementary pair leaves the average of $a_ga_g^\top$ unchanged. The average over $\mathcal{G}$ is therefore invariant under every permutation of the observation indices. Its diagonal entries are all equal, as are its off-diagonal entries. Since $\kappa a_g^\top a_g=1$ and $a_g^\top\boldsymbol{1}_N=0$, the average of $\kappa a_ga_g^\top$ has trace one and zero row sums. Its diagonal and off-diagonal entries are consequently $1/N$ and $-1/\{N(N-1)\}$, respectively. Thus,
\begin{align}\label{eq:lem5_sum_agagtop}
\frac{\kappa}{G}\sum_{g\in\mathcal G}a_ga_g^\top
=
\frac{\boldsymbol{H}_N}{N-1}.
\end{align}
Removing the contribution of the observed allocation $g_0$ from the sum in \eqref{eq:lem5_sum_agagtop} and using \eqref{eq:lem5_EaJaJ_equal} yields
\begin{align}\label{eq:lem5_EaJaJ_bdd}
\kappa\,E_{g_1}(a_{g_1}a_{g_1}^\top)
&=
\frac{G}{(G-1)(N-1)}\boldsymbol{H}_N
-
\frac{\kappa}{G-1}a_{g_0}a_{g_0}^\top
\end{align} 
The matrix subtracted on the right-hand side of \eqref{eq:lem5_EaJaJ_bdd} is positive semidefinite. Hence, omitting this term gives an upper bound on each expected squared component. Since $\boldsymbol{H}_Nv_\ell=v_\ell$, $d\leq2$ and $N-1=n+1$, it follows from \eqref{eq:lem5_w_WE_quard_bdd} and \eqref{eq:lem5_EaJaJ_bdd} that
\begin{align}
\label{eq:lem5_bdd_Expe_w1_WE_overJ}
E_{H_1^*}\!\left[
\left|\omega_{1,g_1}(\boldsymbol{W})
-\omega_{1,g_1}(\boldsymbol{E})\right|
\middle|\boldsymbol{E},\boldsymbol{R}_1
\right]
&\leq
\sum_{\ell=1}^{d}
v_\ell^\top
\left[\kappa E_{g_1}
(a_{g_1}a_{g_1}^\top)\right]v_\ell
\nonumber\\
&\quad\leq
\frac{dG}{(G-1)(N-1)}
\leq
\frac{2G}{(G-1)(n+1)}.
\end{align}
Taking expectations over $(\boldsymbol{E},\boldsymbol{R}_1)$ and using $G/(G-1)\leq2$, we obtain
\begin{align}
\label{eq:lem5_final_bdd_Expe_w1j_diff}
E_{H_1^*}\left|
\omega_{1,g_1}(\boldsymbol{W})
-\omega_{1,g_1}(\boldsymbol{E})
\right|
\leq
\frac{2G}{(G-1)(n+1)}
=O(n^{-1}).
\end{align}
An important feature of \eqref{eq:lem5_final_bdd_Expe_w1j_diff} is that the upper bound does not depend on the magnitude of the population mean difference. Thus, even when the two populations are well separated, the mean absolute change in the quadratic form corresponding to a randomly selected reference allocation remains of order $O(n^{-1})$.

\medskip
\noindent\textit{From the quadratic forms to the projected $p$-values.} The transformation from the quadratic form $\omega_{1,g_1}$ to the projected $p$-value depends on both $n$ and $k$. We therefore need to control how much this transformation can magnify the difference in \eqref{eq:lem5_final_bdd_Expe_w1j_diff}.

If $X$ has the central $F$ distribution with degrees of freedom $(k,n-k+1)$, then
\[
\frac{kX}{kX+n-k+1}
\sim
\operatorname{Beta}
\left(\frac{k}{2},\frac{n-k+1}{2}\right).
\]
Therefore, the projected $p$-value
can be expressed as
\begin{align}
\theta_{1,g_1}^{*}(\boldsymbol{D})
=
\int_{\omega_{1,g_1}(\boldsymbol{D})}^1\beta_{n,k}(u)\,du, \quad \boldsymbol{D}\in\{\boldsymbol{W},\boldsymbol{E}\}.
\end{align}
where 
\begin{align}
\beta_{n,k}(u)
=
\frac{
\Gamma\!\left(\frac{n+1}{2}\right)
}{
\Gamma\!\left(\frac{k}{2}\right)
\Gamma\!\left(\frac{n-k+1}{2}\right)
}
u^{k/2-1}
(1-u)^{(n-k+1)/2-1},
\qquad 0<u<1.
\end{align}
For all sufficiently large $n$, both parameters of the beta distribution exceed one. Let $L_{n,k}:=\sup_{0<u<1}\beta_{n,k}(u)$. Integrating the beta density over the interval between $\omega_{1,g_1}(\boldsymbol{W})$ and $\omega_{1,g_1}(\boldsymbol{E})$ gives
\begin{align}\label{eq:lem5_theta_WE_diff_bdd}
\left|
\theta_{1,g_1}^{*}(\boldsymbol{W})-\theta_{1,g_1}^{*}(\boldsymbol{E})
\right|
\le
L_{n,k}
\left|
\omega_{1,g_1}(\boldsymbol{W})-\omega_{1,g_1}(\boldsymbol{E})
\right|.
\end{align}
To bound $L_{n,k}$, let $\mathtt a=k/2-1$ and $\mathtt b=(n-k+1)/2-1$. The beta density attains its maximum at $u=\frac{\mathtt a}{\mathtt a+\mathtt b}=\frac{k-2}{n-3}$. Evaluating the density at this point gives
\[
L_{n,k}
=(\mathtt a+\mathtt b+1)
\frac{\Gamma(\mathtt a+\mathtt b+1)}
{\Gamma(\mathtt a+1)\Gamma(\mathtt b+1)}
\frac{\mathtt a^\mathtt a \mathtt b^\mathtt b}{(\mathtt a+\mathtt b)^{\mathtt a+\mathtt b}}.
\]
Since $k/n\to c\in(0,1)$, both $\mathtt a$ and $\mathtt b$ tend to infinity. By Stirling's formula, the product of the two fractions is asymptotic to $\sqrt{(\mathtt a+\mathtt b)/(2\pi \mathtt a\mathtt b)}$. Therefore,
\begin{align}\label{eq:lem5_Ln_bdd}
L_{n,k}
=
[1+o(1)]
\sqrt{
\frac{(n+1)^3}
{4\pi k(n-k+1)}
}\implies \frac{L_{n,k}}{\sqrt n}
\longrightarrow
\frac{1}{\sqrt{4\pi c(1-c)}}.
\end{align}
Thus, the maximum of the beta density is of order $\sqrt n$. Combining this with the $O(n^{-1})$ bound in \eqref{eq:lem5_final_bdd_Expe_w1j_diff} and using \eqref{eq:lem5_theta_WE_diff_bdd}, we obtain
\begin{align}\label{eq:lem5_L1_conv_theta_1J_WE}
E_{H_1^*}\!\left[
\left|
\theta_{1,g_1}^{*}(W)-\theta_{1,g_1}^{*}(E)
\right|
\right]
&\le
L_{n,k}
\frac{2G}{(G-1)(n+1)}=
O(n^{-1/2})
\longrightarrow0.
\end{align}
By \eqref{eq:lem5_L1_conv_theta_1J_WE}, the difference between the two projected $p$-values converges to zero in $L^1$ and hence in probability. Since $\theta_{1,g_1}^{*}(\boldsymbol{E})$ is uniformly distributed on $(0,1)$ for every $n$, Slutsky's theorem gives \eqref{eq:lem5_result}.

Observe that the projected-signal condition \eqref{eq:thm3_alternate_cond} is not required for this comparison of the reference $p$-values. Its role in the proof of Theorem~\ref{thm3} is to ensure that the aggregate score corresponding to the observed allocation converges to zero.
\end{proof}

\clearpage
\section*{Supplementary Material}

\setcounter{section}{0}
\setcounter{equation}{0}
\setcounter{table}{0}
\setcounter{figure}{0}

\renewcommand{\thesection}{S\arabic{section}}
\renewcommand{\theequation}{S\arabic{equation}}
\renewcommand{\thetable}{S\arabic{table}}
\renewcommand{\thefigure}{S\arabic{figure}}

\renewcommand{\theHsection}{supplement.\arabic{section}}
\renewcommand{\theHequation}{supplement.\arabic{equation}}
\renewcommand{\theHtable}{supplement.\arabic{table}}
\renewcommand{\theHfigure}{supplement.\arabic{figure}}

\section{Matched comparison of rejection probabilities}\label{sec:supp-method}
In each repetition of the simulation study in Section~\ref{sec:simulation} of the main paper, RAPTT and P-RAPTT use the same observations and realized projection matrices. The observed aggregate is therefore identical. RAPTT compares the aggregate with a cutoff estimated by pooling null aggregates across the four covariance settings for a given dimension and projection mechanism. P-RAPTT ranks the aggregate among the scores for the observed and reference allocations.

Tables~\ref{tab:praptt-size}--\ref{tab:praptt-power-sigma4} of the main paper report the rejection proportions for each procedure. To estimate the Monte Carlo uncertainty of their difference, we retain the pairing of the decisions within each repetition.

For a fixed scenario, let $I_s^R$ and $I_s^P$ denote the rejection indicators of RAPTT and P-RAPTT, respectively, in repetition $s=1,\ldots,N_{\mathrm{sim}}$, where $N_{\mathrm{sim}}=1000$. Throughout the matched analysis, we condition on the estimated RAPTT cutoff and, under the alternatives, on the specified population mean vectors. Write $\pi_R=\Pr(I_s^R=1)$ and $\pi_P=\Pr(I_s^P=1)$. Define
\begin{equation}\label{eq:supp-discord}
D_s=I_s^P-I_s^R,\qquad
n_-=\sum_{s=1}^{N_{\mathrm{sim}}}I\{D_s=-1\},\qquad
n_+=\sum_{s=1}^{N_{\mathrm{sim}}}I\{D_s=1\}.
\end{equation}
Thus, $n_-$ counts rejections by RAPTT alone and $n_+$ counts rejections by P-RAPTT alone. Their sum counts the repetitions in which the decisions differ. Their difference, $n_+-n_-$, gives the net change in the number of rejections.

Let $\overline D=N_{\mathrm{sim}}^{-1}\sum_{s=1}^{N_{\mathrm{sim}}}D_s$. Since repetitions are independent and identically distributed within each scenario,
\begin{equation}\label{eq:supp-var}
\operatorname{Var}(\overline D)=\frac{1}{N_{\mathrm{sim}}}
\left\{\operatorname{Var}(I_s^P)+\operatorname{Var}(I_s^R)
-2\operatorname{Cov}(I_s^P,I_s^R)\right\}.
\end{equation}
Positive covariance between the two rejection indicators therefore reduces the variance of the estimated difference. Since $\sum_s D_s^2=n_++n_-$, the estimated difference and its paired Monte Carlo standard error (MCSE) are
\begin{align}
\overline D &= \frac{n_+-n_-}{N_{\mathrm{sim}}},\label{eq:supp-diff}\\
\widehat{\mathrm{MCSE}}(\overline D)
&=\left\{\frac{(n_++n_-)/N_{\mathrm{sim}}-\overline D^2}
{N_{\mathrm{sim}}-1}\right\}^{1/2}.\label{eq:supp-mcse}
\end{align}
Equation~\eqref{eq:supp-mcse} expresses the paired MCSE in Section~\ref{sec:simulation:power} of the main paper in terms of the discordant counts. For example, under the null hypothesis with $p=200$, $\Sigma_3$ and permuted-block projections, RAPTT and P-RAPTT reject in $69$ and $55$ repetitions, respectively. All $55$ P-RAPTT rejections are also RAPTT rejections. Thus, $n_-=14$ and $n_+=0$, giving $\overline D=-0.014$ and a paired MCSE of $0.00372$. Ignoring the pairing would give an estimated MCSE of $0.01078$.

We consider the matched comparison hypotheses
\begin{equation}\label{eq:supp-hyp}
H_0^{\mathrm{M}}:\pi_P=\pi_R
\qquad\text{versus}\qquad
H_1^{\mathrm{M}}:\pi_P\ne\pi_R.
\end{equation}
These hypotheses compare the two procedures for a given simulation scenario. They are distinct from the two-sample hypothesis in Equation~(\ref{eq:hypothesis}) of the main paper. Let $q_-=\Pr(D_s=-1)$ and $q_+=\Pr(D_s=1)$. Since $\pi_P-\pi_R=\mathbb{E}(D_s)=q_+-q_-$, the hypothesis $H_0^{\mathrm{M}}$ is equivalent to $q_+=q_-$. Under this hypothesis, the two possible directions of a disagreement have equal probability. Hence, conditional on $d=n_-+n_+>0$,
\[
n_+\mid d\sim\operatorname{Binomial}(d,1/2).
\]
We therefore use the two-sided exact conditional McNemar test \citep{mcnemar1947note,fagerland2013mcnemar}, with $p$-value
\begin{equation}\label{eq:supp-exact}
p_{\mathrm{ex}}=\min\left\{1,\;
2\sum_{j=0}^{\min(n_-,n_+)}\binom{d}{j}2^{-d}\right\},
\end{equation}
when $d>0$, and $p_{\mathrm{ex}}=1$ when $d=0$. The number of discordant pairs can be small even with $1000$ repetitions. The exact conditional test controls the finite-sample level in this case, although discreteness can make it conservative \citep{fagerland2013mcnemar}.

We apply Holm's procedure \citep{holm1979simple} separately to the $16$ comparisons under the null hypothesis and the $160$ power comparisons. This controls the family-wise error rate at $0.05$ within each family without requiring independence among the tests. We conducted these supplementary comparisons after the simulations. The paired MCSEs and tests exclude the variation that would arise from estimating the RAPTT cutoff anew.

\section{Matched comparison under the null hypothesis}\label{sec:supp-size}
Table~\ref{tab:supp-size} gives the matched comparisons for the sixteen null settings in Section~\ref{sec:simulation:size} of the main paper. The number of disagreements ranges from $4$ to $23$ per setting. In thirteen settings all disagreements are in one direction.

\begin{table}[!tbp]
\centering\singlespacing
\caption{Matched comparison of null rejection probabilities in Table~\ref{tab:praptt-size} of the main paper. $n_-$ and $n_+$ count RAPTT-only and P-RAPTT-only rejections, respectively. Entries give the signed difference $\overline D$ (paired MCSE) and the Holm-adjusted two-sided exact conditional McNemar $p$-value. Adjustment is across all 16 null scenarios. Bold $p$-values indicate significance at 0.05.}
\label{tab:supp-size}
\small
\setlength{\tabcolsep}{3pt}
\renewcommand{\arraystretch}{1.16}
\begin{tabular}{@{}c l r r r r c c@{}}
\toprule
$\Sigma$ & Projection & RAPTT & P-RAPTT & $n_-$ & $n_+$ & $\overline D$ (MCSE) & Adj.\ $p$\\
\midrule
\multicolumn{8}{l}{\textit{Panel A:} $p=200,\ n_1=n_2=50,\ k=43$}\\
\cmidrule(lr){1-8}
\multirow{2}{*}{$\Sigma_1$} & Haar & 0.050 & 0.061 & 0 & 11 & $+0.011$ (0.0033) & {\bfseries\boldmath 0.011}\\
 & Permuted block & 0.053 & 0.064 & 0 & 11 & $+0.011$ (0.0033) & {\bfseries\boldmath 0.011}\\
\midrule[0.35pt]
\multirow{2}{*}{$\Sigma_2$} & Haar & 0.053 & 0.043 & 10 & 0 & $-0.010$ (0.0031) & {\bfseries\boldmath 0.018}\\
 & Permuted block & 0.053 & 0.055 & 1 & 3 & $+0.002$ (0.0020) & 1.000\\
\midrule[0.35pt]
\multirow{2}{*}{$\Sigma_3$} & Haar & 0.060 & 0.053 & 7 & 0 & $-0.007$ (0.0026) & 0.094\\
 & Permuted block & 0.069 & 0.055 & 14 & 0 & $-0.014$ (0.0037) & {\bfseries\boldmath 0.002}\\
\midrule[0.35pt]
\multirow{2}{*}{$\Sigma_4$} & Haar & 0.052 & 0.049 & 4 & 1 & $-0.003$ (0.0022) & 1.000\\
 & Permuted block & 0.061 & 0.053 & 8 & 0 & $-0.008$ (0.0028) & 0.055\\
\midrule
\multicolumn{8}{l}{\textit{Panel B:} $p=1000,\ n_1=n_2=70,\ k=62$}\\
\cmidrule(lr){1-8}
\multirow{2}{*}{$\Sigma_1$} & Haar & 0.034 & 0.055 & 0 & 21 & $+0.021$ (0.0045) & {\bfseries\boldmath $1.43\times 10^{-5}$}\\
 & Permuted block & 0.032 & 0.055 & 0 & 23 & $+0.023$ (0.0047) & {\bfseries\boldmath $3.81\times 10^{-6}$}\\
\midrule[0.35pt]
\multirow{2}{*}{$\Sigma_2$} & Haar & 0.041 & 0.044 & 1 & 4 & $+0.003$ (0.0022) & 1.000\\
 & Permuted block & 0.042 & 0.052 & 0 & 10 & $+0.010$ (0.0031) & {\bfseries\boldmath 0.018}\\
\midrule[0.35pt]
\multirow{2}{*}{$\Sigma_3$} & Haar & 0.053 & 0.049 & 4 & 0 & $-0.004$ (0.0020) & 0.500\\
 & Permuted block & 0.069 & 0.062 & 7 & 0 & $-0.007$ (0.0026) & 0.094\\
\midrule[0.35pt]
\multirow{2}{*}{$\Sigma_4$} & Haar & 0.067 & 0.054 & 13 & 0 & $-0.013$ (0.0036) & {\bfseries\boldmath 0.003}\\
 & Permuted block & 0.065 & 0.052 & 13 & 0 & $-0.013$ (0.0036) & {\bfseries\boldmath 0.003}\\
\bottomrule
\end{tabular}
\end{table}

After Holm adjustment at $0.05$, P-RAPTT has a significantly higher rejection probability in five settings and a significantly lower one in four. For $p=1000$ under $\Sigma_1$, P-RAPTT alone rejects in $21$ repetitions with Haar projections and $23$ with permuted-block projections. In both cases $n_-=0$.

In six of these nine settings, the empirical size of P-RAPTT is closer to $0.05$. This comparison is descriptive. The hypothesis in \eqref{eq:supp-hyp} concerns equality of rejection probabilities, irrespective of their distances from $0.05$.

\FloatBarrier

\section{Matched comparison under the alternatives}\label{sec:supp-power}
Tables~\ref{tab:supp-power1}--\ref{tab:supp-power4} give the $160$ matched comparisons for the alternatives in Section~\ref{sec:simulation:power} of the main paper. The estimated power differences range from $-0.063$ to $0.071$. The procedures disagree in $5$ to $71$ repetitions per scenario. In 131 scenarios, all disagreements within the given scenario occur in the same direction.

Equal empirical powers can mask changes in individual decisions. For example, under $\Sigma_2$ with $p=200$, permuted-block projections, Alternative~1 and $1\%$ support, each procedure rejects in $525$ of the $1000$ repetitions. Table~\ref{tab:supp-power2} gives $n_-=n_+=4$. Thus the two procedures disagree in eight repetitions, although $\overline D=0$.

After Holm adjustment across all 160 comparisons, equality of the rejection probabilities is rejected in 136 scenarios. Of these, the estimated power difference is positive in 54 scenarios and negative in 82. The remaining 24 comparisons are not significant at level $0.05$. Under $\Sigma_1$, all $40$ differences are significantly positive. Under $\Sigma_3$ and $\Sigma_4$, respectively, $40$ and $34$ are significantly negative. Under $\Sigma_2$, eight differences are significantly negative for $p=200$ and $14$ are significantly positive for $p=1000$.

For each combination of dimension, covariance matrix and projection mechanism, we average the power differences over the two alternative families and five support proportions. In all sixteen settings, this average has the same sign as the empirical size difference in Table~\ref{tab:supp-size}. The comparisons use a common nominal level of $0.05$. They do not establish a power ordering at equal actual size.

\section{Departures from the theoretical null CDF}\label{sec:supp-cdf}
\begin{figure}[!tbp]
\centering\singlespacing
\IfFileExists{figures/PRAPTT_centered_ecdf.pdf}{%
  \includegraphics[width=\linewidth,height=0.70\textheight,keepaspectratio]{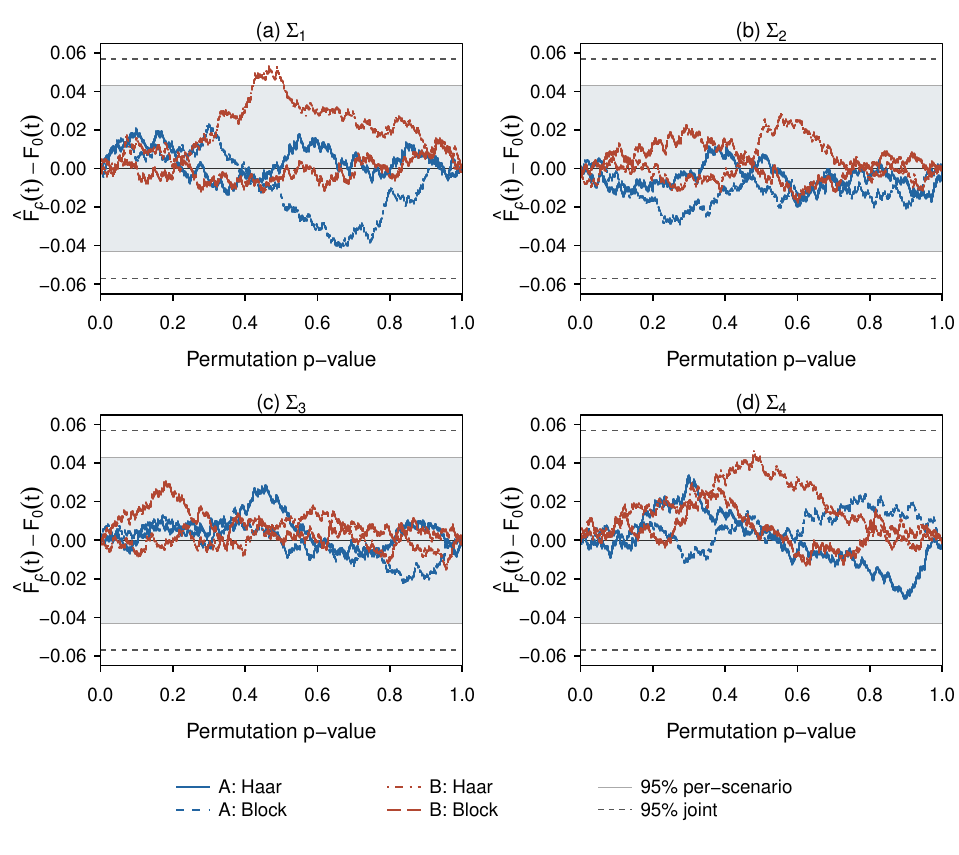}%
}{%
  \IfFileExists{PRAPTT_centered_ecdf.pdf}{%
    \includegraphics[width=\linewidth,height=0.70\textheight,keepaspectratio]{PRAPTT_centered_ecdf.pdf}%
  }{\PackageError{PRAPTT}{Missing PRAPTT_centered_ecdf.pdf}{Upload the R-generated centered ECDF to figures/ or to the project root.}}%
}
\caption{Empirical minus theoretical CDF of the P-RAPTT permutation
$p$-value under $H_0$. Panels (a)--(d) correspond to
$\Sigma_1,\ldots,\Sigma_4$. A and B denote
$(p,n_1,n_2,k)=(200,50,50,43)$ and $(1000,70,70,62)$, respectively.
Block denotes permuted-block projections. The shaded band gives the
individual $95\%$ bounds $\pm0.04295$ for each setting. The outer
dashed lines give the simultaneous $95\%$ bounds $\pm0.05684$ for
all sixteen settings. Here $N_{\mathrm{sim}}=1000$, $m=5000$ and
$B=4999$.}
\label{fig:supp-centered}
\end{figure}

We examine departures from the theoretical null CDF using the same 1000 permutation $p$-values per setting as in Figure~\ref{fig:praptt-rank-ecdf} of the main paper.  Let $\vartheta_{B,c}^{(s)}$ denote the permutation $p$-value in Equation~(\ref{eq:PRAPTT_Stats}) of the main paper for repetition $s$ in setting $c$. Since $k\geq2$ in every setting, Theorem~\ref{thm:exactness of test}(ii) gives the same null cumulative distribution function (CDF) in all sixteen settings. With $B=4999$, this CDF is
\begin{equation}\label{eq:supp-f0}
F_0(t)=\frac{\lfloor(B+1)t\rfloor}{B+1},\qquad 0\leq t\leq1.
\end{equation}
For scenario $c$, define
\begin{equation}\label{eq:supp-fhat}
\widehat F_c(t)=\frac{1}{N_{\mathrm{sim}}}
\sum_{s=1}^{N_{\mathrm{sim}}}I\{\vartheta_{B,c}^{(s)}\leq t\}.
\end{equation}
At $t=0.05$, $\widehat F_c(t)-F_0(t)$ is the empirical size of P-RAPTT minus $0.05$. Figure~\ref{fig:supp-centered} displays this difference over the full unit interval. Both CDFs are constant between successive points of the grid $r/(B+1)$, $r=0,\ldots,B+1$. Thus the maximum absolute difference on this grid equals the supremum over $[0,1]$.

For independent and identically distributed repetitions within setting $c$, the Dvoretzky--Kiefer--Wolfowitz--Massart inequality \citep{dvoretzky1956asymptotic,massart1990tight} gives, for $0<\gamma<1$,
\begin{equation}\label{eq:supp-dkw}
\Pr\left\{\sup_{0\leq t\leq1}|\widehat F_c(t)-F_0(t)|>
\epsilon_\gamma\right\}\leq\gamma,\quad
\epsilon_\gamma=\sqrt{\frac{\log(2/\gamma)}{2N_{\mathrm{sim}}}}.
\end{equation}
With $\gamma=0.05$ and $N_{\mathrm{sim}}=1000$, the bound is $0.04295$ for a single setting, simultaneously over $t$. Applying \eqref{eq:supp-dkw} with $\gamma/16$ and taking the union bound over the sixteen settings gives
\[
\Pr\left\{\max_{1\leq c\leq 16}\sup_{0\leq t\leq1}
|\widehat F_c(t)-F_0(t)|>\sqrt{\frac{\log(2\cdot16/\gamma)}{2N_{\mathrm{sim}}}}\right\}
\leq \gamma.
\]
This bound allows dependence across settings. At $\gamma=0.05$, the simultaneous bound is $0.05684$.

The observed supremum discrepancies range from $0.0154$ to $0.0534$. Only two exceed $0.04295$, both for $p=1000$ with Haar projections, under $\Sigma_1$ ($0.0534$) and $\Sigma_4$ ($0.0464$). All sixteen curves lie within the simultaneous bounds.

\FloatBarrier

\begin{table}[p]
\centering\singlespacing
\caption{Matched comparison of power under $\Sigma_{1}$, corresponding to Table~\ref{tab:praptt-power-sigma1} of the main paper. Support is the percentage of nonzero components of $\mu_1-\mu_2$. $n_-$ and $n_+$ count RAPTT-only and P-RAPTT-only rejections. Entries give $\overline D$ (paired MCSE) and the Holm-adjusted exact conditional McNemar $p$-value. Adjustment is across all 160 power scenarios in Tables~\ref{tab:supp-power1}--\ref{tab:supp-power4}. Bold $p$-values indicate significance at 0.05.}
\label{tab:supp-power1}
\footnotesize
\setlength{\tabcolsep}{2pt}
\renewcommand{\arraystretch}{0.96}
\setlength{\arrayrulewidth}{0.15pt}
\setlength{\dashlinedash}{3pt}
\setlength{\dashlinegap}{4pt}
\begin{tabular}{@{}c c r r r c c@{\hspace{8pt}}r r c c@{}}
\toprule
& & & \multicolumn{4}{c}{\textit{Panel A:} $p=200$} & \multicolumn{4}{c}{\textit{Panel B:} $p=1000$}\\
& & & \multicolumn{4}{c}{$n_1=n_2=50,\ k=43$} & \multicolumn{4}{c}{$n_1=n_2=70,\ k=62$}\\
\cmidrule(lr){4-7}\cmidrule(lr){8-11}
Projection & Alternative & \shortstack{Support\\(\%)} & $n_-$ & $n_+$ & \shortstack{$\overline D$\\(MCSE)} & Adj.\ $p$ & $n_-$ & $n_+$ & \shortstack{$\overline D$\\(MCSE)} & Adj.\ $p$\\
\midrule
\multirow{20}{*}[-10pt]{\rotatebox[origin=c]{90}{Haar}} & \multirow{10}{*}[-4pt]{1} & \multirow{2}{*}{1} & \multirow{2}{*}{0} & \multirow{2}{*}{34} & $+0.034$ & \multirow{2}{*}{{\bfseries\boldmath $1.14\times 10^{-8}$}} & \multirow{2}{*}{0} & \multirow{2}{*}{71} & $+0.071$ & \multirow{2}{*}{{\bfseries\boldmath $1.36\times 10^{-19}$}}\\
 &  &  &  &  & (0.0057) &  &  &  & (0.0081) & \\
\noalign{\vskip 0.7pt}
\cdashline{3-11}
\noalign{\vskip 1.5pt}
 &  & \multirow{2}{*}{5} & \multirow{2}{*}{0} & \multirow{2}{*}{34} & $+0.034$ & \multirow{2}{*}{{\bfseries\boldmath $1.14\times 10^{-8}$}} & \multirow{2}{*}{0} & \multirow{2}{*}{68} & $+0.068$ & \multirow{2}{*}{{\bfseries\boldmath $1.08\times 10^{-18}$}}\\
 &  &  &  &  & (0.0057) &  &  &  & (0.0080) & \\
\noalign{\vskip 0.7pt}
\cdashline{3-11}
\noalign{\vskip 1.5pt}
 &  & \multirow{2}{*}{25} & \multirow{2}{*}{0} & \multirow{2}{*}{35} & $+0.035$ & \multirow{2}{*}{{\bfseries\boldmath $5.88\times 10^{-9}$}} & \multirow{2}{*}{0} & \multirow{2}{*}{55} & $+0.055$ & \multirow{2}{*}{{\bfseries\boldmath $7.83\times 10^{-15}$}}\\
 &  &  &  &  & (0.0058) &  &  &  & (0.0072) & \\
\noalign{\vskip 0.7pt}
\cdashline{3-11}
\noalign{\vskip 1.5pt}
 &  & \multirow{2}{*}{50} & \multirow{2}{*}{0} & \multirow{2}{*}{40} & $+0.040$ & \multirow{2}{*}{{\bfseries\boldmath $2.06\times 10^{-10}$}} & \multirow{2}{*}{0} & \multirow{2}{*}{51} & $+0.051$ & \multirow{2}{*}{{\bfseries\boldmath $1.22\times 10^{-13}$}}\\
 &  &  &  &  & (0.0062) &  &  &  & (0.0070) & \\
\noalign{\vskip 0.7pt}
\cdashline{3-11}
\noalign{\vskip 1.5pt}
 &  & \multirow{2}{*}{75} & \multirow{2}{*}{0} & \multirow{2}{*}{39} & $+0.039$ & \multirow{2}{*}{{\bfseries\boldmath $4.00\times 10^{-10}$}} & \multirow{2}{*}{0} & \multirow{2}{*}{47} & $+0.047$ & \multirow{2}{*}{{\bfseries\boldmath $1.85\times 10^{-12}$}}\\
 &  &  &  &  & (0.0061) &  &  &  & (0.0067) & \\
\cmidrule(l){2-11}
 & \multirow{10}{*}[-4pt]{2} & \multirow{2}{*}{1} & \multirow{2}{*}{0} & \multirow{2}{*}{38} & $+0.038$ & \multirow{2}{*}{{\bfseries\boldmath $7.79\times 10^{-10}$}} & \multirow{2}{*}{0} & \multirow{2}{*}{59} & $+0.059$ & \multirow{2}{*}{{\bfseries\boldmath $5.20\times 10^{-16}$}}\\
 &  &  &  &  & (0.0060) &  &  &  & (0.0075) & \\
\noalign{\vskip 0.7pt}
\cdashline{3-11}
\noalign{\vskip 1.5pt}
 &  & \multirow{2}{*}{5} & \multirow{2}{*}{0} & \multirow{2}{*}{47} & $+0.047$ & \multirow{2}{*}{{\bfseries\boldmath $1.85\times 10^{-12}$}} & \multirow{2}{*}{0} & \multirow{2}{*}{56} & $+0.056$ & \multirow{2}{*}{{\bfseries\boldmath $3.97\times 10^{-15}$}}\\
 &  &  &  &  & (0.0067) &  &  &  & (0.0073) & \\
\noalign{\vskip 0.7pt}
\cdashline{3-11}
\noalign{\vskip 1.5pt}
 &  & \multirow{2}{*}{25} & \multirow{2}{*}{0} & \multirow{2}{*}{46} & $+0.046$ & \multirow{2}{*}{{\bfseries\boldmath $3.52\times 10^{-12}$}} & \multirow{2}{*}{0} & \multirow{2}{*}{52} & $+0.052$ & \multirow{2}{*}{{\bfseries\boldmath $6.13\times 10^{-14}$}}\\
 &  &  &  &  & (0.0066) &  &  &  & (0.0070) & \\
\noalign{\vskip 0.7pt}
\cdashline{3-11}
\noalign{\vskip 1.5pt}
 &  & \multirow{2}{*}{50} & \multirow{2}{*}{0} & \multirow{2}{*}{35} & $+0.035$ & \multirow{2}{*}{{\bfseries\boldmath $5.88\times 10^{-9}$}} & \multirow{2}{*}{0} & \multirow{2}{*}{47} & $+0.047$ & \multirow{2}{*}{{\bfseries\boldmath $1.85\times 10^{-12}$}}\\
 &  &  &  &  & (0.0058) &  &  &  & (0.0067) & \\
\noalign{\vskip 0.7pt}
\cdashline{3-11}
\noalign{\vskip 1.5pt}
 &  & \multirow{2}{*}{75} & \multirow{2}{*}{0} & \multirow{2}{*}{38} & $+0.038$ & \multirow{2}{*}{{\bfseries\boldmath $7.79\times 10^{-10}$}} & \multirow{2}{*}{0} & \multirow{2}{*}{59} & $+0.059$ & \multirow{2}{*}{{\bfseries\boldmath $5.20\times 10^{-16}$}}\\
 &  &  &  &  & (0.0060) &  &  &  & (0.0075) & \\
\midrule
\multirow{20}{*}[-10pt]{\rotatebox[origin=c]{90}{Permuted block}} & \multirow{10}{*}[-4pt]{1} & \multirow{2}{*}{1} & \multirow{2}{*}{1} & \multirow{2}{*}{36} & $+0.035$ & \multirow{2}{*}{{\bfseries\boldmath $5.03\times 10^{-8}$}} & \multirow{2}{*}{0} & \multirow{2}{*}{60} & $+0.060$ & \multirow{2}{*}{{\bfseries\boldmath $2.67\times 10^{-16}$}}\\
 &  &  &  &  & (0.0060) &  &  &  & (0.0075) & \\
\noalign{\vskip 0.7pt}
\cdashline{3-11}
\noalign{\vskip 1.5pt}
 &  & \multirow{2}{*}{5} & \multirow{2}{*}{0} & \multirow{2}{*}{25} & $+0.025$ & \multirow{2}{*}{{\bfseries\boldmath $4.11\times 10^{-6}$}} & \multirow{2}{*}{0} & \multirow{2}{*}{58} & $+0.058$ & \multirow{2}{*}{{\bfseries\boldmath $1.01\times 10^{-15}$}}\\
 &  &  &  &  & (0.0049) &  &  &  & (0.0074) & \\
\noalign{\vskip 0.7pt}
\cdashline{3-11}
\noalign{\vskip 1.5pt}
 &  & \multirow{2}{*}{25} & \multirow{2}{*}{0} & \multirow{2}{*}{19} & $+0.019$ & \multirow{2}{*}{{\bfseries\boldmath $1.79\times 10^{-4}$}} & \multirow{2}{*}{0} & \multirow{2}{*}{67} & $+0.067$ & \multirow{2}{*}{{\bfseries\boldmath $2.14\times 10^{-18}$}}\\
 &  &  &  &  & (0.0043) &  &  &  & (0.0079) & \\
\noalign{\vskip 0.7pt}
\cdashline{3-11}
\noalign{\vskip 1.5pt}
 &  & \multirow{2}{*}{50} & \multirow{2}{*}{0} & \multirow{2}{*}{28} & $+0.028$ & \multirow{2}{*}{{\bfseries\boldmath $6.26\times 10^{-7}$}} & \multirow{2}{*}{0} & \multirow{2}{*}{46} & $+0.046$ & \multirow{2}{*}{{\bfseries\boldmath $3.52\times 10^{-12}$}}\\
 &  &  &  &  & (0.0052) &  &  &  & (0.0066) & \\
\noalign{\vskip 0.7pt}
\cdashline{3-11}
\noalign{\vskip 1.5pt}
 &  & \multirow{2}{*}{75} & \multirow{2}{*}{0} & \multirow{2}{*}{21} & $+0.021$ & \multirow{2}{*}{{\bfseries\boldmath $5.05\times 10^{-5}$}} & \multirow{2}{*}{0} & \multirow{2}{*}{48} & $+0.048$ & \multirow{2}{*}{{\bfseries\boldmath $9.45\times 10^{-13}$}}\\
 &  &  &  &  & (0.0045) &  &  &  & (0.0068) & \\
\cmidrule(l){2-11}
 & \multirow{10}{*}[-4pt]{2} & \multirow{2}{*}{1} & \multirow{2}{*}{0} & \multirow{2}{*}{33} & $+0.033$ & \multirow{2}{*}{{\bfseries\boldmath $2.21\times 10^{-8}$}} & \multirow{2}{*}{0} & \multirow{2}{*}{54} & $+0.054$ & \multirow{2}{*}{{\bfseries\boldmath $1.54\times 10^{-14}$}}\\
 &  &  &  &  & (0.0057) &  &  &  & (0.0072) & \\
\noalign{\vskip 0.7pt}
\cdashline{3-11}
\noalign{\vskip 1.5pt}
 &  & \multirow{2}{*}{5} & \multirow{2}{*}{0} & \multirow{2}{*}{19} & $+0.019$ & \multirow{2}{*}{{\bfseries\boldmath $1.79\times 10^{-4}$}} & \multirow{2}{*}{0} & \multirow{2}{*}{48} & $+0.048$ & \multirow{2}{*}{{\bfseries\boldmath $9.45\times 10^{-13}$}}\\
 &  &  &  &  & (0.0043) &  &  &  & (0.0068) & \\
\noalign{\vskip 0.7pt}
\cdashline{3-11}
\noalign{\vskip 1.5pt}
 &  & \multirow{2}{*}{25} & \multirow{2}{*}{0} & \multirow{2}{*}{23} & $+0.023$ & \multirow{2}{*}{{\bfseries\boldmath $1.36\times 10^{-5}$}} & \multirow{2}{*}{0} & \multirow{2}{*}{66} & $+0.066$ & \multirow{2}{*}{{\bfseries\boldmath $4.26\times 10^{-18}$}}\\
 &  &  &  &  & (0.0047) &  &  &  & (0.0079) & \\
\noalign{\vskip 0.7pt}
\cdashline{3-11}
\noalign{\vskip 1.5pt}
 &  & \multirow{2}{*}{50} & \multirow{2}{*}{0} & \multirow{2}{*}{26} & $+0.026$ & \multirow{2}{*}{{\bfseries\boldmath $2.24\times 10^{-6}$}} & \multirow{2}{*}{0} & \multirow{2}{*}{43} & $+0.043$ & \multirow{2}{*}{{\bfseries\boldmath $2.68\times 10^{-11}$}}\\
 &  &  &  &  & (0.0050) &  &  &  & (0.0064) & \\
\noalign{\vskip 0.7pt}
\cdashline{3-11}
\noalign{\vskip 1.5pt}
 &  & \multirow{2}{*}{75} & \multirow{2}{*}{0} & \multirow{2}{*}{29} & $+0.029$ & \multirow{2}{*}{{\bfseries\boldmath $3.24\times 10^{-7}$}} & \multirow{2}{*}{0} & \multirow{2}{*}{59} & $+0.059$ & \multirow{2}{*}{{\bfseries\boldmath $5.20\times 10^{-16}$}}\\
 &  &  &  &  & (0.0053) &  &  &  & (0.0075) & \\
\bottomrule
\end{tabular}
\end{table}

\clearpage

\begin{table}[p]
\centering\singlespacing
\caption{Matched comparison of power under $\Sigma_{2}$, corresponding to Table~\ref{tab:praptt-power-sigma2} of the main paper. Support is the percentage of nonzero components of $\mu_1-\mu_2$. $n_-$ and $n_+$ count RAPTT-only and P-RAPTT-only rejections. Entries give $\overline D$ (paired MCSE) and the Holm-adjusted exact conditional McNemar $p$-value. Adjustment is across all 160 power scenarios in Tables~\ref{tab:supp-power1}--\ref{tab:supp-power4}. Bold $p$-values indicate significance at 0.05.}
\label{tab:supp-power2}
\footnotesize
\setlength{\tabcolsep}{2pt}
\renewcommand{\arraystretch}{0.96}
\setlength{\arrayrulewidth}{0.15pt}
\setlength{\dashlinedash}{3pt}
\setlength{\dashlinegap}{4pt}
\begin{tabular}{@{}c c r r r c c@{\hspace{8pt}}r r c c@{}}
\toprule
& & & \multicolumn{4}{c}{\textit{Panel A:} $p=200$} & \multicolumn{4}{c}{\textit{Panel B:} $p=1000$}\\
& & & \multicolumn{4}{c}{$n_1=n_2=50,\ k=43$} & \multicolumn{4}{c}{$n_1=n_2=70,\ k=62$}\\
\cmidrule(lr){4-7}\cmidrule(lr){8-11}
Projection & Alternative & \shortstack{Support\\(\%)} & $n_-$ & $n_+$ & \shortstack{$\overline D$\\(MCSE)} & Adj.\ $p$ & $n_-$ & $n_+$ & \shortstack{$\overline D$\\(MCSE)} & Adj.\ $p$\\
\midrule
\multirow{20}{*}[-10pt]{\rotatebox[origin=c]{90}{Haar}} & \multirow{10}{*}[-4pt]{1} & \multirow{2}{*}{1} & \multirow{2}{*}{24} & \multirow{2}{*}{0} & $-0.024$ & \multirow{2}{*}{{\bfseries\boldmath $7.51\times 10^{-6}$}} & \multirow{2}{*}{2} & \multirow{2}{*}{13} & $+0.011$ & \multirow{2}{*}{0.148}\\
 &  &  &  &  & (0.0048) &  &  &  & (0.0039) & \\
\noalign{\vskip 0.7pt}
\cdashline{3-11}
\noalign{\vskip 1.5pt}
 &  & \multirow{2}{*}{5} & \multirow{2}{*}{19} & \multirow{2}{*}{0} & $-0.019$ & \multirow{2}{*}{{\bfseries\boldmath $1.79\times 10^{-4}$}} & \multirow{2}{*}{1} & \multirow{2}{*}{16} & $+0.015$ & \multirow{2}{*}{{\bfseries\boldmath 0.008}}\\
 &  &  &  &  & (0.0043) &  &  &  & (0.0041) & \\
\noalign{\vskip 0.7pt}
\cdashline{3-11}
\noalign{\vskip 1.5pt}
 &  & \multirow{2}{*}{25} & \multirow{2}{*}{29} & \multirow{2}{*}{1} & $-0.028$ & \multirow{2}{*}{{\bfseries\boldmath $4.04\times 10^{-6}$}} & \multirow{2}{*}{1} & \multirow{2}{*}{10} & $+0.009$ & \multirow{2}{*}{0.211}\\
 &  &  &  &  & (0.0054) &  &  &  & (0.0033) & \\
\noalign{\vskip 0.7pt}
\cdashline{3-11}
\noalign{\vskip 1.5pt}
 &  & \multirow{2}{*}{50} & \multirow{2}{*}{16} & \multirow{2}{*}{3} & $-0.013$ & \multirow{2}{*}{0.093} & \multirow{2}{*}{0} & \multirow{2}{*}{13} & $+0.013$ & \multirow{2}{*}{{\bfseries\boldmath 0.008}}\\
 &  &  &  &  & (0.0043) &  &  &  & (0.0036) & \\
\noalign{\vskip 0.7pt}
\cdashline{3-11}
\noalign{\vskip 1.5pt}
 &  & \multirow{2}{*}{75} & \multirow{2}{*}{17} & \multirow{2}{*}{0} & $-0.017$ & \multirow{2}{*}{{\bfseries\boldmath $5.95\times 10^{-4}$}} & \multirow{2}{*}{0} & \multirow{2}{*}{13} & $+0.013$ & \multirow{2}{*}{{\bfseries\boldmath 0.008}}\\
 &  &  &  &  & (0.0041) &  &  &  & (0.0036) & \\
\cmidrule(l){2-11}
 & \multirow{10}{*}[-4pt]{2} & \multirow{2}{*}{1} & \multirow{2}{*}{9} & \multirow{2}{*}{0} & $-0.009$ & \multirow{2}{*}{0.090} & \multirow{2}{*}{0} & \multirow{2}{*}{5} & $+0.005$ & \multirow{2}{*}{0.750}\\
 &  &  &  &  & (0.0030) &  &  &  & (0.0022) & \\
\noalign{\vskip 0.7pt}
\cdashline{3-11}
\noalign{\vskip 1.5pt}
 &  & \multirow{2}{*}{5} & \multirow{2}{*}{20} & \multirow{2}{*}{0} & $-0.020$ & \multirow{2}{*}{{\bfseries\boldmath $9.54\times 10^{-5}$}} & \multirow{2}{*}{1} & \multirow{2}{*}{14} & $+0.013$ & \multirow{2}{*}{{\bfseries\boldmath 0.026}}\\
 &  &  &  &  & (0.0044) &  &  &  & (0.0039) & \\
\noalign{\vskip 0.7pt}
\cdashline{3-11}
\noalign{\vskip 1.5pt}
 &  & \multirow{2}{*}{25} & \multirow{2}{*}{18} & \multirow{2}{*}{0} & $-0.018$ & \multirow{2}{*}{{\bfseries\boldmath $3.13\times 10^{-4}$}} & \multirow{2}{*}{0} & \multirow{2}{*}{7} & $+0.007$ & \multirow{2}{*}{0.219}\\
 &  &  &  &  & (0.0042) &  &  &  & (0.0026) & \\
\noalign{\vskip 0.7pt}
\cdashline{3-11}
\noalign{\vskip 1.5pt}
 &  & \multirow{2}{*}{50} & \multirow{2}{*}{10} & \multirow{2}{*}{0} & $-0.010$ & \multirow{2}{*}{{\bfseries\boldmath 0.049}} & \multirow{2}{*}{1} & \multirow{2}{*}{10} & $+0.009$ & \multirow{2}{*}{0.211}\\
 &  &  &  &  & (0.0031) &  &  &  & (0.0033) & \\
\noalign{\vskip 0.7pt}
\cdashline{3-11}
\noalign{\vskip 1.5pt}
 &  & \multirow{2}{*}{75} & \multirow{2}{*}{14} & \multirow{2}{*}{0} & $-0.014$ & \multirow{2}{*}{{\bfseries\boldmath 0.004}} & \multirow{2}{*}{1} & \multirow{2}{*}{6} & $+0.005$ & \multirow{2}{*}{1.000}\\
 &  &  &  &  & (0.0037) &  &  &  & (0.0026) & \\
\midrule
\multirow{20}{*}[-10pt]{\rotatebox[origin=c]{90}{Permuted block}} & \multirow{10}{*}[-4pt]{1} & \multirow{2}{*}{1} & \multirow{2}{*}{4} & \multirow{2}{*}{4} & $0.000$ & \multirow{2}{*}{1.000} & \multirow{2}{*}{0} & \multirow{2}{*}{39} & $+0.039$ & \multirow{2}{*}{{\bfseries\boldmath $4.00\times 10^{-10}$}}\\
 &  &  &  &  & (0.0028) &  &  &  & (0.0061) & \\
\noalign{\vskip 0.7pt}
\cdashline{3-11}
\noalign{\vskip 1.5pt}
 &  & \multirow{2}{*}{5} & \multirow{2}{*}{4} & \multirow{2}{*}{7} & $+0.003$ & \multirow{2}{*}{1.000} & \multirow{2}{*}{0} & \multirow{2}{*}{37} & $+0.037$ & \multirow{2}{*}{{\bfseries\boldmath $1.51\times 10^{-9}$}}\\
 &  &  &  &  & (0.0033) &  &  &  & (0.0060) & \\
\noalign{\vskip 0.7pt}
\cdashline{3-11}
\noalign{\vskip 1.5pt}
 &  & \multirow{2}{*}{25} & \multirow{2}{*}{4} & \multirow{2}{*}{5} & $+0.001$ & \multirow{2}{*}{1.000} & \multirow{2}{*}{0} & \multirow{2}{*}{38} & $+0.038$ & \multirow{2}{*}{{\bfseries\boldmath $7.79\times 10^{-10}$}}\\
 &  &  &  &  & (0.0030) &  &  &  & (0.0060) & \\
\noalign{\vskip 0.7pt}
\cdashline{3-11}
\noalign{\vskip 1.5pt}
 &  & \multirow{2}{*}{50} & \multirow{2}{*}{2} & \multirow{2}{*}{10} & $+0.008$ & \multirow{2}{*}{0.501} & \multirow{2}{*}{0} & \multirow{2}{*}{27} & $+0.027$ & \multirow{2}{*}{{\bfseries\boldmath $1.22\times 10^{-6}$}}\\
 &  &  &  &  & (0.0035) &  &  &  & (0.0051) & \\
\noalign{\vskip 0.7pt}
\cdashline{3-11}
\noalign{\vskip 1.5pt}
 &  & \multirow{2}{*}{75} & \multirow{2}{*}{3} & \multirow{2}{*}{6} & $+0.003$ & \multirow{2}{*}{1.000} & \multirow{2}{*}{0} & \multirow{2}{*}{33} & $+0.033$ & \multirow{2}{*}{{\bfseries\boldmath $2.21\times 10^{-8}$}}\\
 &  &  &  &  & (0.0030) &  &  &  & (0.0057) & \\
\cmidrule(l){2-11}
 & \multirow{10}{*}[-4pt]{2} & \multirow{2}{*}{1} & \multirow{2}{*}{5} & \multirow{2}{*}{4} & $-0.001$ & \multirow{2}{*}{1.000} & \multirow{2}{*}{0} & \multirow{2}{*}{26} & $+0.026$ & \multirow{2}{*}{{\bfseries\boldmath $2.24\times 10^{-6}$}}\\
 &  &  &  &  & (0.0030) &  &  &  & (0.0050) & \\
\noalign{\vskip 0.7pt}
\cdashline{3-11}
\noalign{\vskip 1.5pt}
 &  & \multirow{2}{*}{5} & \multirow{2}{*}{2} & \multirow{2}{*}{8} & $+0.006$ & \multirow{2}{*}{1.000} & \multirow{2}{*}{0} & \multirow{2}{*}{16} & $+0.016$ & \multirow{2}{*}{{\bfseries\boldmath 0.001}}\\
 &  &  &  &  & (0.0032) &  &  &  & (0.0040) & \\
\noalign{\vskip 0.7pt}
\cdashline{3-11}
\noalign{\vskip 1.5pt}
 &  & \multirow{2}{*}{25} & \multirow{2}{*}{2} & \multirow{2}{*}{6} & $+0.004$ & \multirow{2}{*}{1.000} & \multirow{2}{*}{0} & \multirow{2}{*}{24} & $+0.024$ & \multirow{2}{*}{{\bfseries\boldmath $7.51\times 10^{-6}$}}\\
 &  &  &  &  & (0.0028) &  &  &  & (0.0048) & \\
\noalign{\vskip 0.7pt}
\cdashline{3-11}
\noalign{\vskip 1.5pt}
 &  & \multirow{2}{*}{50} & \multirow{2}{*}{3} & \multirow{2}{*}{2} & $-0.001$ & \multirow{2}{*}{1.000} & \multirow{2}{*}{0} & \multirow{2}{*}{25} & $+0.025$ & \multirow{2}{*}{{\bfseries\boldmath $4.11\times 10^{-6}$}}\\
 &  &  &  &  & (0.0022) &  &  &  & (0.0049) & \\
\noalign{\vskip 0.7pt}
\cdashline{3-11}
\noalign{\vskip 1.5pt}
 &  & \multirow{2}{*}{75} & \multirow{2}{*}{5} & \multirow{2}{*}{1} & $-0.004$ & \multirow{2}{*}{1.000} & \multirow{2}{*}{0} & \multirow{2}{*}{19} & $+0.019$ & \multirow{2}{*}{{\bfseries\boldmath $1.79\times 10^{-4}$}}\\
 &  &  &  &  & (0.0024) &  &  &  & (0.0043) & \\
\bottomrule
\end{tabular}
\end{table}

\clearpage

\begin{table}[p]
\centering\singlespacing
\caption{Matched comparison of power under $\Sigma_{3}$, corresponding to Table~\ref{tab:praptt-power-sigma3} of the main paper. Support is the percentage of nonzero components of $\mu_1-\mu_2$. $n_-$ and $n_+$ count RAPTT-only and P-RAPTT-only rejections. Entries give $\overline D$ (paired MCSE) and the Holm-adjusted exact conditional McNemar $p$-value. Adjustment is across all 160 power scenarios in Tables~\ref{tab:supp-power1}--\ref{tab:supp-power4}. Bold $p$-values indicate significance at 0.05.}
\label{tab:supp-power3}
\footnotesize
\setlength{\tabcolsep}{2pt}
\renewcommand{\arraystretch}{0.96}
\setlength{\arrayrulewidth}{0.15pt}
\setlength{\dashlinedash}{3pt}
\setlength{\dashlinegap}{4pt}
\begin{tabular}{@{}c c r r r c c@{\hspace{8pt}}r r c c@{}}
\toprule
& & & \multicolumn{4}{c}{\textit{Panel A:} $p=200$} & \multicolumn{4}{c}{\textit{Panel B:} $p=1000$}\\
& & & \multicolumn{4}{c}{$n_1=n_2=50,\ k=43$} & \multicolumn{4}{c}{$n_1=n_2=70,\ k=62$}\\
\cmidrule(lr){4-7}\cmidrule(lr){8-11}
Projection & Alternative & \shortstack{Support\\(\%)} & $n_-$ & $n_+$ & \shortstack{$\overline D$\\(MCSE)} & Adj.\ $p$ & $n_-$ & $n_+$ & \shortstack{$\overline D$\\(MCSE)} & Adj.\ $p$\\
\midrule
\multirow{20}{*}[-10pt]{\rotatebox[origin=c]{90}{Haar}} & \multirow{10}{*}[-4pt]{1} & \multirow{2}{*}{1} & \multirow{2}{*}{47} & \multirow{2}{*}{0} & $-0.047$ & \multirow{2}{*}{{\bfseries\boldmath $1.85\times 10^{-12}$}} & \multirow{2}{*}{23} & \multirow{2}{*}{0} & $-0.023$ & \multirow{2}{*}{{\bfseries\boldmath $1.36\times 10^{-5}$}}\\
 &  &  &  &  & (0.0067) &  &  &  & (0.0047) & \\
\noalign{\vskip 0.7pt}
\cdashline{3-11}
\noalign{\vskip 1.5pt}
 &  & \multirow{2}{*}{5} & \multirow{2}{*}{40} & \multirow{2}{*}{0} & $-0.040$ & \multirow{2}{*}{{\bfseries\boldmath $2.06\times 10^{-10}$}} & \multirow{2}{*}{20} & \multirow{2}{*}{0} & $-0.020$ & \multirow{2}{*}{{\bfseries\boldmath $9.54\times 10^{-5}$}}\\
 &  &  &  &  & (0.0062) &  &  &  & (0.0044) & \\
\noalign{\vskip 0.7pt}
\cdashline{3-11}
\noalign{\vskip 1.5pt}
 &  & \multirow{2}{*}{25} & \multirow{2}{*}{43} & \multirow{2}{*}{0} & $-0.043$ & \multirow{2}{*}{{\bfseries\boldmath $2.68\times 10^{-11}$}} & \multirow{2}{*}{16} & \multirow{2}{*}{0} & $-0.016$ & \multirow{2}{*}{{\bfseries\boldmath 0.001}}\\
 &  &  &  &  & (0.0064) &  &  &  & (0.0040) & \\
\noalign{\vskip 0.7pt}
\cdashline{3-11}
\noalign{\vskip 1.5pt}
 &  & \multirow{2}{*}{50} & \multirow{2}{*}{46} & \multirow{2}{*}{0} & $-0.046$ & \multirow{2}{*}{{\bfseries\boldmath $3.52\times 10^{-12}$}} & \multirow{2}{*}{24} & \multirow{2}{*}{0} & $-0.024$ & \multirow{2}{*}{{\bfseries\boldmath $7.51\times 10^{-6}$}}\\
 &  &  &  &  & (0.0066) &  &  &  & (0.0048) & \\
\noalign{\vskip 0.7pt}
\cdashline{3-11}
\noalign{\vskip 1.5pt}
 &  & \multirow{2}{*}{75} & \multirow{2}{*}{43} & \multirow{2}{*}{0} & $-0.043$ & \multirow{2}{*}{{\bfseries\boldmath $2.68\times 10^{-11}$}} & \multirow{2}{*}{25} & \multirow{2}{*}{0} & $-0.025$ & \multirow{2}{*}{{\bfseries\boldmath $4.11\times 10^{-6}$}}\\
 &  &  &  &  & (0.0064) &  &  &  & (0.0049) & \\
\cmidrule(l){2-11}
 & \multirow{10}{*}[-4pt]{2} & \multirow{2}{*}{1} & \multirow{2}{*}{51} & \multirow{2}{*}{0} & $-0.051$ & \multirow{2}{*}{{\bfseries\boldmath $1.22\times 10^{-13}$}} & \multirow{2}{*}{21} & \multirow{2}{*}{0} & $-0.021$ & \multirow{2}{*}{{\bfseries\boldmath $5.05\times 10^{-5}$}}\\
 &  &  &  &  & (0.0070) &  &  &  & (0.0045) & \\
\noalign{\vskip 0.7pt}
\cdashline{3-11}
\noalign{\vskip 1.5pt}
 &  & \multirow{2}{*}{5} & \multirow{2}{*}{50} & \multirow{2}{*}{0} & $-0.050$ & \multirow{2}{*}{{\bfseries\boldmath $2.40\times 10^{-13}$}} & \multirow{2}{*}{26} & \multirow{2}{*}{0} & $-0.026$ & \multirow{2}{*}{{\bfseries\boldmath $2.24\times 10^{-6}$}}\\
 &  &  &  &  & (0.0069) &  &  &  & (0.0050) & \\
\noalign{\vskip 0.7pt}
\cdashline{3-11}
\noalign{\vskip 1.5pt}
 &  & \multirow{2}{*}{25} & \multirow{2}{*}{42} & \multirow{2}{*}{0} & $-0.042$ & \multirow{2}{*}{{\bfseries\boldmath $5.18\times 10^{-11}$}} & \multirow{2}{*}{17} & \multirow{2}{*}{0} & $-0.017$ & \multirow{2}{*}{{\bfseries\boldmath $5.95\times 10^{-4}$}}\\
 &  &  &  &  & (0.0063) &  &  &  & (0.0041) & \\
\noalign{\vskip 0.7pt}
\cdashline{3-11}
\noalign{\vskip 1.5pt}
 &  & \multirow{2}{*}{50} & \multirow{2}{*}{59} & \multirow{2}{*}{0} & $-0.059$ & \multirow{2}{*}{{\bfseries\boldmath $5.20\times 10^{-16}$}} & \multirow{2}{*}{19} & \multirow{2}{*}{0} & $-0.019$ & \multirow{2}{*}{{\bfseries\boldmath $1.79\times 10^{-4}$}}\\
 &  &  &  &  & (0.0075) &  &  &  & (0.0043) & \\
\noalign{\vskip 0.7pt}
\cdashline{3-11}
\noalign{\vskip 1.5pt}
 &  & \multirow{2}{*}{75} & \multirow{2}{*}{33} & \multirow{2}{*}{0} & $-0.033$ & \multirow{2}{*}{{\bfseries\boldmath $2.21\times 10^{-8}$}} & \multirow{2}{*}{18} & \multirow{2}{*}{0} & $-0.018$ & \multirow{2}{*}{{\bfseries\boldmath $3.13\times 10^{-4}$}}\\
 &  &  &  &  & (0.0057) &  &  &  & (0.0042) & \\
\midrule
\multirow{20}{*}[-10pt]{\rotatebox[origin=c]{90}{Permuted block}} & \multirow{10}{*}[-4pt]{1} & \multirow{2}{*}{1} & \multirow{2}{*}{56} & \multirow{2}{*}{0} & $-0.056$ & \multirow{2}{*}{{\bfseries\boldmath $3.97\times 10^{-15}$}} & \multirow{2}{*}{22} & \multirow{2}{*}{0} & $-0.022$ & \multirow{2}{*}{{\bfseries\boldmath $2.57\times 10^{-5}$}}\\
 &  &  &  &  & (0.0073) &  &  &  & (0.0046) & \\
\noalign{\vskip 0.7pt}
\cdashline{3-11}
\noalign{\vskip 1.5pt}
 &  & \multirow{2}{*}{5} & \multirow{2}{*}{63} & \multirow{2}{*}{0} & $-0.063$ & \multirow{2}{*}{{\bfseries\boldmath $3.38\times 10^{-17}$}} & \multirow{2}{*}{26} & \multirow{2}{*}{0} & $-0.026$ & \multirow{2}{*}{{\bfseries\boldmath $2.24\times 10^{-6}$}}\\
 &  &  &  &  & (0.0077) &  &  &  & (0.0050) & \\
\noalign{\vskip 0.7pt}
\cdashline{3-11}
\noalign{\vskip 1.5pt}
 &  & \multirow{2}{*}{25} & \multirow{2}{*}{60} & \multirow{2}{*}{0} & $-0.060$ & \multirow{2}{*}{{\bfseries\boldmath $2.67\times 10^{-16}$}} & \multirow{2}{*}{19} & \multirow{2}{*}{0} & $-0.019$ & \multirow{2}{*}{{\bfseries\boldmath $1.79\times 10^{-4}$}}\\
 &  &  &  &  & (0.0075) &  &  &  & (0.0043) & \\
\noalign{\vskip 0.7pt}
\cdashline{3-11}
\noalign{\vskip 1.5pt}
 &  & \multirow{2}{*}{50} & \multirow{2}{*}{44} & \multirow{2}{*}{0} & $-0.044$ & \multirow{2}{*}{{\bfseries\boldmath $1.35\times 10^{-11}$}} & \multirow{2}{*}{23} & \multirow{2}{*}{0} & $-0.023$ & \multirow{2}{*}{{\bfseries\boldmath $1.36\times 10^{-5}$}}\\
 &  &  &  &  & (0.0065) &  &  &  & (0.0047) & \\
\noalign{\vskip 0.7pt}
\cdashline{3-11}
\noalign{\vskip 1.5pt}
 &  & \multirow{2}{*}{75} & \multirow{2}{*}{60} & \multirow{2}{*}{0} & $-0.060$ & \multirow{2}{*}{{\bfseries\boldmath $2.67\times 10^{-16}$}} & \multirow{2}{*}{29} & \multirow{2}{*}{0} & $-0.029$ & \multirow{2}{*}{{\bfseries\boldmath $3.24\times 10^{-7}$}}\\
 &  &  &  &  & (0.0075) &  &  &  & (0.0053) & \\
\cmidrule(l){2-11}
 & \multirow{10}{*}[-4pt]{2} & \multirow{2}{*}{1} & \multirow{2}{*}{57} & \multirow{2}{*}{0} & $-0.057$ & \multirow{2}{*}{{\bfseries\boldmath $2.00\times 10^{-15}$}} & \multirow{2}{*}{20} & \multirow{2}{*}{0} & $-0.020$ & \multirow{2}{*}{{\bfseries\boldmath $9.54\times 10^{-5}$}}\\
 &  &  &  &  & (0.0073) &  &  &  & (0.0044) & \\
\noalign{\vskip 0.7pt}
\cdashline{3-11}
\noalign{\vskip 1.5pt}
 &  & \multirow{2}{*}{5} & \multirow{2}{*}{59} & \multirow{2}{*}{0} & $-0.059$ & \multirow{2}{*}{{\bfseries\boldmath $5.20\times 10^{-16}$}} & \multirow{2}{*}{17} & \multirow{2}{*}{0} & $-0.017$ & \multirow{2}{*}{{\bfseries\boldmath $5.95\times 10^{-4}$}}\\
 &  &  &  &  & (0.0075) &  &  &  & (0.0041) & \\
\noalign{\vskip 0.7pt}
\cdashline{3-11}
\noalign{\vskip 1.5pt}
 &  & \multirow{2}{*}{25} & \multirow{2}{*}{55} & \multirow{2}{*}{0} & $-0.055$ & \multirow{2}{*}{{\bfseries\boldmath $7.83\times 10^{-15}$}} & \multirow{2}{*}{29} & \multirow{2}{*}{0} & $-0.029$ & \multirow{2}{*}{{\bfseries\boldmath $3.24\times 10^{-7}$}}\\
 &  &  &  &  & (0.0072) &  &  &  & (0.0053) & \\
\noalign{\vskip 0.7pt}
\cdashline{3-11}
\noalign{\vskip 1.5pt}
 &  & \multirow{2}{*}{50} & \multirow{2}{*}{39} & \multirow{2}{*}{0} & $-0.039$ & \multirow{2}{*}{{\bfseries\boldmath $4.00\times 10^{-10}$}} & \multirow{2}{*}{30} & \multirow{2}{*}{0} & $-0.030$ & \multirow{2}{*}{{\bfseries\boldmath $1.66\times 10^{-7}$}}\\
 &  &  &  &  & (0.0061) &  &  &  & (0.0054) & \\
\noalign{\vskip 0.7pt}
\cdashline{3-11}
\noalign{\vskip 1.5pt}
 &  & \multirow{2}{*}{75} & \multirow{2}{*}{61} & \multirow{2}{*}{0} & $-0.061$ & \multirow{2}{*}{{\bfseries\boldmath $1.34\times 10^{-16}$}} & \multirow{2}{*}{16} & \multirow{2}{*}{0} & $-0.016$ & \multirow{2}{*}{{\bfseries\boldmath 0.001}}\\
 &  &  &  &  & (0.0076) &  &  &  & (0.0040) & \\
\bottomrule
\end{tabular}
\end{table}

\clearpage

\begin{table}[p]
\centering\singlespacing
\caption{Matched comparison of power under $\Sigma_{4}$, corresponding to Table~\ref{tab:praptt-power-sigma4} of the main paper. Support is the percentage of nonzero components of $\mu_1-\mu_2$. $n_-$ and $n_+$ count RAPTT-only and P-RAPTT-only rejections. Entries give $\overline D$ (paired MCSE) and the Holm-adjusted exact conditional McNemar $p$-value. Adjustment is across all 160 power scenarios in Tables~\ref{tab:supp-power1}--\ref{tab:supp-power4}. Bold $p$-values indicate significance at 0.05.}
\label{tab:supp-power4}
\footnotesize
\setlength{\tabcolsep}{2pt}
\renewcommand{\arraystretch}{0.96}
\setlength{\arrayrulewidth}{0.15pt}
\setlength{\dashlinedash}{3pt}
\setlength{\dashlinegap}{4pt}
\begin{tabular}{@{}c c r r r c c@{\hspace{8pt}}r r c c@{}}
\toprule
& & & \multicolumn{4}{c}{\textit{Panel A:} $p=200$} & \multicolumn{4}{c}{\textit{Panel B:} $p=1000$}\\
& & & \multicolumn{4}{c}{$n_1=n_2=50,\ k=43$} & \multicolumn{4}{c}{$n_1=n_2=70,\ k=62$}\\
\cmidrule(lr){4-7}\cmidrule(lr){8-11}
Projection & Alternative & \shortstack{Support\\(\%)} & $n_-$ & $n_+$ & \shortstack{$\overline D$\\(MCSE)} & Adj.\ $p$ & $n_-$ & $n_+$ & \shortstack{$\overline D$\\(MCSE)} & Adj.\ $p$\\
\midrule
\multirow{20}{*}[-10pt]{\rotatebox[origin=c]{90}{Haar}} & \multirow{10}{*}[-4pt]{1} & \multirow{2}{*}{1} & \multirow{2}{*}{24} & \multirow{2}{*}{1} & $-0.023$ & \multirow{2}{*}{{\bfseries\boldmath $7.90\times 10^{-5}$}} & \multirow{2}{*}{35} & \multirow{2}{*}{0} & $-0.035$ & \multirow{2}{*}{{\bfseries\boldmath $5.88\times 10^{-9}$}}\\
 &  &  &  &  & (0.0049) &  &  &  & (0.0058) & \\
\noalign{\vskip 0.7pt}
\cdashline{3-11}
\noalign{\vskip 1.5pt}
 &  & \multirow{2}{*}{5} & \multirow{2}{*}{12} & \multirow{2}{*}{2} & $-0.010$ & \multirow{2}{*}{0.211} & \multirow{2}{*}{60} & \multirow{2}{*}{0} & $-0.060$ & \multirow{2}{*}{{\bfseries\boldmath $2.67\times 10^{-16}$}}\\
 &  &  &  &  & (0.0037) &  &  &  & (0.0075) & \\
\noalign{\vskip 0.7pt}
\cdashline{3-11}
\noalign{\vskip 1.5pt}
 &  & \multirow{2}{*}{25} & \multirow{2}{*}{14} & \multirow{2}{*}{0} & $-0.014$ & \multirow{2}{*}{{\bfseries\boldmath 0.004}} & \multirow{2}{*}{45} & \multirow{2}{*}{0} & $-0.045$ & \multirow{2}{*}{{\bfseries\boldmath $6.88\times 10^{-12}$}}\\
 &  &  &  &  & (0.0037) &  &  &  & (0.0066) & \\
\noalign{\vskip 0.7pt}
\cdashline{3-11}
\noalign{\vskip 1.5pt}
 &  & \multirow{2}{*}{50} & \multirow{2}{*}{13} & \multirow{2}{*}{2} & $-0.011$ & \multirow{2}{*}{0.148} & \multirow{2}{*}{40} & \multirow{2}{*}{0} & $-0.040$ & \multirow{2}{*}{{\bfseries\boldmath $2.06\times 10^{-10}$}}\\
 &  &  &  &  & (0.0039) &  &  &  & (0.0062) & \\
\noalign{\vskip 0.7pt}
\cdashline{3-11}
\noalign{\vskip 1.5pt}
 &  & \multirow{2}{*}{75} & \multirow{2}{*}{6} & \multirow{2}{*}{1} & $-0.005$ & \multirow{2}{*}{1.000} & \multirow{2}{*}{47} & \multirow{2}{*}{0} & $-0.047$ & \multirow{2}{*}{{\bfseries\boldmath $1.85\times 10^{-12}$}}\\
 &  &  &  &  & (0.0026) &  &  &  & (0.0067) & \\
\cmidrule(l){2-11}
 & \multirow{10}{*}[-4pt]{2} & \multirow{2}{*}{1} & \multirow{2}{*}{15} & \multirow{2}{*}{2} & $-0.013$ & \multirow{2}{*}{0.056} & \multirow{2}{*}{26} & \multirow{2}{*}{0} & $-0.026$ & \multirow{2}{*}{{\bfseries\boldmath $2.24\times 10^{-6}$}}\\
 &  &  &  &  & (0.0041) &  &  &  & (0.0050) & \\
\noalign{\vskip 0.7pt}
\cdashline{3-11}
\noalign{\vskip 1.5pt}
 &  & \multirow{2}{*}{5} & \multirow{2}{*}{14} & \multirow{2}{*}{3} & $-0.011$ & \multirow{2}{*}{0.211} & \multirow{2}{*}{36} & \multirow{2}{*}{0} & $-0.036$ & \multirow{2}{*}{{\bfseries\boldmath $3.00\times 10^{-9}$}}\\
 &  &  &  &  & (0.0041) &  &  &  & (0.0059) & \\
\noalign{\vskip 0.7pt}
\cdashline{3-11}
\noalign{\vskip 1.5pt}
 &  & \multirow{2}{*}{25} & \multirow{2}{*}{14} & \multirow{2}{*}{2} & $-0.012$ & \multirow{2}{*}{0.092} & \multirow{2}{*}{27} & \multirow{2}{*}{0} & $-0.027$ & \multirow{2}{*}{{\bfseries\boldmath $1.22\times 10^{-6}$}}\\
 &  &  &  &  & (0.0040) &  &  &  & (0.0051) & \\
\noalign{\vskip 0.7pt}
\cdashline{3-11}
\noalign{\vskip 1.5pt}
 &  & \multirow{2}{*}{50} & \multirow{2}{*}{16} & \multirow{2}{*}{2} & $-0.014$ & \multirow{2}{*}{{\bfseries\boldmath 0.034}} & \multirow{2}{*}{25} & \multirow{2}{*}{0} & $-0.025$ & \multirow{2}{*}{{\bfseries\boldmath $4.11\times 10^{-6}$}}\\
 &  &  &  &  & (0.0042) &  &  &  & (0.0049) & \\
\noalign{\vskip 0.7pt}
\cdashline{3-11}
\noalign{\vskip 1.5pt}
 &  & \multirow{2}{*}{75} & \multirow{2}{*}{15} & \multirow{2}{*}{1} & $-0.014$ & \multirow{2}{*}{{\bfseries\boldmath 0.015}} & \multirow{2}{*}{43} & \multirow{2}{*}{0} & $-0.043$ & \multirow{2}{*}{{\bfseries\boldmath $2.68\times 10^{-11}$}}\\
 &  &  &  &  & (0.0040) &  &  &  & (0.0064) & \\
\midrule
\multirow{20}{*}[-10pt]{\rotatebox[origin=c]{90}{Permuted block}} & \multirow{10}{*}[-4pt]{1} & \multirow{2}{*}{1} & \multirow{2}{*}{27} & \multirow{2}{*}{0} & $-0.027$ & \multirow{2}{*}{{\bfseries\boldmath $1.22\times 10^{-6}$}} & \multirow{2}{*}{36} & \multirow{2}{*}{0} & $-0.036$ & \multirow{2}{*}{{\bfseries\boldmath $3.00\times 10^{-9}$}}\\
 &  &  &  &  & (0.0051) &  &  &  & (0.0059) & \\
\noalign{\vskip 0.7pt}
\cdashline{3-11}
\noalign{\vskip 1.5pt}
 &  & \multirow{2}{*}{5} & \multirow{2}{*}{24} & \multirow{2}{*}{0} & $-0.024$ & \multirow{2}{*}{{\bfseries\boldmath $7.51\times 10^{-6}$}} & \multirow{2}{*}{48} & \multirow{2}{*}{0} & $-0.048$ & \multirow{2}{*}{{\bfseries\boldmath $9.45\times 10^{-13}$}}\\
 &  &  &  &  & (0.0048) &  &  &  & (0.0068) & \\
\noalign{\vskip 0.7pt}
\cdashline{3-11}
\noalign{\vskip 1.5pt}
 &  & \multirow{2}{*}{25} & \multirow{2}{*}{25} & \multirow{2}{*}{0} & $-0.025$ & \multirow{2}{*}{{\bfseries\boldmath $4.11\times 10^{-6}$}} & \multirow{2}{*}{45} & \multirow{2}{*}{0} & $-0.045$ & \multirow{2}{*}{{\bfseries\boldmath $6.88\times 10^{-12}$}}\\
 &  &  &  &  & (0.0049) &  &  &  & (0.0066) & \\
\noalign{\vskip 0.7pt}
\cdashline{3-11}
\noalign{\vskip 1.5pt}
 &  & \multirow{2}{*}{50} & \multirow{2}{*}{27} & \multirow{2}{*}{0} & $-0.027$ & \multirow{2}{*}{{\bfseries\boldmath $1.22\times 10^{-6}$}} & \multirow{2}{*}{34} & \multirow{2}{*}{0} & $-0.034$ & \multirow{2}{*}{{\bfseries\boldmath $1.14\times 10^{-8}$}}\\
 &  &  &  &  & (0.0051) &  &  &  & (0.0057) & \\
\noalign{\vskip 0.7pt}
\cdashline{3-11}
\noalign{\vskip 1.5pt}
 &  & \multirow{2}{*}{75} & \multirow{2}{*}{31} & \multirow{2}{*}{0} & $-0.031$ & \multirow{2}{*}{{\bfseries\boldmath $8.38\times 10^{-8}$}} & \multirow{2}{*}{50} & \multirow{2}{*}{0} & $-0.050$ & \multirow{2}{*}{{\bfseries\boldmath $2.40\times 10^{-13}$}}\\
 &  &  &  &  & (0.0055) &  &  &  & (0.0069) & \\
\cmidrule(l){2-11}
 & \multirow{10}{*}[-4pt]{2} & \multirow{2}{*}{1} & \multirow{2}{*}{27} & \multirow{2}{*}{1} & $-0.026$ & \multirow{2}{*}{{\bfseries\boldmath $1.25\times 10^{-5}$}} & \multirow{2}{*}{30} & \multirow{2}{*}{0} & $-0.030$ & \multirow{2}{*}{{\bfseries\boldmath $1.66\times 10^{-7}$}}\\
 &  &  &  &  & (0.0052) &  &  &  & (0.0054) & \\
\noalign{\vskip 0.7pt}
\cdashline{3-11}
\noalign{\vskip 1.5pt}
 &  & \multirow{2}{*}{5} & \multirow{2}{*}{25} & \multirow{2}{*}{0} & $-0.025$ & \multirow{2}{*}{{\bfseries\boldmath $4.11\times 10^{-6}$}} & \multirow{2}{*}{47} & \multirow{2}{*}{0} & $-0.047$ & \multirow{2}{*}{{\bfseries\boldmath $1.85\times 10^{-12}$}}\\
 &  &  &  &  & (0.0049) &  &  &  & (0.0067) & \\
\noalign{\vskip 0.7pt}
\cdashline{3-11}
\noalign{\vskip 1.5pt}
 &  & \multirow{2}{*}{25} & \multirow{2}{*}{28} & \multirow{2}{*}{0} & $-0.028$ & \multirow{2}{*}{{\bfseries\boldmath $6.26\times 10^{-7}$}} & \multirow{2}{*}{32} & \multirow{2}{*}{0} & $-0.032$ & \multirow{2}{*}{{\bfseries\boldmath $4.28\times 10^{-8}$}}\\
 &  &  &  &  & (0.0052) &  &  &  & (0.0056) & \\
\noalign{\vskip 0.7pt}
\cdashline{3-11}
\noalign{\vskip 1.5pt}
 &  & \multirow{2}{*}{50} & \multirow{2}{*}{27} & \multirow{2}{*}{0} & $-0.027$ & \multirow{2}{*}{{\bfseries\boldmath $1.22\times 10^{-6}$}} & \multirow{2}{*}{27} & \multirow{2}{*}{0} & $-0.027$ & \multirow{2}{*}{{\bfseries\boldmath $1.22\times 10^{-6}$}}\\
 &  &  &  &  & (0.0051) &  &  &  & (0.0051) & \\
\noalign{\vskip 0.7pt}
\cdashline{3-11}
\noalign{\vskip 1.5pt}
 &  & \multirow{2}{*}{75} & \multirow{2}{*}{24} & \multirow{2}{*}{0} & $-0.024$ & \multirow{2}{*}{{\bfseries\boldmath $7.51\times 10^{-6}$}} & \multirow{2}{*}{27} & \multirow{2}{*}{0} & $-0.027$ & \multirow{2}{*}{{\bfseries\boldmath $1.22\times 10^{-6}$}}\\
 &  &  &  &  & (0.0048) &  &  &  & (0.0051) & \\
\bottomrule
\end{tabular}
\end{table}

\FloatBarrier

\clearpage

\begingroup
\small
\setlength{\bibsep}{2pt}
\bibliographystyle{plainnat}
\bibliography{references_arxiv}

@article{srivastava2016raptt,
  title={{RAPTT}: An exact two-sample test in high dimensions using random projections},
  author={Srivastava, Radhendushka and Li, Ping and Ruppert, David},
  journal={Journal of Computational and Graphical Statistics},
  volume={25},
  number={3},
  pages={954--970},
  year={2016},
  publisher={Taylor \& Francis}
}

@book{boumal2020introduction,
  author    = {Boumal, Nicolas},
  title     = {An Introduction to Optimization on
               Smooth Manifolds},
  publisher = {Cambridge University Press},
  year      = {2023}
}

@article{mityagin2015zero,
  title={The Zero Set of a Real Analytic Function},
  author={Mityagin, B. S.},
  journal={Math Notes},
  volume={107},
  pages={529--530},
  year={2020}
}

@article{hemerik2018exact,
  title={Exact testing with random permutations},
  author={Hemerik, Jesse and Goeman, Jelle},
  journal={Test},
  volume={27},
  number={4},
  pages={811--825},
  year={2018},
  publisher={Springer}
}

@book{lee2013smooth,
  author    = {Lee, John M.},
  title     = {Introduction to Smooth Manifolds},
  edition   = {2nd},
  series    = {Graduate Texts in Mathematics},
  volume    = {218},
  publisher = {Springer},
  address   = {New York},
  year      = {2013},
  isbn      = {978-1-4419-9981-8}
}

@book{axler1997linear,
  title={Linear algebra done right},
  author={Axler, Sheldon Jay},
  edition   = {2nd},
  year={1997},
  publisher={springer},
  address   = {New York},
}

@article{lopes2011more,
  title={A more powerful two-sample test in high dimensions using random projection},
  author={Lopes, Miles and Jacob, Laurent and Wainwright, Martin J},
  journal={Advances in Neural Information Processing Systems},
  volume={24},
  year={2011}
}

@article{thulin2014high,
  title={A high-dimensional two-sample test for the mean using random subspaces},
  author={Thulin, M{\aa}ns},
  journal={Computational Statistics \& Data Analysis},
  volume={74},
  pages={26--38},
  year={2014},
  publisher={Elsevier}
}

@article{zoh2018powerful,
  title={A powerful {Bayesian} test for equality of means in high dimensions},
  author={Zoh, Roger S and Sarkar, Abhra and Carroll, Raymond J and Mallick, Bani K},
  journal={Journal of the American Statistical Association},
  volume={113},
  number={524},
  pages={1733--1741},
  year={2018},
  publisher={Taylor \& Francis}
}

@article{qiu2021two,
  title={Two-sample test in high dimensions through random selection},
  author={Qiu, Tao and Xu, Wangli and Zhu, Liping},
  journal={Computational Statistics \& Data Analysis},
  volume={160},
  pages={107218},
  year={2021},
  publisher={Elsevier}
}

@article{runze2022linear,
  author  = {Li, Changcheng and Li, Runze},
  title   = {Linear Hypothesis Testing in Linear Models With High-Dimensional Responses},
  journal = {Journal of the American Statistical Association},
  volume  = {117},
  number  = {540},
  pages   = {1738--1750},
  year    = {2022}
}

@article{wu2025improved,
  title={Improved Test for High-Dimensional Mean Vectors and Covariance Matrices Using Random Projection},
  author={Wu, Tung-Lung},
  journal={Mathematics},
  volume={13},
  number={13},
  pages={2060},
  year={2025},
  publisher={MDPI}
}

@article{mcnemar1947note,
  author  = {McNemar, Quinn},
  title   = {Note on the sampling error of the difference between correlated proportions or percentages},
  journal = {Psychometrika},
  year    = {1947},
  volume  = {12},
  number  = {2},
  pages   = {153--157}
}

@article{fagerland2013mcnemar,
  author  = {Fagerland, Morten W. and Lydersen, Stian and Laake, Petter},
  title   = {The {McNemar} test for binary matched-pairs data: mid-$p$ and asymptotic are better than exact conditional},
  journal = {BMC Medical Research Methodology},
  year    = {2013},
  volume  = {13},
  pages   = {91}
}

@article{holm1979simple,
  author  = {Holm, Sture},
  title   = {A simple sequentially rejective multiple test procedure},
  journal = {Scandinavian Journal of Statistics},
  year    = {1979},
  volume  = {6},
  number  = {2},
  pages   = {65--70}
  }

@article{dvoretzky1956asymptotic,
  author  = {Dvoretzky, Aryeh and Kiefer, Jack and Wolfowitz, Jacob},
  title   = {Asymptotic minimax character of the sample distribution function and of the classical multinomial estimator},
  journal = {The Annals of Mathematical Statistics},
  year    = {1956},
  volume  = {27},
  number  = {3},
  pages   = {642--669}
}

@article{massart1990tight,
  author  = {Massart, Pascal},
  title   = {The tight constant in the {Dvoretzky--Kiefer--Wolfowitz} inequality},
  journal = {The Annals of Probability},
  year    = {1990},
  volume  = {18},
  number  = {3},
  pages   = {1269--1283}
}

@book{harville1997,
  author    = {Harville, David A.},
  title     = {Matrix Algebra From a Statistician's Perspective},
  year      = {1997},
  publisher = {Springer},
  address   = {New York}
}

@article{wilson1927,
  author  = {Wilson, Edwin B.},
  title   = {Probable Inference, the Law of Succession,
             and Statistical Inference},
  journal = {Journal of the American Statistical Association},
  year    = {1927},
  volume  = {22},
  number  = {158},
  pages   = {209--212}
}
\endgroup

\end{document}